\documentclass[10pt,sigconf,nonacm]{acmart}

\AtBeginDocument{%
  }

\renewcommand\footnotetextcopyrightpermission[1]{} 

\newcommand{\fp}{\vspace*{0.01in}\noindent}
\newcommand{\boldpara}[1]{\fp {\bf #1}}

\usepackage{subcaption}

\usepackage{siunitx}
\usepackage{paralist}
\usepackage{tabularx}
\usepackage{array}
\usepackage{placeins}
\usepackage{xcolor}

\newcommand{\baseline}{{Vanilla GCC}}
\newcommand{\candone}{{GCC-CE-Loss}}
\newcommand{\candtwo}{{GCC-CE-Smooth}}

\newcommand{\candfour}{{L4S-Prague}}

\newcommand{\candsix}{{L4S-Context}}

\newcommand{\candonet}{\texttt{\candone{}}}
\newcommand{\candtwot}{\texttt{\candtwo{}}}

\newcommand{\candfourt}{\texttt{\candfour{}}}

\newcommand{\candsixt}{\texttt{\candsix{}}}

\newcommand{\aqmone}{\text{FQ-CoDel}}
\newcommand{\aqmtwo}{\text{DualPI2}}
\newcommand{\aqmthree}{\text{FQ-CoDel-CE}}

\begin{document}


\title{An Empirical Measurement Study of ECN and L4S for WebRTC}

\author{Md. Mahir Ashhab}
\email{ftm2nu@virginia.edu}
\orcid{0009-0002-5321-1357}
\affiliation{%
  \institution{University of Virginia}
  \country{}
}

\author{Hyojoon Kim}
\email{joonkim@virginia.edu}
\orcid{0000-0002-0650-5339}
\affiliation{%
  \institution{University of Virginia}
   \country{}
}

\renewcommand{\shortauthors}{Ashhab et al.}








\begin{abstract}

Real-time communication (RTC) applications such as WebRTC typically rely on delay- and loss-based congestion control. Explicit Congestion Notification (ECN) and the Low Latency, Low Loss, Scalable Throughput (L4S) architecture offer explicit congestion signals that promise lower latency. However, the effectiveness of ECN and L4S for RTC applications remains poorly understood. We present the first systematic empirical measurement study of ECN and L4S for WebRTC. Using a physical FABRIC testbed, we evaluate vanilla Google Congestion Control (GCC) and four different ECN- and L4S-aware controller designs across multiple Active Queue Management (AQM) environments.
We uncover fundamental performance mismatches between L4S transport signaling and media application requirements. Specifically, we show that ECN and L4S are not plug-and-play for RTC: na\"ive adaptation of ECN signals to both GCC and L4S algorithms causes severe rate starvation under persistent congestion due to aggressive CE-driven backoffs. Furthermore, we demonstrate that the underlying Active Queue Management (AQM) scheme plays a critical role.
For example, DualPI2 is not a strict prerequisite for low-latency RTC. We show a well-designed L4S-based controller increases the time spent at $\geq$1080p and $\geq$20~fps by $17$--$64$ percentage points over vanilla GCC across the three tested AQMs.

\end{abstract}

\settopmatter{printfolios=true}
\maketitle

\section{Introduction}
\label{sec:introduction}

Real-time communication (RTC) applications such as video conferencing, interactive live streaming, and augmented and virtual reality require congestion control that can adapt rapidly to changing network conditions while keeping latency and packet loss bounded. 
WebRTC is a widely deployed framework for real-time communication over the Internet~\cite{webrtc_spec}. Its principal congestion-control mechanism, Google Congestion Control (GCC), combines delay-based bandwidth estimation with loss-based control to adapt the media sending rate to changing network conditions~\cite{holmer2012gcc}. 
This approach has proven effective across heterogeneous Internet paths, but congestion is \textit{largely inferred} at end-hosts from the effects of congestion, such as increasing delay and packet loss.

Explicit Congestion Notification (ECN) provides an alternative source of congestion information. Instead of waiting for excessive delay or packet drops to happen (and \textit{infer} congestion), an ECN-capable network can mark packets at intermediate hops to \textit{explicitly indicate} that congestion is developing~\cite{rfc3168}. The sender can then incorporate these marks into its congestion-control decisions while avoiding the immediate loss of the marked packets. ECN-based congestion control has demonstrated substantial benefits in controlled environments such as datacenters (e.g., DCTCP~\cite{alizadeh2010dctcp}), motivating efforts to extend ECN-based congestion control over the Internet~\cite{dhamija2024large}.
The Low Latency, Low Loss, Scalable Throughput (L4S) architecture extends this idea by coupling frequent ECN marking,
appropriate Active Queue Management (AQM), and congestion-control algorithms, allowing senders to react before substantial queue buildup or packet loss occurs~\cite{ietf-l4s-arch}.

Unfortunately, there are limited studies on how these explicit congestion signals, special AQM designs (e.g., DualPI2~\cite{briscoe2017dualpi2}), and congestion control algorithms apply to real-time communication applications. Previous studies primarily focus on traditional bulk-data transfer-like applications~\cite{boruoljira2020validating, adopt_l4s, alizadeh2010dctcp}. For example, TCP Prague~\cite{ietf-prague-cc} is a representative congestion-control algorithm for L4S, and the resulting design has primarily been studied in the context of transport protocols such as TCP and QUIC~\cite{rfc9000,rfc9002,ECNwithQUIC}.
The design objectives of L4S---\textit{low loss, low latency, scalable throughput}---align closely with the requirements of real-time communication.
Despite this apparent synergy, relatively little is known about how L4S mechanisms interact with RTC applications such as WebRTC.

In this paper, we investigate various unanswered research questions with regard to explicit congestion signals and real-time communication applications. 
For example,
(1) do explicit ECN signals directly translate to performance gains in existing RTC controllers like GCC? 
(2) How do L4S-oriented algorithms interact with media-rate adaptation under heterogeneous AQM schemes? 
(3) What architectural modifications across the controller, feedback path, and AQM are required to fully realize L4S benefits for interactive media?

The time is ripe for investigating these research questions. The Internet is increasingly becoming ECN-capable and L4S-supported, led by large ISPs (e.g., Comcast, Deutsche Telekom, Vodafone, Charter~\cite{www-comcastl4s,telekom2025l4s,vodafone2025l4s,charter2026l4s}) and major consumer device manufacturers like Apple, which supports L4S at end-user devices (visionOS, macOS, iOS, etc)~\cite{apple2025l4s}.

To answer the aforementioned research questions, we implement and evaluate \textit{four} congestion-control candidates for WebRTC and compare them against vanilla GCC and against one another.
For candidates 1 and 2, we introduce ECN into the GCC architecture using different rate-control mechanisms. Candidates 3 and 4 progressively adopt L4S-oriented control, with Candidate 4 adding queue-pressure awareness and media-specific mechanisms.

We evaluate these candidates across three bottleneck environments: standard FQ-CoDel, DualPI2, and FQ-CoDel configured with an early CE threshold. This exposes the controllers to different congestion-signaling patterns determined by the underlying AQM scheme. We use both TCP and UDP as cross-traffic to examine controller behavior against competing traffic, and we also perform cross-controller experiments to evaluate how the candidates interact when they compete against one another. Our evaluation combines three transport-level outcomes---sending rate, RTT, packet loss---along with media metrics such as resolution, frame rate, video payload bitrate, and VP8 quantization parameter (QP). Together, these measurements allow us to examine how the congestion control balances queueing delay and loss against the bitrate needed to sustain video delivery. We run all our experiments on FABRIC~\cite{www-fabric,baldin2020fabric}, an international testbed with real physical infrastructure.

The results show that 
\textbf{(1) ECN is not plug-and-play for GCC-based WebRTC}. Incorporating ECN into a real-time congestion controller is not simply a matter of adding a congestion-reduction rule. 
\textbf{(2) Existing L4S mechanisms do not automatically improve RTC performance}.
L4S-oriented candidates exhibit substantially different responses to the same congestion signals, and the resulting behavior changes with the AQM and competing traffic. In particular, controllers that respond strongly to Congestion Experienced (CE)-marked packets can substantially reduce their sending rate under persistent congestion, while more assertive controllers can maintain a higher sending rate at the cost of greater exposure to queue buildup and packet loss. The experiments therefore reveal a distinction between \emph{congestion responsiveness} and \emph{competitive robustness} that is important when applying L4S principles to real-time media.
\textbf{(3) Effective ECN/L4S utilization requires coordinated controller and AQM changes}. Neither congestion-control redesign nor AQM changes alone are sufficient to consistently improve both delay and video quality. Results show that media-aware congestion control and early CE signaling must work together to realize the benefits of ECN and L4S.

Overall, this work investigates L4S from the perspective of transport-layer congestion control for media rather than as a direct replacement for conventional transport congestion control. By progressively evaluating ECN-aware GCC, L4S-oriented control, and a media-oriented hybrid design across multiple AQMs and competing traffic conditions, we identify the interactions between congestion signaling and media rate adaptation that must be considered when applying L4S principles to WebRTC.

\vspace{0.01in}
Our principal contributions are:
\begin{enumerate}
    \item \textbf{First systematic L4S measurement for RTC:} We present an empirical measurement study of ECN and L4S mechanisms for WebRTC traffic, evaluating \textit{four} candidate implementations on the FABRIC testbed across diverse AQM bottlenecks (FQ-CoDel, DualPI2, and early-CE FQ-CoDel) and competing cross-traffic conditions.
    
    \item \textbf{Characterization of L4S--RTC pathologies:} We uncover fundamental mismatches between L4S assumptions and media traffic, demonstrating that na\"ive ECN integration leads to rate starvation under persistent congestion due to overly aggressive CE-driven backoffs.

    \item \textbf{AQM interoperability insights:} We demonstrate that DualPI2 is not a strict prerequisite for low-latency RTC; FQ-CoDel configured with an early CE marking threshold provides comparable latency bounds while preserving competitive fairness.

    \item \textbf{Media-aware L4S design and open implementation.} We design and evaluate \candsixt{}, a WebRTC congestion controller that uses ECN marks, queue pressure, and recent capacity estimates to adapt its sending rate. Under severe congestion, \candsixt{} sustains at least $1080$p and $20$~fps for a larger fraction (by $17\%$--$64\%$) of the congestion interval than \baseline{} across all three AQMs. It also reduces estimated p95 queueing delay on DualPI2 and FQ-CoDel-CE. On standard FQ-CoDel, it maintains a comparable median RTT, with higher tail RTT. We release our code and FABRIC experiment profiles for reproducibility.

\end{enumerate}

\section{Background}
\label{sec:background}

This section provides background on technologies and concepts underlying our study: Explicit Congestion Notification (ECN), the Low Latency, Low Loss, Scalable Throughput (L4S) architecture, RTP/RTCP, and WebRTC.

\subsection{Explicit Congestion Notification (ECN)}

\begin{figure}[tbp]
    \centering
    \includegraphics[width=0.99\linewidth]{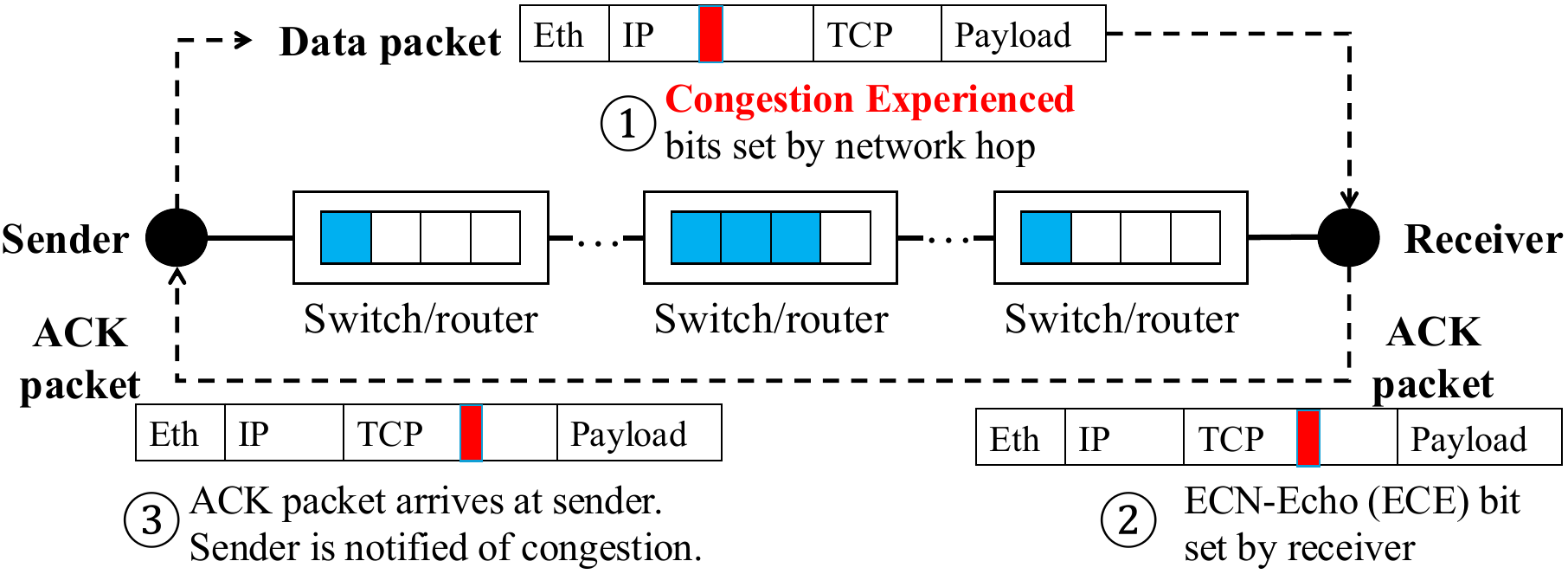}
    \caption{ECN operation.}
    \label{fig:ecn}
\end{figure}

Explicit Congestion Notification (ECN) provides a mechanism for a network to signal congestion without necessarily dropping packets~\cite{rfc3168}. Instead of waiting for congestion to result in packet loss, an ECN-capable queue can mark packets with the \texttt{Congestion Experienced (CE)} codepoint when congestion is encountered. A sender receiving this information can incorporate the congestion signal into its rate-control decision before packet loss occurs. Figure~\ref{fig:ecn} illustrates ECN operation at a high level.

An ECN mark can provide an earlier indication that the sender should adapt its sending rate, which is particularly relevant to real-time media. However, for real-time media, which is typically transported over UDP instead TCP, a separate mechanism is required to communicate ECN information from the network path to the application-layer congestion controller.
In particular, RFC 8888 addresses this interface for RTP/RTCP by defining a Congestion Control Feedback Report (CCFB) that can carry ECN-related information to the sender instead~\cite{rfc8888}. This provides the feedback path required for an RTP-based congestion controller to incorporate CE information into its rate-control loop.

\subsection{L4S and Prague Congestion Control}

The Low Latency, Low Loss, Scalable Throughput (L4S) architecture builds on ECN,
targeting to maintain low queueing delay and low packet loss while supporting scalable throughput~\cite{ietf-l4s-arch}. L4S employs congestion-control algorithms designed to respond to frequent congestion marks, and it benefits from Active Queue Management (AQM) schemes capable of generating such marks at shallow queueing levels. DualPI2 is one example of such AQM designs~\cite{briscoe2017dualpi2}.

Prague is the canonical congestion-control algorithm associated with the L4S architecture~\cite{ietf-prague-cc}. 

Rather than relying primarily on packet loss as a congestion signal, Prague continuously adapts its sending rate using ECN marking information. The controller is designed under the assumption that CE marks may occur frequently and therefore incorporates them directly into its ongoing rate-control decisions rather than treating CE-marked packets as exceptional events.

\subsection{WebRTC and GCC}

WebRTC is a framework for real-time audio, video, and data communication that is widely deployed in web browsers and interactive communication applications.
WebRTC primarily uses RTP over UDP for media transport and provides application-layer mechanisms for adapting media transmission to changing network conditions.

WebRTC uses Google Congestion Control (GCC) as the principal congestion-control mechanism~\cite{DelayBasedGCC}. GCC combines delay- and loss-based congestion signals to estimate available bandwidth and regulate the media sending rate. Its congestion-control loop therefore operates using information derived from the observed behavior of the network rather than directly consuming ECN congestion marks.

This distinction is important for understanding the progression of controllers evaluated in this work. A conventional GCC controller can be augmented with ECN information while retaining its existing delay- and loss-based control structure. Alternatively, ECN can become the primary congestion signal, as in an L4S-oriented controller.

\section{Experiment Design and Setup}
\label{sec:experiment_design_and_setup}

\begin{figure}[tbp]
    \centering
    \includegraphics[width=0.99\linewidth]{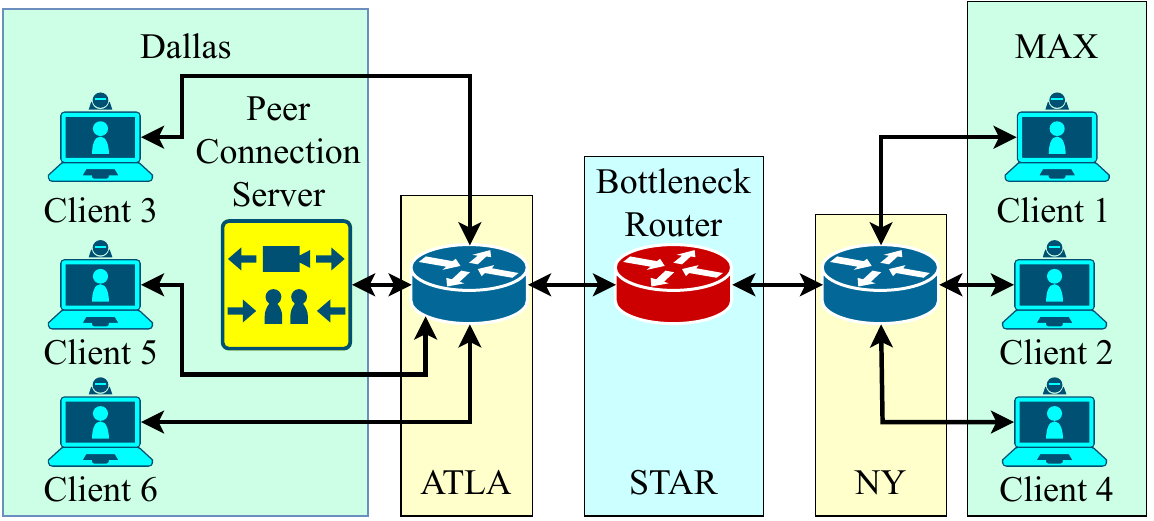}
    \caption{Geo-distributed FABRIC testbed setup.}
    \Description{Geo-distributed FABRIC testbed used for evaluation.}
    \label{fig:topology}
\end{figure}

We run our experiments on FABRIC, a geo-distributed network testbed~\cite{www-fabric,baldin2020fabric} using
virtualized bare-metal routing nodes distributed across multiple
geographical sites. As illustrated in Figure~\ref{fig:topology}, the
path traverses routing nodes at Dallas (\texttt{DALL}), Atlanta (\texttt{ATLA}), Chicago (\texttt{STAR}), New York (\texttt{NEWY}), and Maryland (\texttt{MAX}).
The wide-area topology provides a measured baseline RTT of
approximately $83.5$~ms without software-injected propagation
delay, while separating the end hosts from the mid-path bottleneck
used for competing-traffic injection. Traffic consequently traverses
the virtualized routing infrastructure, including its scheduling,
virtual-switch, and interrupt-processing effects.

\boldpara{Traffic and congestion profiles. }
Each experiment uses a single WebRTC media flow and the video
encoder is configured with a target operating range of approximately
$2.8$--$3.0$~Mbps, which is a typical for a video conferencing application (e.g., Zoom~\cite{www-zoom-bw}).
The bottleneck router's bandwidth is limited to $5$~Mbps. We introduce two congestion intervals:
\begin{itemize}
    \item \textbf{Moderate Congestion (at around 135--195~seconds):}
    We introduce a TCP or UDP competing flow with a configured sending
    rate cap of $2.5$~Mbps.

    \item \textbf{Severe Congestion (at around 255--315~seconds):}
    After 60 seconds without competing traffic, we reintroduce the
    competing flow. TCP runs without a configured rate cap, while UDP
    uses a configured sending rate of $4$~Mbps.
\end{itemize}

In this paper, we use CUBIC~\cite{tcp_cubic}, the most common algorithm used in practice for TCP. We also experimented with TCP BBRv2~\cite{cardwell2022bbrv2} and TCP Prague~\cite{ietf-prague-cc}, but we leave the results in the appendix (\S\ref{sec:appendix-bbrv2} and \S\ref{sec:appendix-prague}) along with UDP (\S\ref{sec:appendix-udp}) as they do not significantly change our key lessons and insights.

\boldpara{AQM setting.}
We evaluate three queueing environments: \aqmone{}, \aqmtwo{},
and \aqmthree{}, which is \aqmone{} configured with an early
CE-marking threshold. All configurations
use a $5$~Mbps bottleneck and an AQM queue limit of
$35$ packets per direction. Assuming $1{,}500$-byte packets, this limit corresponds to approximately 1 bandwidth--delay product (BDP) at the unloaded RTT of $83.5$~ms.

\begin{itemize}

    \item \textbf{\aqmone{}.} 
    The first configuration uses standard Linux \texttt{fq\_codel} without an explicit \texttt{ce\_threshold} setting. This provides the conventional queueing environment for
    GCC-oriented controllers.

    \item \textbf{\aqmtwo{}.} 
    This is an L4S-capable dual-queue AQM used as the default  bottleneck environment for L4S-oriented controllers.

    \item \textbf{\aqmthree{}.} This configuration retains the FQ-CoDel queueing structure but sets \texttt{ce\_threshold} to approximately $1$~ms, enabling CE marking at a shallow queueing-delay threshold. It provides an earlier-marking comparison with standard FQ-CoDel, rather than reproducing DualPI2.
    
\end{itemize}

\boldpara{ECN codepoints.}
As required by L4S, the ECN-enabled WebRTC senders set the IP ECN field to \texttt{ECT(1)} on outgoing RTP packets. L4S also requires accurate ECN feedback, which TCP provides through AccECN~\cite{rfc9768}. For our
RTP media flows, RFC~8888~\cite{rfc8888} RTCP feedback reports the IP ECN codepoint of each received packet. This gives the sender the information it needs to compute the fraction of packets marked \texttt{CE} without changing the RTP header or adding a header extension.

\begin{figure}[t]
    \centering
    \includegraphics[width=0.99\linewidth]{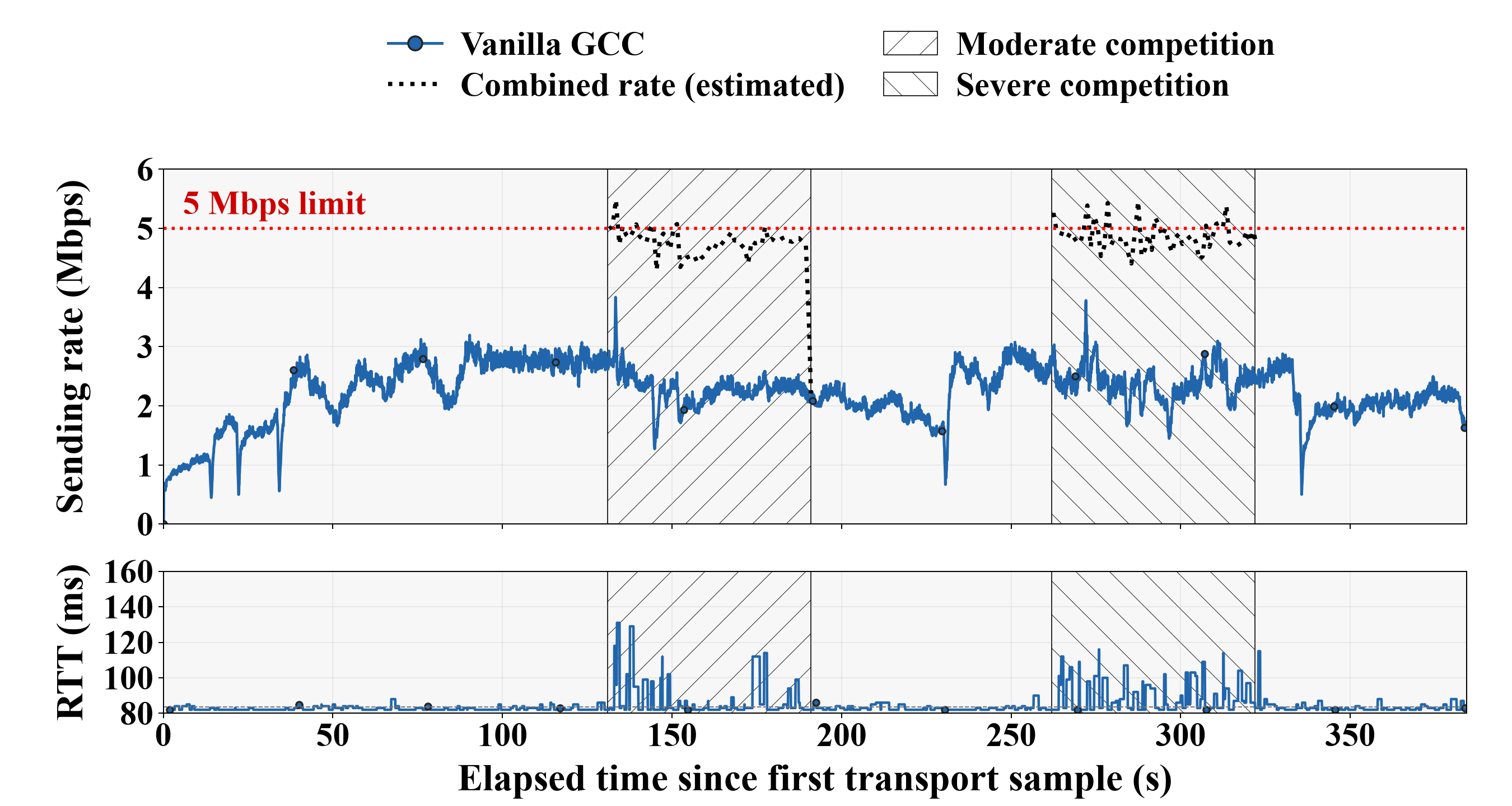}
    \caption{WebRTC call with \baseline{}. AQM: \aqmone{}. Congestion: vs. TCP CUBIC.}
    \label{fig:gccrun}
    \Description{Representative run for \baseline{} vs TCP CUBIC on FQ-CoDel}
\end{figure}

\boldpara{Representative run of WebRTC on FABRIC.}
Figure~\ref{fig:gccrun} shows a representative run of WebRTC on our FABRIC testbed shown in Figure~\ref{fig:topology}. For this run, the AQM is \aqmone{} and the competing traffic during moderate and severe congestion periods is TCP CUBIC.
To ensure statistical significance, we repeat each experiment 20 times and report the aggregated results, unless otherwise noted.

\section{ECN-aware GCC Controllers}
\label{sec:gcc_controller_implementation}

We first implement two GCC-oriented controller candidates that progressively incorporate ECN into their congestion control mechanism and compare them with unmodified vanilla GCC, which is our baseline. 

\subsection{Description of Controller Candidates}
We describe each controller's key design principles. 
All candidates retain GCC mechanisms for capacity seeking, application limited region (ALR) handling, bandwidth probing, and recovery; the primary difference is in how congestion information is converted into a rate-reduction decision. 

\boldpara{Baseline GCC.}
Our baseline is vanilla GCC, the unmodified WebRTC GCC implementation that serves as
the conventional real-time congestion-control mechanism. Its delay-based
component uses the trendline estimator to detect increasing queuing
delay, while its loss-based component provides a secondary congestion
signal. The implementation we use is from Google's libwebrtc~\cite{www-libwertc}.

\boldpara{\candonet{}: GCC with CE-as-loss feedback.}
This candidate interprets CE markings as loss-equivalent
congestion notifications. 
\candonet{} is designed as a minimally invasive ECN extension to GCC. 
The design is motivated by RFC 6679~\cite{rfc6679}, which states: ``\textit{The default
   reaction on the reception of these ECN-CE-marked packets MUST be to
   provide the congestion control algorithm with a congestion
   notification that triggers the algorithm to react as if packet loss
   had occurred.}''
Following this guidance, \candonet{} incorporates CE-marked packets into the congestion signal supplied to GCC's loss-based bandwidth estimator, which determines the resulting rate adjustment. This approach reuses GCC's existing response to loss while preserving its overall control architecture. 
Specifically, GCC ignores loss below $2\%$ is ignored, loss between $2\%$ and $10\%$ maintains the current rate, and loss above $10\%$ triggers a multiplicative rate reduction. 
In our measurements, we distinguish CE markings from actual packet loss for tracking purposes.

\begin{table*}[th]
\centering
\caption{Comparison of baseline GCC and the ECN-aware candidates.}
\label{tab:gcc_controller_comparison}
\small
\setlength{\tabcolsep}{4pt}
\renewcommand{\arraystretch}{1.1}
\begin{tabularx}{\textwidth}{
    >{\raggedright\arraybackslash}p{3.2cm}
    >{\raggedright\arraybackslash}p{2cm}
    >{\raggedright\arraybackslash}p{5cm}
    >{\raggedright\arraybackslash}X}
\toprule
\textbf{Mechanism} &
\textbf{Vanilla GCC} &
\textbf{\candone{}} &
\textbf{\candtwo{}} \\
\midrule

CE interpretation &
Not used &
Loss-equivalent signal &
Explicit congestion estimate \\
\midrule

CE processing &
Not applicable &
Incorporated into loss-based estimation &
DCTCP-style EWMA ($g=1/16$) \\
\midrule

Integration with GCC &
--- &
Loss-based bandwidth estimator &
ECN-based constraint in delay-based control path \\

\bottomrule
\end{tabularx}
\end{table*}

\boldpara{\candtwot{}: GCC with smoothed CE response.}
This candidate uses CE markings as an explicit congestion signal.
Inspired by DCTCP~\cite{alizadeh2010dctcp}, it updates congestion estimate using:
\begin{equation}
    \alpha_t = (1-g)\alpha_{t-1} + g f_{\mathrm{CE},t},
    \qquad g = \frac{1}{16},
\end{equation}
where $\alpha_t$ is the exponentially weighted moving average of the CE-marking fraction after processing feedback window $t$, and $\alpha_{t-1}$ is its value before that update. The term $f_{\mathrm{CE},t}$ is the fraction of ECN-capable received packets marked CE in window $t$, and $g$ is the weight given to that window. A window without CE marks reduces $\alpha_t$ without triggering an ECN rate reduction. 
When \textit{CE} triggers a reduction, GCC multiplies its current target by $1-\alpha_t/2$ to compute an ECN rate cap. It applies the cap to the delay-based proposal, or to the current target if the delay estimator has no update. If the cap lowers the selected rate, GCC feeds that rate back into the delay estimator.

The key premise behind \candtwot{} is that CE markings differ fundamentally from packet drops. A packet drop indicates that congestion has already resulted in buffer overflow or queue-management action, whereas a CE mark serves as an \textit{earlier indication} that congestion is emerging. Thus, \candtwo{} is designed to react more gracefully to CE-marked packets compared to packet loss. 
Furthermore, isolated CE markings may arise from transient queue fluctuation. The EWMA-based reduction allows \candtwot{} to react to sustained congestion rather than individual marking events.
This design is also inspired by RFC 6679, which hints an alternative ECN reaction through IETF review~\cite{rfc6679}.

Table~\ref{tab:gcc_controller_comparison} summarizes the difference between baseline GCC and ECN-aware candidates.

\begin{figure}[t]
    \centering
    \includegraphics[width=0.99\linewidth]{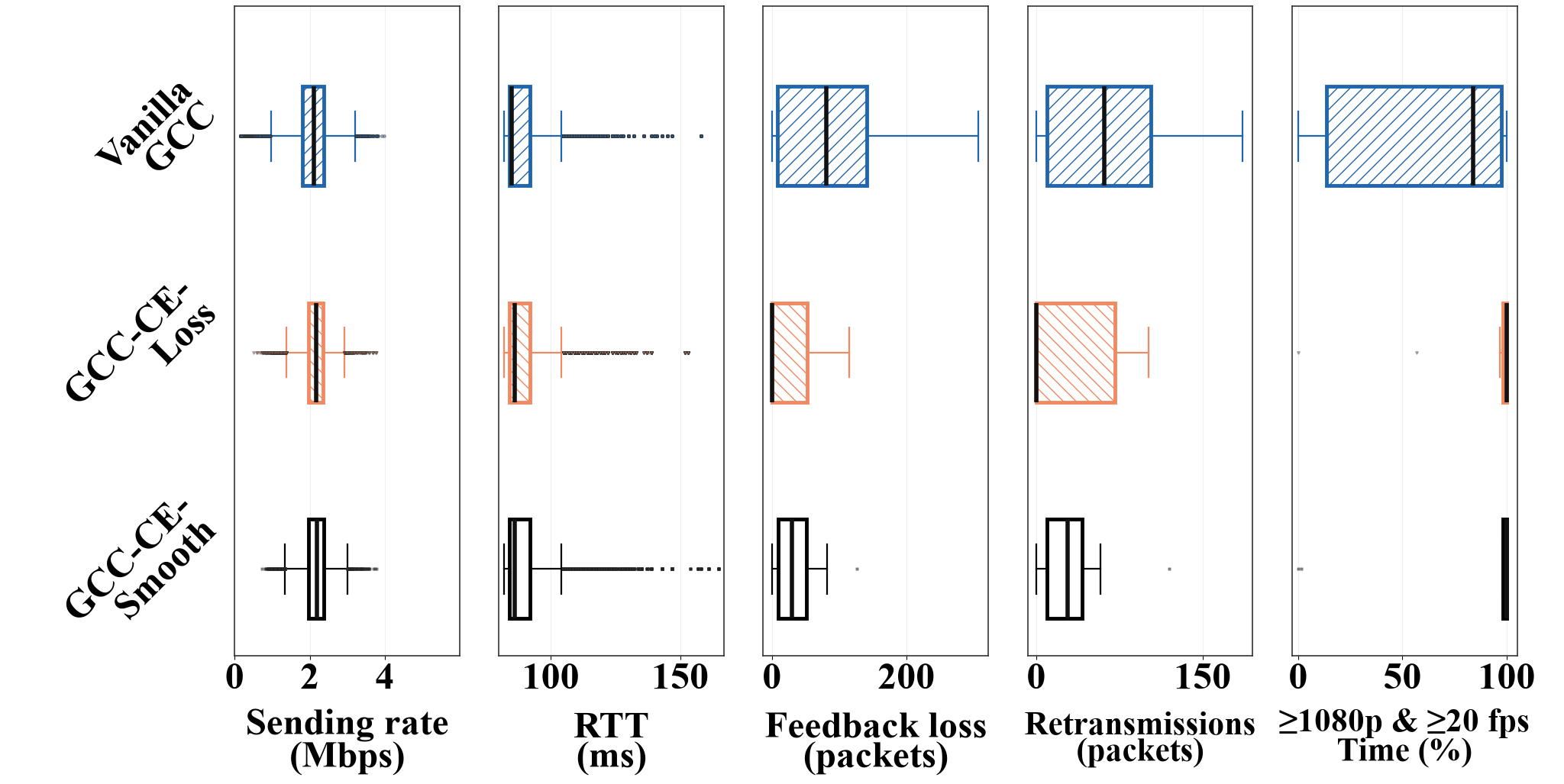}
    \caption{GCC-oriented controllers under severe TCP CUBIC competition \aqmone{}. Across 20 runs.}
    \Description{Box-plots of sending rate, RTT, packet loss, packet retransmission, and media quality. Across 20 runs. Data-points are collected during severe congestion, introduced by a TCP CUBIC flow.}
    \label{fig:gcc-tcp-cubic-fq-codel}
\end{figure}

\subsection{Experiments on \aqmone{}}
\label{sec:gcc_tcp_udp_results}

We run 400-second WebRTC video conference calls on FABRIC with the bottleneck Active Queue Management (AQM) set to \aqmone{}. For each controller, we repeated the experiment 20 times to get statistically meaningful results.

During non-congestion periods, all GCC-based controllers exhibited similar trends. However, their behaviors diverged notably under congestion. Figure~\ref{fig:gcc-tcp-cubic-fq-codel} presents aggregated results under \textit{severe congestion}, providing detailed insight into each controller's performance during heavy load.

\boldpara{Finding \#1: CE-marked packets enhance GCC performance when utilized.} 
Our initial hypothesis was that Explicit Congestion Notification (ECN) would enhance GCC's responsiveness, as CE markings offer earlier congestion signals compared to delay-based measurements. \textit{The results largely support this hypothesis.} 
In Figure~\ref{fig:gcc-tcp-cubic-fq-codel}, both \candonet{} and \candtwot{} sustain sending rates and RTT distributions comparable to baseline GCC, but with significantly lower packet loss and retransmissions. Additionally, these controllers deliver consistently better and more stable media quality, maintaining $\geq$ $1080$p resolution and $\geq$ $20$ FPS for the majority of the time. In contrast, vanilla GCC exhibits a median packet loss of around 100 and 60 retransmissions, and fails to maintain high media quality for 25\% of the duration.

\boldpara{Finding \#2: Smoothing the CE signal and integrating with delay-based control path provides limited improvement under TCP competition.}
Figure~\ref{fig:gcc-tcp-cubic-fq-codel} shows that \candtwot{} maintains a similar median sending rate to \candonet{}, around $2.2$~Mbps. Estimated p95 queuing delay decreases slightly, from $29.4$ to $25.9$~ms. However, median feedback-reported loss and retransmission increase from \textit{zero} to $30$ and $28$ packets respectively. 
On standard \aqmone{}, CoDel marks packets after queuing delay remains above its target for an interval. CE feedback therefore reflects an already persistent queue. Smoothing this feedback further moderate the sender's response as the marking fraction rises, allowing congestion to persist before rate cap becomes sufficiently restrictive. This suggests that the benefit of \candtwo{}'s proportional CE response is limited by how late standard \aqmone{} signals persistent congestion.

\begin{figure}[t]
    \centering
    \begin{subfigure}{0.49\textwidth}
        \includegraphics[width=\linewidth]{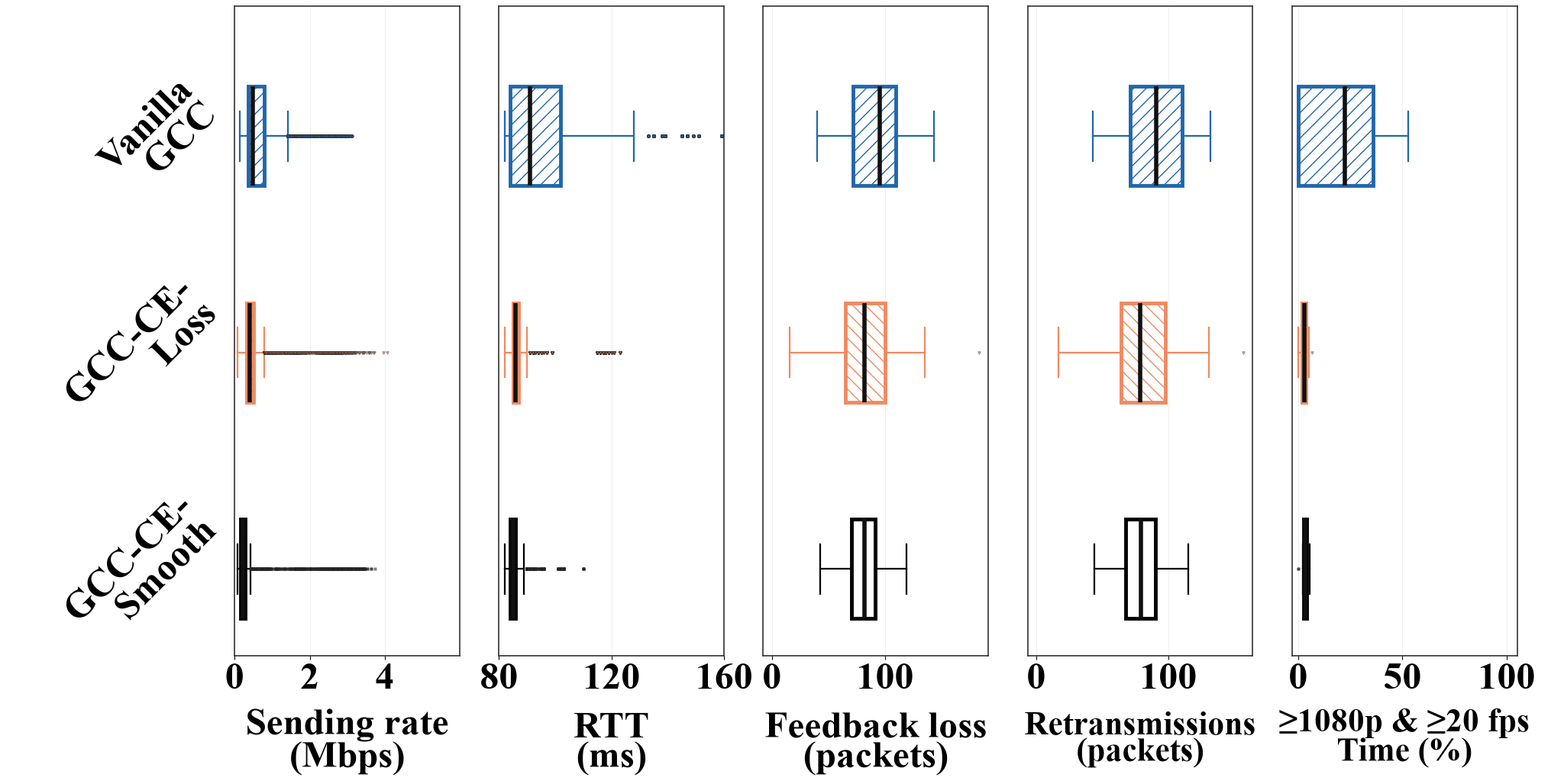}
        \caption{\aqmtwo{}}
        \label{fig:gcc-cubic-dualpi2}
    \end{subfigure}

    \begin{subfigure}{0.49\textwidth}
        \includegraphics[width=\linewidth]{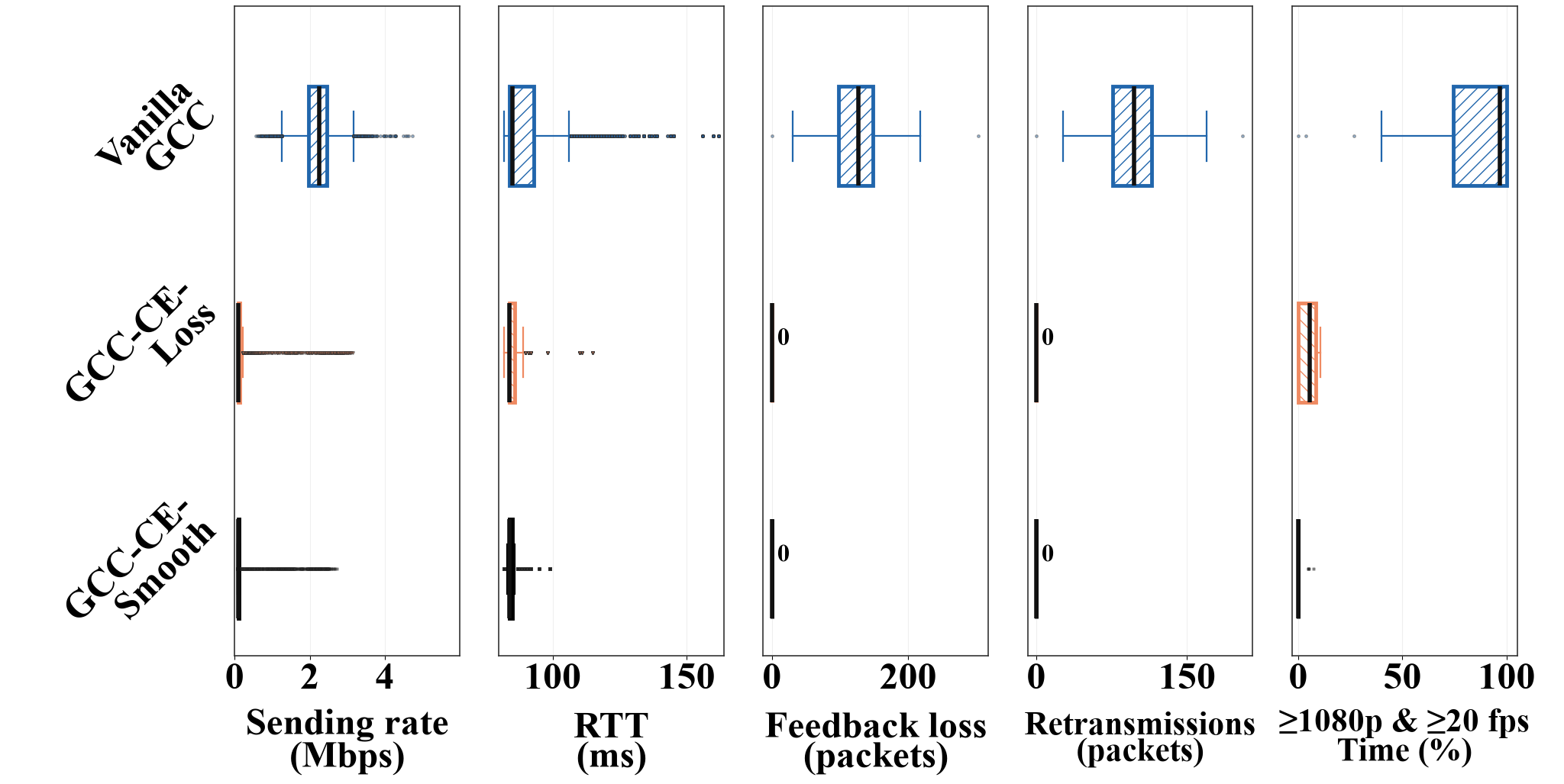}
        \caption{\aqmthree{}}
        \label{fig:gcc-cubic-fq-codel-ce}
    \end{subfigure}

    \caption{GCC-oriented controllers under severe congestion introduced by a TCP CUBIC flow on \aqmtwo{} and \aqmthree{}. Across 20 runs.}
    \label{fig:gcc-cubic-dualpi2-fq-codel-ce}
    \Description{Box-plots showing sending rate, RTT, packet loss, packet retransmission, and media quality during severe congestion introduced by a TCP CUBIC flow. Across 20 runs.}
\end{figure}

\subsection{On \aqmtwo{} and \aqmthree{}}
We run the same experiment with the AQM switched to \aqmtwo{} and \aqmthree{}. As major ISPs increasingly support L4S in their networks (e.g., Comcast, Deutsche Telekom, Vodafone, Charter~\cite{www-comcastl4s,telekom2025l4s,vodafone2025l4s,charter2026l4s}), we expect to see more bottlenecks with such AQM configurations.

\boldpara{Finding \#3: ECN-aware GCC controllers suffer under ECN-friendly AQMs:}
Surprisingly, our experiments demonstrate that ECN-aware GCC controllers perform poorly when paired with highly ECN-sensitive AQMs, such as \aqmtwo{} and \aqmthree{}. 
Figure~\ref{fig:gcc-cubic-dualpi2-fq-codel-ce} shows that 
all controllers except \baseline{} excessively lower their sending rates, hence media quality, during congestion. 
As shown in Figure~\ref{fig:gcc-cubic-dualpi2} and Figure~\ref{fig:gcc-cubic-fq-codel-ce}, both ECN-aware GCC controllers exhibit lower packet loss and retransmission compared to the baseline.  However, this is in exchange with its media quality---both the controllers significantly lower their video resolution and FPS during congestion when compared to baseline GCC.

Our evaluation shows that the benefit of ECN for WebRTC hinges less on ECN support alone and more on the alignment between the AQM's signaling approach and GCC's congestion-control mechanisms. 
GCC was originally optimized for delay-based congestion inference with occasional loss signals.
Meanwhile, AQMs like \aqmtwo{} generate frequent CE feedback intended for DCTCP/Prague-style controllers. 
This persistent signaling causes ECN-aware GCC to double-count congestion events, leading to excessive reductions in sending rate. 
Thus, a combination of a na\"{\i}ve ECN-aware GCC variant and an ECN-friendly AQM (e.g., \aqmtwo{}, \aqmthree{}) would result in poor video conferencing experience. 
\subsection{Summary and Discussion}
\label{sec:gcc_controller_analysis}

GCC was originally designed around delay-based congestion detection, with packet loss serving as a secondary signal. CE feedback is yet another congestion signal. The challenge is not whether GCC can react to CE markings, but how CE information should interact with GCC's existing congestion control logic.

Our integration attempts were successful on \aqmone{} but not on \aqmtwo{} and \aqmthree{}.
Our results show that simply augmenting GCC with ECN feedback is not sufficient to realize meaningful performance gains. Treating CE markings as packet-loss events results in overly aggressive rate reductions, while smoothing the CE signal improves stability but does not consistently outperform vanilla GCC. 

This observation raises an important question. What is the best way to utilize ECN signals for real-time communication? 
One direction is to continue refining how ECN information is integrated into GCC while preserving its delay-based nature. Another, more radical, direction is to reconsider the controller architecture itself and design a controller that treats ECN as a primary congestion signal. The remainder of this paper explores the latter approach.

\section{L4S-oriented Controllers}
\label{sec:l4s_controller_implementation}

We now turn to controllers designed specifically around L4S signaling. Unlike the GCC-oriented controllers,  these controllers place ECN feedback directly in the rate-reduction path. They retain WebRTC's mechanisms for seeking capacity, probing for available bandwidth, handling application-limited periods, and recovering after congestion. Section~\ref{sec:l4s_controller_candidates} describes the designs. Section~\ref{sec:l4s_competition_results} begins the evaluation across three bottleneck AQMs.

\subsection{Description of Controller Candidates}
\label{sec:l4s_controller_candidates}

\boldpara{\candfourt{}: Prague-derived ECN response.} 
\candfourt{} scales the rate reduction with a smooth estimate of the CE-marking fraction, following the fraction-based response used by DCTCP~\cite{alizadeh2010dctcp} and Prague Congestion control mechanism~\cite{ietf-prague-cc}. Smoothing allows the rate decision to reflect CE marks accumulated over
successive reports. The smoothed fraction directly governs the
ECN-driven reduction, while packet loss remains a separate congestion signal. The implementation adapts Prague's response to RTP and WebRTC.

\boldpara{\candsixt{}: Context-aware ECN Response.} 
Unlike the above \candfourt{}, which bases its response solely on CE history,
\candsixt{} interprets CE marks in the context of other network and application signals. 
While CE history is still the primary signal, this controller considers RTT growth relative to the unloaded path, reported loss, recent capacity estimates, and the media sender's operating state.
The controller uses this \textit{context} to adjust the strength of repeated reductions under sustained congestion. 
\begin{equation}
\begin{aligned}
    \alpha_{\mathrm{eff}} &= \max\!\left(\alpha,\,q(1-\alpha)\right)\\
    \alpha &\leftarrow
        \tfrac{15}{16}\alpha + \tfrac{1}{16}f_{\mathrm{CE}},\\
    q &=
        \begin{cases}
            0, & \Delta_{\mathrm{SRTT}} \le 0,\\[2pt]
            \dfrac{\Delta_{\mathrm{SRTT}}}{100\,\mathrm{ms}},
                & 0 < \Delta_{\mathrm{SRTT}} < 100\,\mathrm{ms},\\[4pt]
            1, & \Delta_{\mathrm{SRTT}} \ge 100\,\mathrm{ms}.
        \end{cases}
\end{aligned}
\label{eq:context-aware-ce-signal}
\end{equation}

In particular, \candsix{} combines CE history ($\alpha$) with queue pressure estimated from RTT growth ($q$). When RTT remains close to the unloaded baseline, persistent CE marks alone are insufficient to trigger increasingly aggressive rate reductions. As queue pressure grows, RTT contributes more strongly to the effective congestion signal $\alpha_{\mathrm{eff}}$, allowing deeper reductions. The resulting signal determines the magnitude of the rate decrease.

Table~\ref{tab:l4s_controller_comparison} summarizes the key differences among the L4S-oriented controllers.

\begin{table}[t]
\centering
\caption{Comparison of the L4S-oriented controllers.}
\label{tab:l4s_controller_comparison}
\small
\setlength{\tabcolsep}{3pt}
\renewcommand{\arraystretch}{1.1}
\begin{tabularx}{\columnwidth}{@{}
    >{\raggedright\arraybackslash}p{1.8cm}
    >{\hsize=0.78\hsize\linewidth=\hsize\raggedright\arraybackslash}X
    >{\hsize=1.22\hsize\linewidth=\hsize\raggedright\arraybackslash}X
@{}}
\toprule
\textbf{Mechanism} &
\textbf{\candfour{}} &
\textbf{\candsix{}} \\
\midrule
CE Response &
Smoothed CE &
Smoothed CE with context \\
\midrule
Additional Inputs &
Loss &
RTT growth, loss, recent capacity, and sender state \\
\midrule

Encoder constraint &
No additional constraint &
In-flight data \\
\bottomrule
\end{tabularx}
\end{table}

\subsection{On \aqmtwo{} and \aqmthree{}}
\label{sec:l4s_competition_results}

We run 20 WebRTC calls per controller, AQM, and competing traffic condition. 
Same as the previous section, we focus our analysis during the severe congestion interval caused by TCP CUBIC.

\begin{figure}[t]
    \centering
    \includegraphics[width=\linewidth]{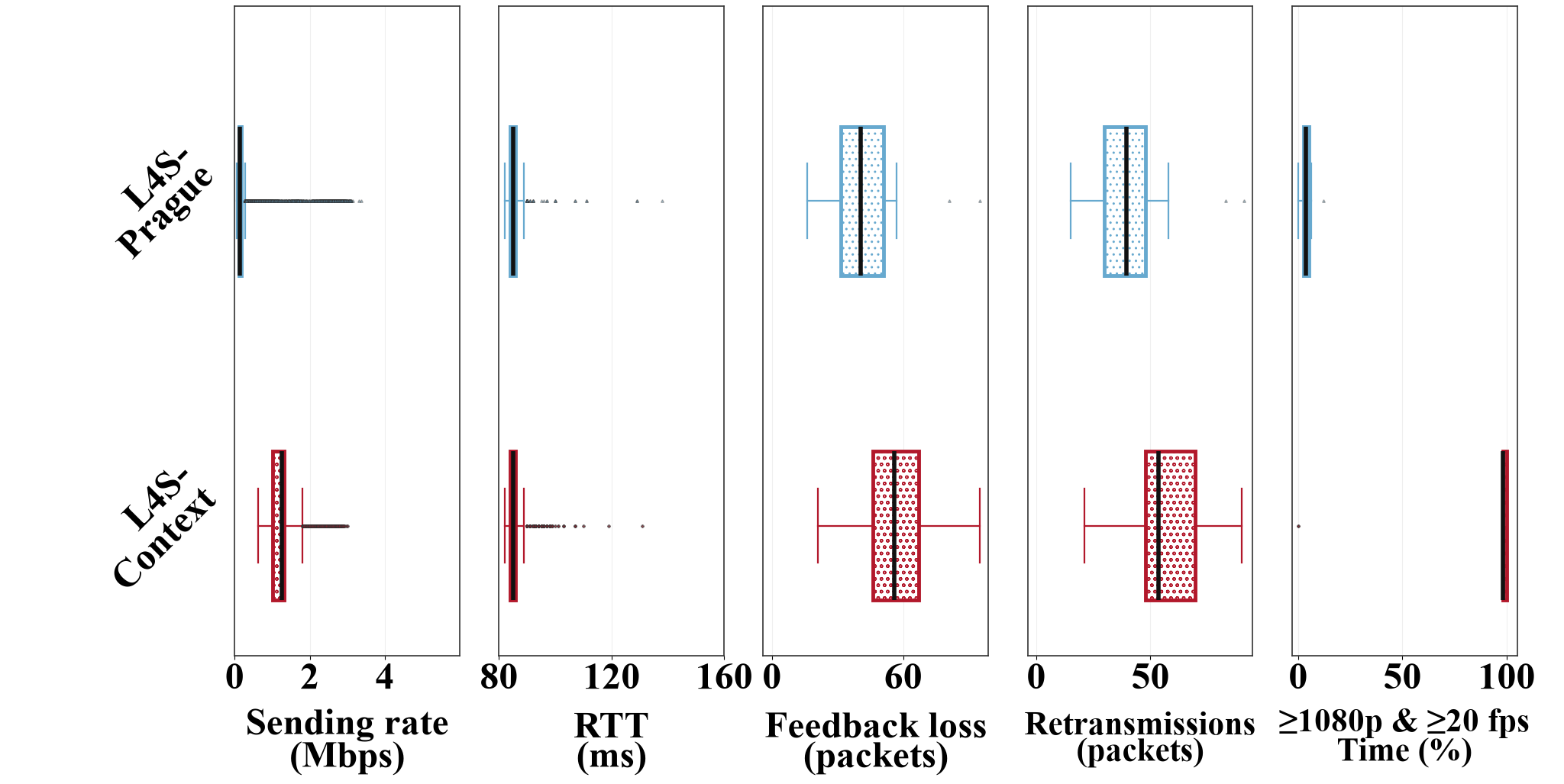}
    \caption{L4S-oriented controllers under severe TCP CUBIC competition on \aqmtwo{}. Across 20 runs.}
    \Description{Five horizontal boxplot panels compare sending rate, RTT, feedback-reported loss, retransmissions, and time at 1080p or higher and 20 fps or higher for the three L4S controllers.}
    \label{fig:l4s-cubic-dualpi2}
\end{figure}

\begin{figure}[t]
    \centering
    \includegraphics[width=\linewidth]{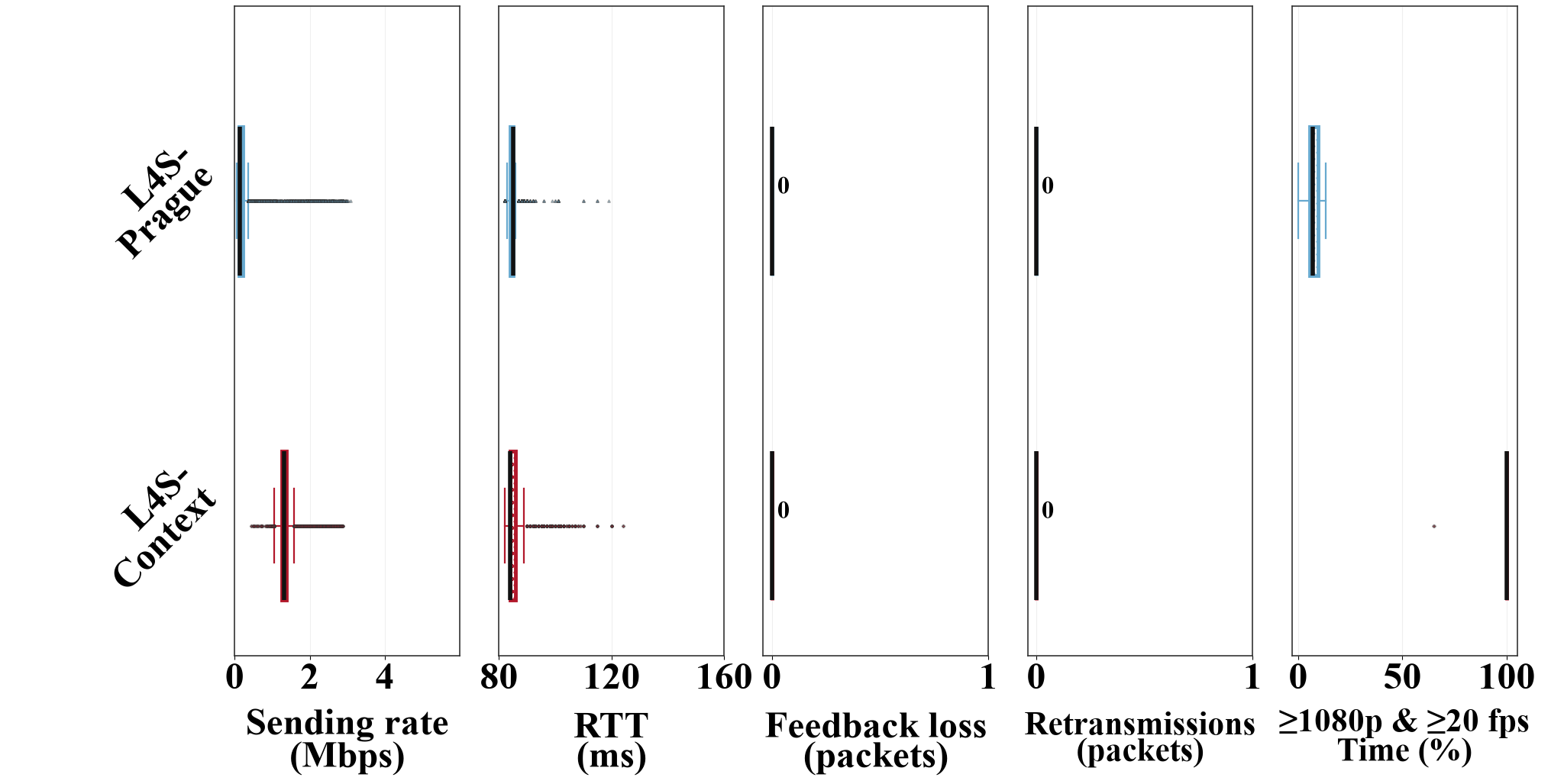}
    \caption{L4S-oriented controllers under severe TCP CUBIC competition on \aqmthree{}. Across 20 runs.}
    \Description{Boxplots compare the three L4S controllers under TCP CUBIC, with the same five transport and video metrics in each comparison.}
    \label{fig:l4s-cubic-fq-codel-ce}
\end{figure}

\boldpara{Finding \#4: Considering additional signals are critical.} 
Across both \aqmtwo{} (Figure~\ref{fig:l4s-cubic-dualpi2}) and \aqmthree{} (Figure~\ref{fig:l4s-cubic-fq-codel-ce}), the context-aware variant substantially outperform \candfourt{}.
On \aqmtwo{}, \candfourt{} exhibits a median RTT of $85$~ms during severe congestion, which is similar to context-aware \candsixt{}. However, \candfourt{}'s median sending rate is $0.13$~Mbps, and it spends a median of only $3.6\%$ of the interval at $\geq$1080p and $\geq$20~FPS. We observe similar behavior on \aqmthree{} (Figure~\ref{fig:l4s-cubic-fq-codel-ce}), where \candfourt{} sends at $0.14$~Mbps and only maintains $6.9\%$ in sending high-quality media. 

Meanwhile, on \aqmtwo{} (Figure~\ref{fig:l4s-cubic-dualpi2}), \candsixt{} achieves median sending rates of $1.25$~Mbps, which is $9.6\times$ higher than \candfour{}. This increase comes with moderately higher feedback-reported loss and retransmissions. The gain is even more striking on \aqmthree{}. Figure~\ref{fig:l4s-cubic-fq-codel-ce} shows that the \candsixt{} maintain a median sending rate near $1.3$~Mbps and a median high-quality fraction of $100\%$, while exhibiting \textit{zero} median feedback-reported loss and retransmissions.

\begin{figure}[t]
    \centering
    \includegraphics[width=\linewidth]{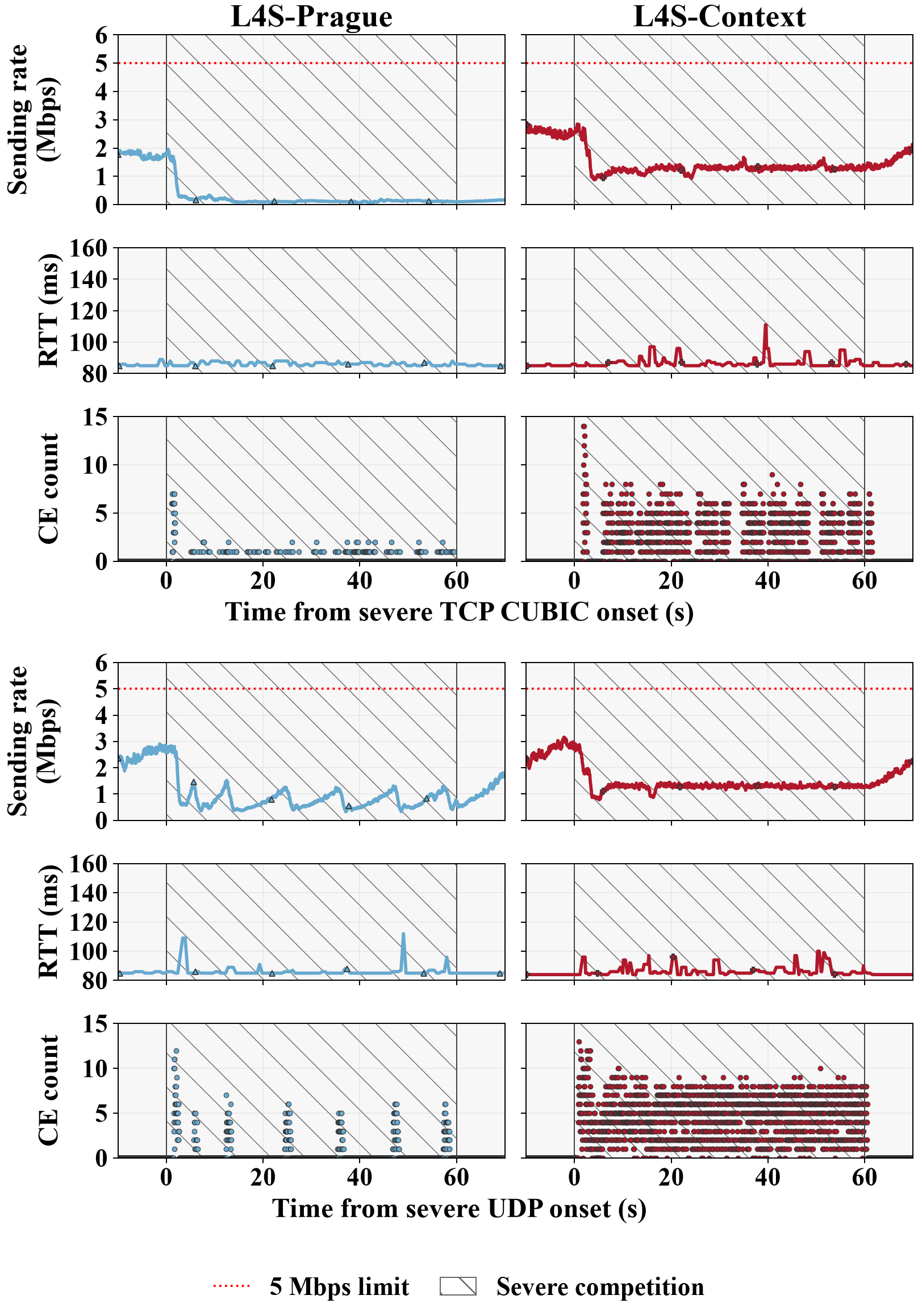}
    \caption{Send rate, RTT, and CE feedback count for \candfour{} and \candsix{} under \aqmtwo{}, with TCP CUBIC (top) and UDP (bottom) competition.}
    \Description{Timeline plot showing rate rtt and CE traces.}
    \label{fig:l4s-dualpi2-ce-timelines}
\end{figure}

\textit{Analysis:} 
The results suggest that reacting solely to the CE-marking fraction is insufficient for real-time media applications. While \candfourt{} successfully maintains low delay, packet loss, and retransmission rates, it continues reducing its sending rate even when the resulting media quality becomes unacceptable. 
To further analyze, we investigate how \candfourt{} and \candsixt{} adjust their sending rate
during severe congestion, along with RTT and CE count progressions in Figure~\ref{fig:l4s-dualpi2-ce-timelines}.
The plots show that \candsixt{} sustains a higher rate with similar RTT despite persistent CE feedback under CUBIC competition. Under UDP competition, CE bursts coincide with repeated rate reductions in \candfourt{}, while \candsixt{} maintains a steadier rate.
The early congestion signals provided by CE marking are therefore valuable, but additional context is needed to determine whether further bitrate reductions meaningfully improve network performance or merely degrade application quality.
By incorporating additional information about queue pressure, loss, recent capacity, and application state, \candsixt{} is able to maintain substantially higher sending rate and media quality than \candfourt{}. The tradeoff is occasionally higher packet loss and retransmissions, particularly under sustained competition. Nevertheless, the resulting improvements in frame rate and resolution suggest that this tradeoff is worthwhile for interactive video applications.

\subsection{On \aqmone{}}
It is important to evaluate how the L4S-oriented controllers would behave when the bottleneck node has yet to employ an ECN-friendly AQM.

\begin{figure}[t]
    \centering
    \includegraphics[width=\linewidth]{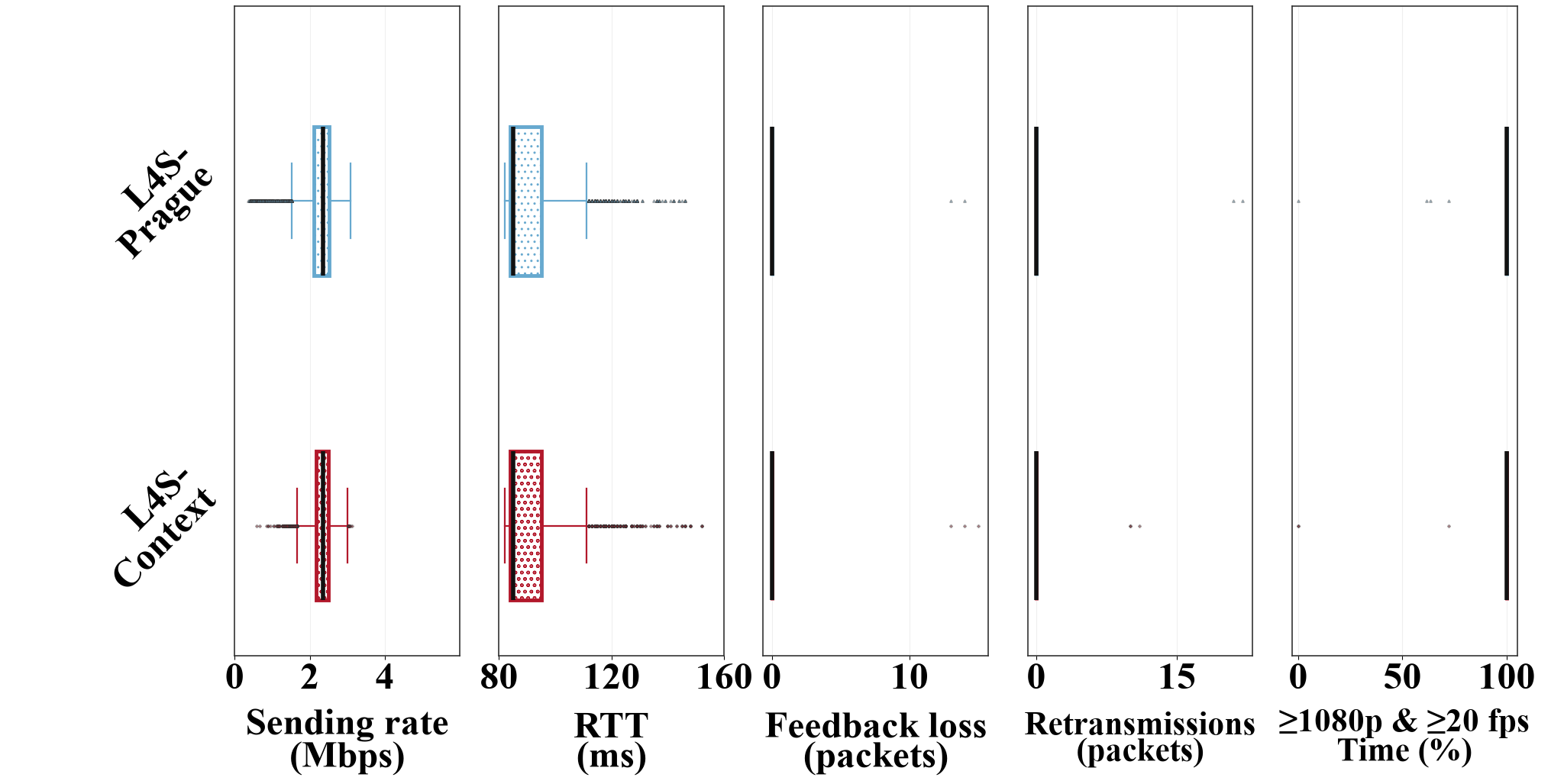}
    \caption{L4S-oriented controllers under severe TCP CUBIC competition on \aqmone{}. Across 20 runs.}
    \Description{The three L4S controllers have similar median sending rate and RTT, \textit{zero} median feedback-reported loss and retransmissions, and a median high-quality fraction of 100 percent.}
    \label{fig:l4s-cubic-fq-codel}
\end{figure}

\boldpara{Finding \#5: FQ-CoDel enables high media quality, with a small increase on latency.} 
Unlike \aqmtwo{}, \aqmone{} isolates flows using per-flow queueing, substantially reducing interference from competing TCP traffic, which protects the WebRTC stream's fair-share bandwidth. 
As a result, under TCP CUBIC competition (Figure~\ref{fig:l4s-cubic-fq-codel}), all L4S-oriented controllers achieve similar operating points, sustaining median sending rates of $2.35$--$2.38$~Mbps and a median high-quality fraction of $100\%$. 
Despite these favorable media results, \aqmone{} does not provide the latency benefits of the L4S-oriented AQMs. Because FQ-CoDel waits for queueing delay to remain above its target before initiating congestion signaling, congestion is reported later than in \aqmtwo{} and \aqmthree{}. Consequently, the L4S-oriented controllers have higher tail RTTs on \aqmone{} (117~ms p95 RTT) than on \aqmtwo{} and \aqmthree{} (99~ms p95 RTT). This trend is more apparent when the competing traffic is UDP (\S\ref{sec:appendix-udp}).
Overall, however, these results suggest that FQ-CoDel is highly effective at preserving media quality.

\subsection{Summary}
\label{sec:l4s_controller_analysis}
Designing a controller around ECN gives the sender a direct way to respond to early congestion marks. It still has to decide how far to cut its rate. When marks kept arriving, the Prague-based controller could keep reducing its rate until it sent too little to sustain high-quality video. The context-aware controller used queue pressure and recent capacity alongside the marks to judge how much further to cut. This helped it sustain higher resolution and frame rate while keeping median RTT low.

L4S-oriented controllers exhibit reasonable performance on \aqmone{} as well. The CE marks arrive later and less frequently compared to \aqmtwo{} and \aqmthree{}. However, this has little effect on sending rate or delivered video. In fact, \aqmone{}'s per-flow queue seems to protect WebRTC traffic quite well.

\section{\baseline{} vs. \candsixt{}}
\label{sec:gcc-vs-l4s-cubic-udp}

\begin{figure*}[t]
\centering
\includegraphics[width=\linewidth]{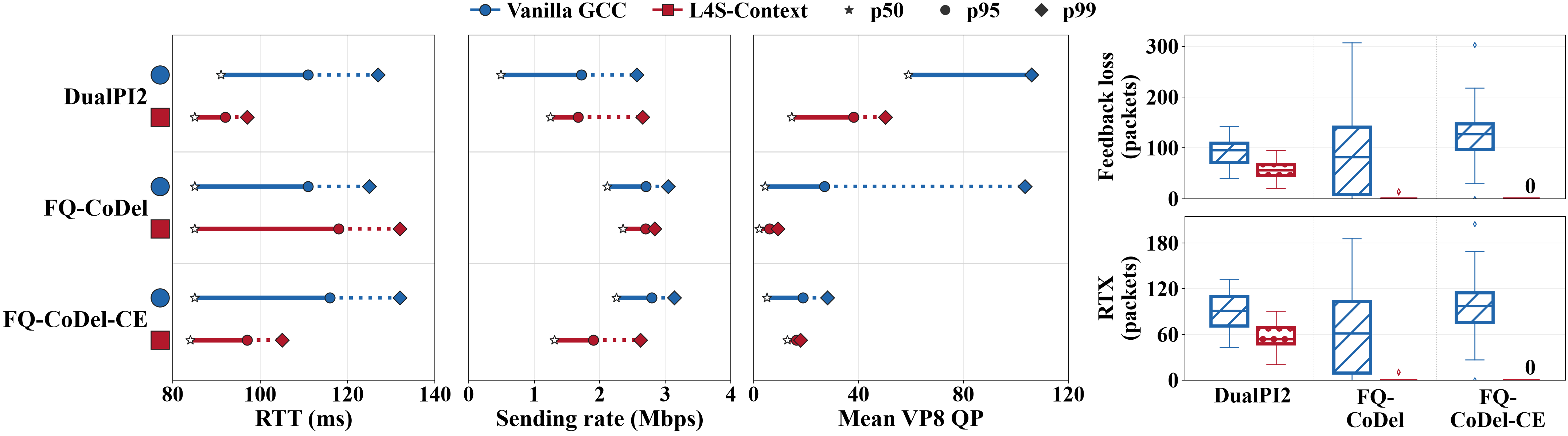}
\caption{Performance of \baseline{} and \candsixt{}
under severe TCP CUBIC competition.}
\Description{Percentile panels compare RTT, Sending rate, and QP across
the three AQMs. Boxplots compare feedback-reported loss and
retransmissions across the 20 runs per condition.}
\label{fig:gcc-l4s-cubic-transport-metrics}
\end{figure*}

\begin{figure}[t]
\centering
\includegraphics[width=0.99\linewidth]{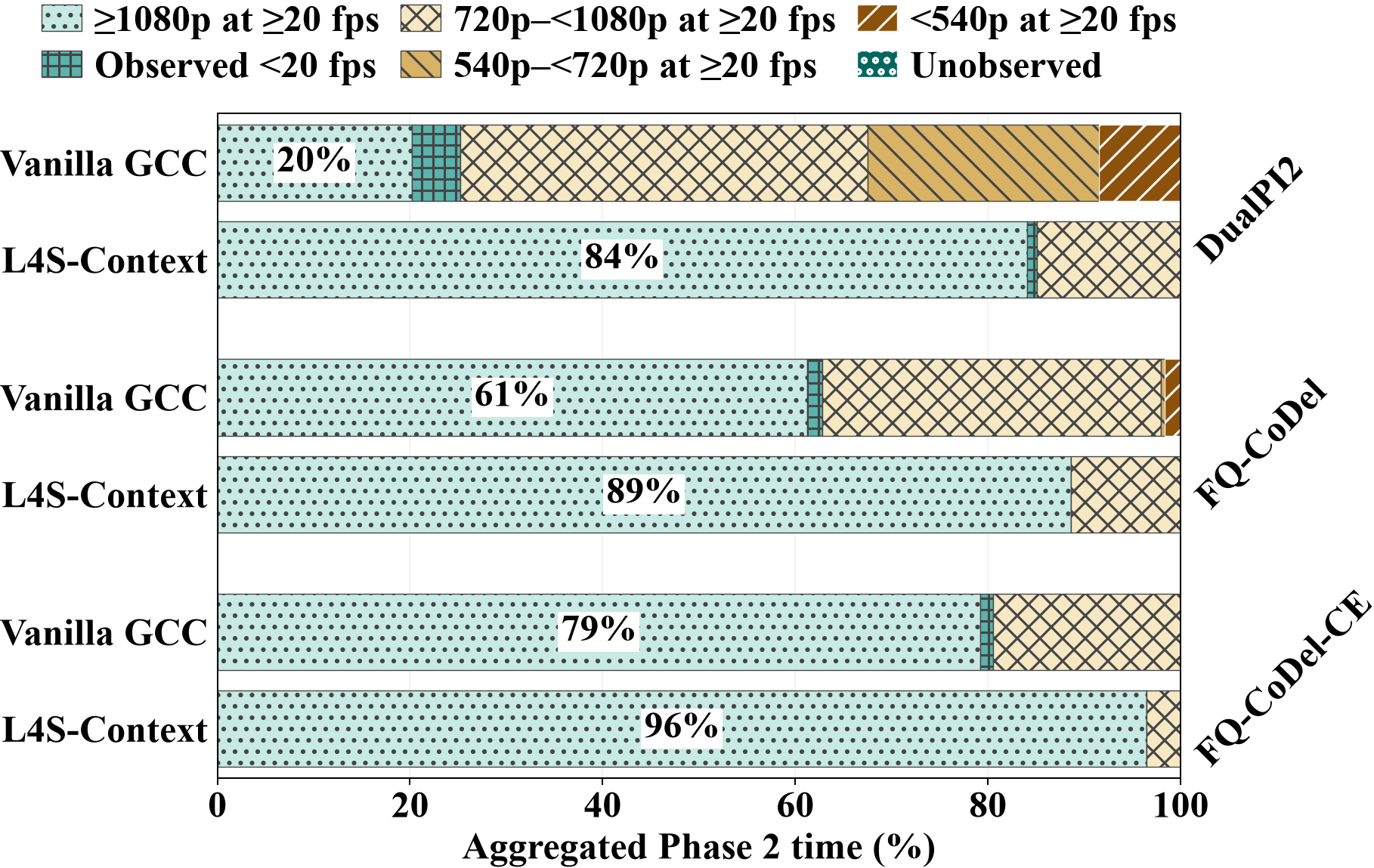}
\caption{Resolution occupancy under severe TCP CUBIC Competition.}
\Description{Stacked bars show resolution occupancy,
low-frame-rate time, and unobserved time.}
\label{fig:gcc-l4s-cubic-resolution}
\end{figure}

Next, we compare \baseline{} and \candsixt{} side-by-side, as they represent the most versatile controllers within their respective design families. We evaluate both controllers under identical bottleneck and cross-traffic conditions, using 20 independent runs for each controller-condition combination. Figures~\ref{fig:gcc-l4s-cubic-transport-metrics} and~\ref{fig:gcc-l4s-cubic-resolution} present the results under severe TCP CUBIC competition. Table~\ref{tab:gcc-l4s-cubic-performance} summarizes how estimated p95 queueing delay, video payload bitrate (excludes retransmissions and header, distinct from the plotted sending rate), and time meeting both video targets change from \baseline{} to \candsixt{} across the three AQMs.

\begin{table}[t]
\centering
\caption{Performance under severe TCP CUBIC competition (20 runs per controller--AQM pair). Arrows show \baseline{} $\rightarrow$ \candsix{}. Parentheses give the relative reduction in estimated queueing delay, relative change in sent video payload bitrate, and percentage-point (pp) gain in time at $\geq$1080p and $\geq$20~fps.}
\label{tab:gcc-l4s-cubic-performance}
\small
\setlength{\tabcolsep}{3pt}
\resizebox{\columnwidth}{!}{%
\begin{tabular}{@{}lccc@{}}
\toprule
\textbf{AQM}
  & \shortstack{\textbf{Est.\ p95 queue}\\\textbf{delay (ms)}}
  & \shortstack{\textbf{Video payload}\\\textbf{(Mbps)}}
  & \shortstack{\textbf{Time at $\geq$1080p}\\
                \textbf{and $\geq$20~fps (\%)}} \\
\midrule
\aqmtwo{}
& \shortstack{$27.4 \to 7.4$\\
  \textcolor[HTML]{1B9E77}{\textbf{(+72.9\%)}}}
& \shortstack{$0.49 \to 1.15$\\
  \textcolor[HTML]{1B9E77}{\textbf{(+134.1\%)}}}
& \shortstack{$20.2 \to 84.1$\\
  \textcolor[HTML]{1B9E77}{\textbf{(+63.9~pp)}}} \\
\midrule
\aqmone{}
& \shortstack{$24.9 \to 34.9$\\
  \textcolor[HTML]{D95F02}{\textbf{(-40.0\%)}}}
& \shortstack{$1.98 \to 2.15$\\
  \textcolor[HTML]{1B9E77}{\textbf{(+8.9\%)}}}
& \shortstack{$61.2 \to 88.6$\\
  \textcolor[HTML]{1B9E77}{\textbf{(+27.4~pp)}}} \\
\midrule
\aqmthree{}
& \shortstack{$31.8 \to 12.8$\\
  \textcolor[HTML]{1B9E77}{\textbf{(+59.6\%)}}}
& \shortstack{$2.04 \to 1.19$\\
  \textcolor[HTML]{D95F02}{\textbf{(-41.6\%)}}}
& \shortstack{$79.2 \to 96.5$\\
  \textcolor[HTML]{1B9E77}{\textbf{(+17.3~pp)}}} \\
\bottomrule
\end{tabular}%
}
\end{table}

\begin{figure*}[t]
\centering
\captionsetup[subfigure]{font=scriptsize}
\begin{subfigure}[t]{0.49\linewidth}
\includegraphics[width=\linewidth]{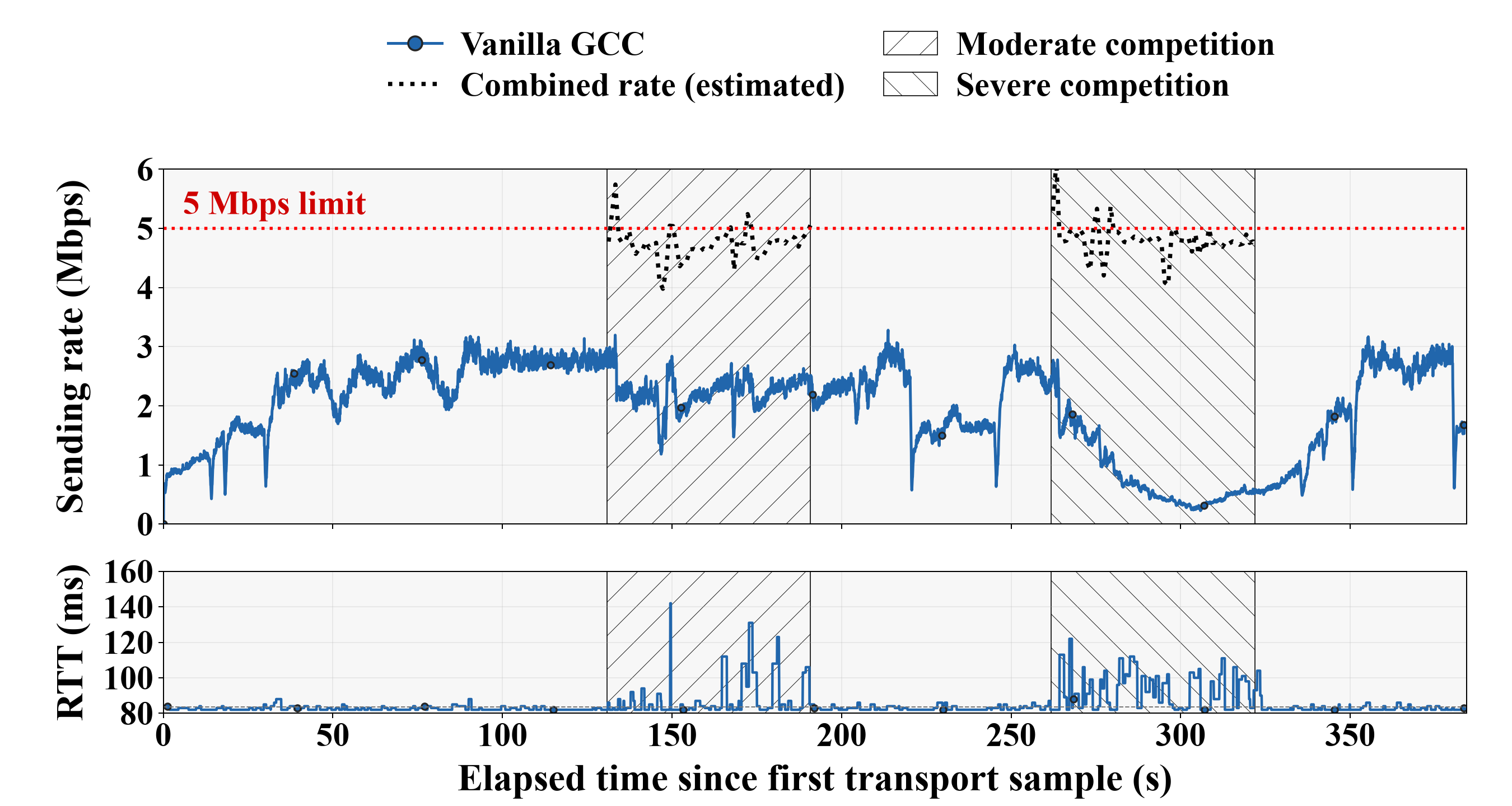}
\caption{\baseline{}.}
\label{fig:gccrun-dualpi2}
\end{subfigure}\hfill
\begin{subfigure}[t]{0.49\linewidth}
\includegraphics[width=\linewidth]{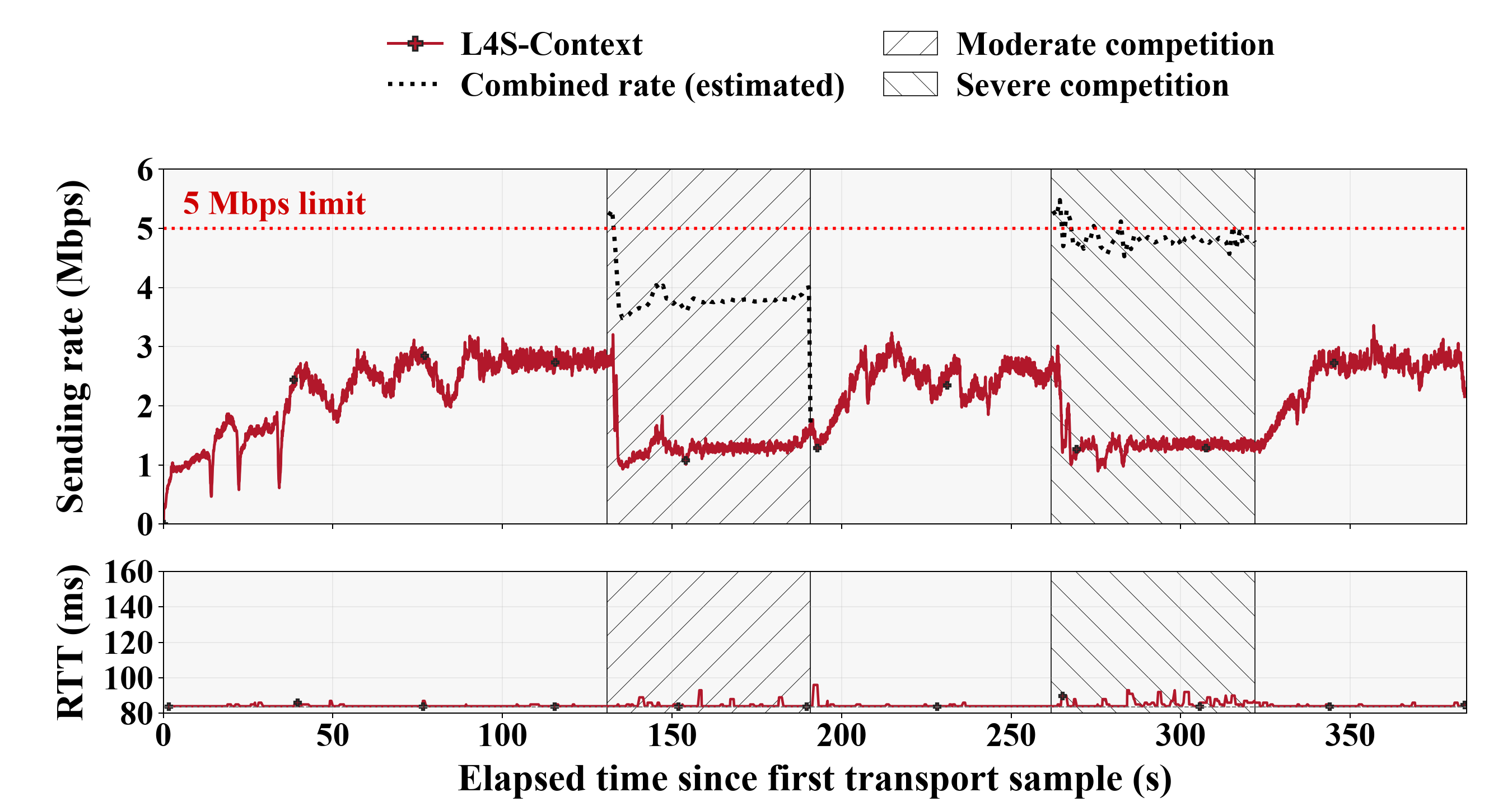}
\caption{\candsixt{}.}
\label{fig:l4srun-dualpi2}
\end{subfigure}
\caption{Illustrative sending-rate and RTT timelines for
\baseline{} and \candsixt{} calls on \aqmtwo{} under TCP CUBIC
competition.}
\Description{The two timelines show WebRTC sending rate, RTT, and estimated combined rate during the moderate and severe competition intervals.} \label{fig:gcc-l4s-run-cubic-dualpi2}
\end{figure*}

\boldpara{Finding \#6. On \aqmtwo{}, \candsixt{} outperforms \baseline{}.}
Table~\ref{tab:gcc-l4s-cubic-performance}'s first row summarizes the comparison. It 
shows that under severe TCP CUBIC competition, \candsixt{} significantly lowers tail RTT and increases time at $\geq$1080p and $\geq$20~fps ($20.2\%$ to $84.1\%$). 
Figure~\ref{fig:gcc-l4s-cubic-transport-metrics} shows that \candsixt{} also has tighter bounds on RTT and sending rate, exhibiting better stability than \baseline{}. The mean VP8 quantization parameter is also lower for \candsixt{}.

\textit{Analysis.}
Figure~\ref{fig:gcc-l4s-run-cubic-dualpi2} illustrates the difference between controllers with a representative run. 
As severe congestion starts, the sending rate of \baseline{} declines over the next several tens of seconds, reaching a median rate of $0.35$~Mbps, with a partial recovery to about $0.5$--$0.7$~Mbps near the end.

This divergence stems from the mismatch between \aqmtwo{}'s dual-queue architecture and \baseline{}'s delay-based congestion control~\cite{briscoe2017dualpi2}. Because \baseline{} does not use ECN, it is assigned to the classic queue along with TCP CUBIC, where persistent queue occupancy is expected under loss-based traffic. As TCP CUBIC competition grows, queueing delay in the classic queue rises substantially. 
\baseline{} interprets this delay growth as congestion and repeatedly reduces its sending rate, whereas TCP CUBIC continues probing for bandwidth. Consequently, TCP CUBIC captures an increasing share of the bottleneck capacity while \baseline{} suffers elevated loss and degraded video performance.
In contrast, \candsixt{} enters \aqmtwo{}'s prioritized L4S queue, which drains ahead of the classic queue and shields \candsixt{} from TCP CUBIC's push. Although heavy TCP CUBIC load still pushes \aqmtwo{}'s coupled congestion signaling into overload mode, \candsixt{} combines CE history, queue pressure, and recent capacity to prevent excessive rate cuts. As a result, it avoids CE starvation and sustains high-quality video for $84.1\%$ of the interval.

\boldpara{Finding \#7. \candsixt{} sustains high-quality video more consistently on both \aqmone{} and \aqmthree{}.}
On standard \aqmone{}, \candsixt{} substantially improves media quality relative to \baseline{}. The fraction of time meeting on high-quality video increases from $61.2\%$ to $88.6\%$ (Figure~\ref{fig:gcc-l4s-cubic-resolution}), while median retransmissions fall from approximately $60$ packets per run to \textit{zero}. Although the two controllers exhibit similar median RTT, \candsixt{} maintains lower VP8 quantization parameters across all reported percentiles, indicating consistently better encoding quality (Figure~\ref{fig:gcc-l4s-cubic-transport-metrics}).
The improvement persists on \aqmthree{}, though the margin is smaller because \baseline{} already performs well. The time on high-quality video increases from $79.2\%$ to $96.5\%$ (Figure~\ref{fig:gcc-l4s-cubic-resolution}), while tail RTT decreases relative to \baseline{}. Notably, \candsixt{} achieves these gains while operating at a substantially lower median sending rate ($1.30$~Mbps versus $2.25$~Mbps)(Figure~\ref{fig:gcc-l4s-cubic-transport-metrics}). This suggests that the controller is not merely consuming more bandwidth, but is utilizing the available bitrate more effectively to sustain the desired resolution and frame rate.

\textit{Analysis.} 
Both \aqmone{} and \aqmthree{} combine ECN support with per-flow queue isolation, allowing 
the L4S controller to receive congestion signals without being directly impacted by competing TCP queue buildup.
Because \candsixt{} incorporates queue pressure and recent capacity estimates into its response, it remains effective under both signaling regimes. Earlier signaling provides more opportunity to prevent queue growth, which explains the lower tail RTT observed on \aqmthree{}. The encoder statistics provide an additional insight. On \aqmthree{}, \candsixt{} achieves comparable or better video quality despite operating at a substantially lower bitrate than \baseline{}. Compared with \baseline{}, \candsixt{} exhibits a higher median VP8 quantization parameter but lower p95 and p99 values. This suggests that the encoder applies slightly stronger compression during typical operating periods while avoiding the severe quality degradations that occur during congestion events. As a result, \candsixt{} is able to sustain the target resolution and frame rate more consistently, even with a smaller bitrate budget.

\section{Coexistence and Fairness}
\label{sec:coexistence_fairness}

The preceding experiments examine how each controller responds to competing TCP traffic over a $5$~Mbps bottleneck. We now examine how the two WebRTC calls share a link when they compete with each other. 
In this experiment, we set the bottleneck bandwidth to $4$~Mbps so that the link cannot meet the combined demand of the two calls with the highest quality. 
For each AQM, we test with both start orders---\baseline{} followed by \candsixt{} and vice versa---with $20$ paired runs per order.

\begin{figure*}[t]
    \centering
    \includegraphics[width=0.99\linewidth]{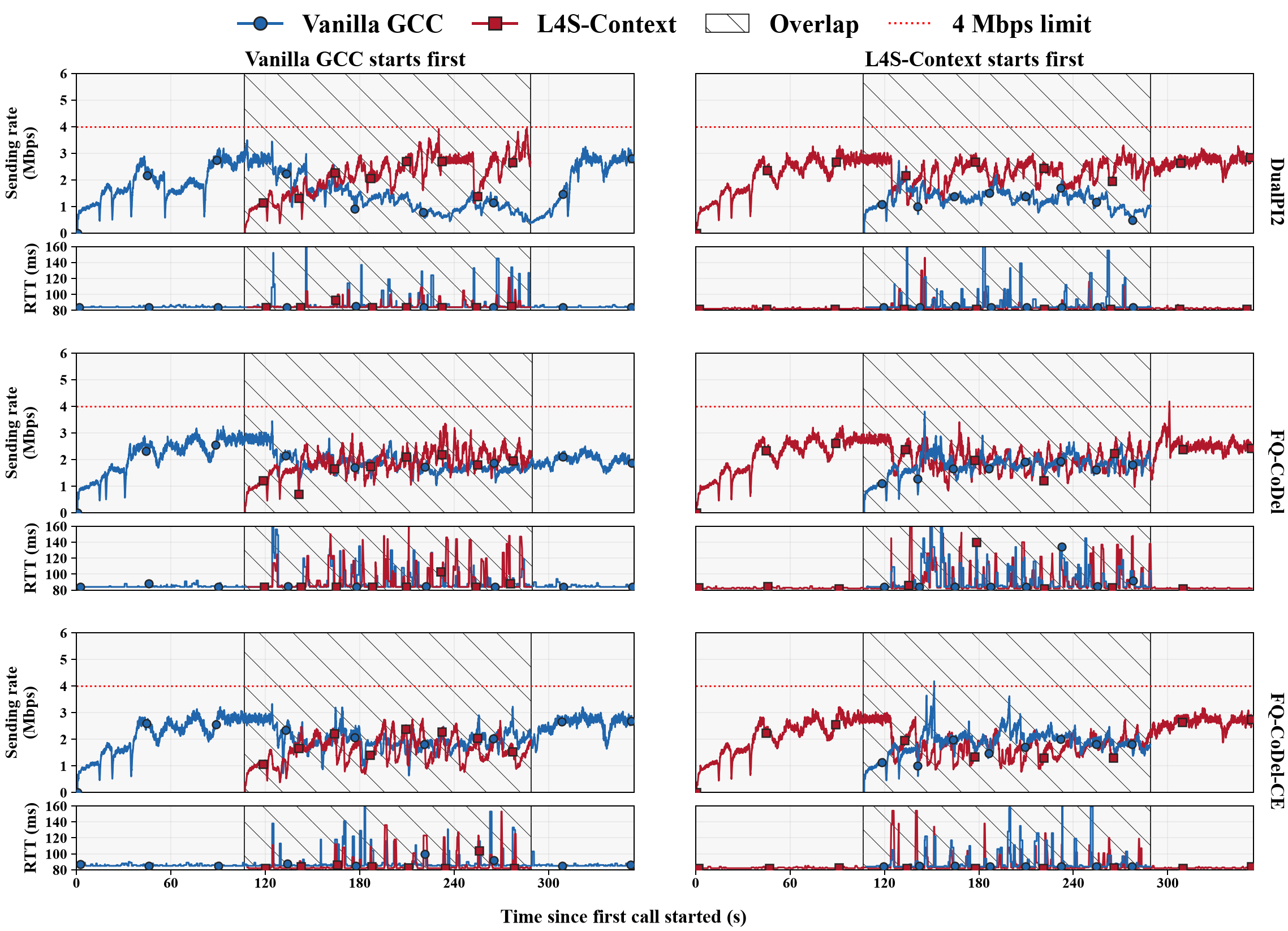}
    \caption{Illustrative single-run timelines across the three AQMs.
    \baseline{} starts first in the left column, and \candsix{} starts
first in the right column.}
    \Description{Sending rate and RTT timelines during the 4 Mbps bottleneck overlap when Vanilla GCC starts first and L4S-Context-Event joins later.}
    \label{fig:both-starting-order-joint-timelines}
\end{figure*}

\begin{figure*}[t]
    \centering
    \includegraphics[width=0.99\linewidth]{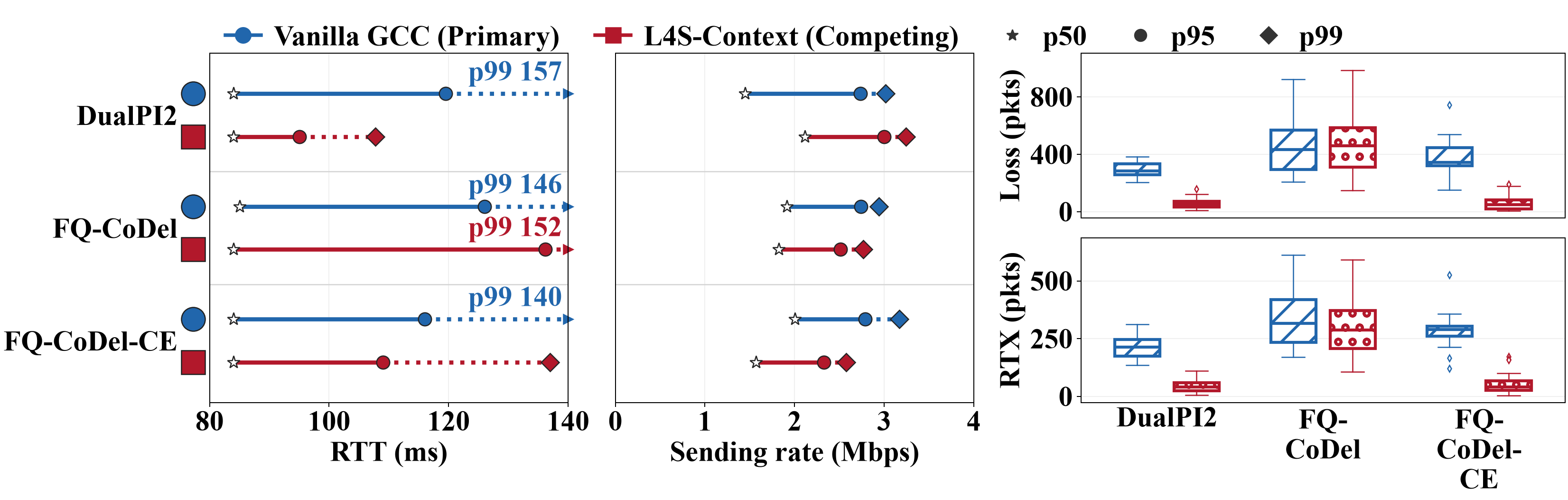}
    \caption{Transport performance across $20$ runs during overlap. \baseline{} starts first.}
    \Description{The three panels compare overlap RTT, sending rate, loss and retransmissions across the three AQMs over 20 runs.}
    \label{fig:gcc-l4s-joint}
\end{figure*}

\begin{figure*}[t]
    \centering
    \includegraphics[width=0.99\linewidth]{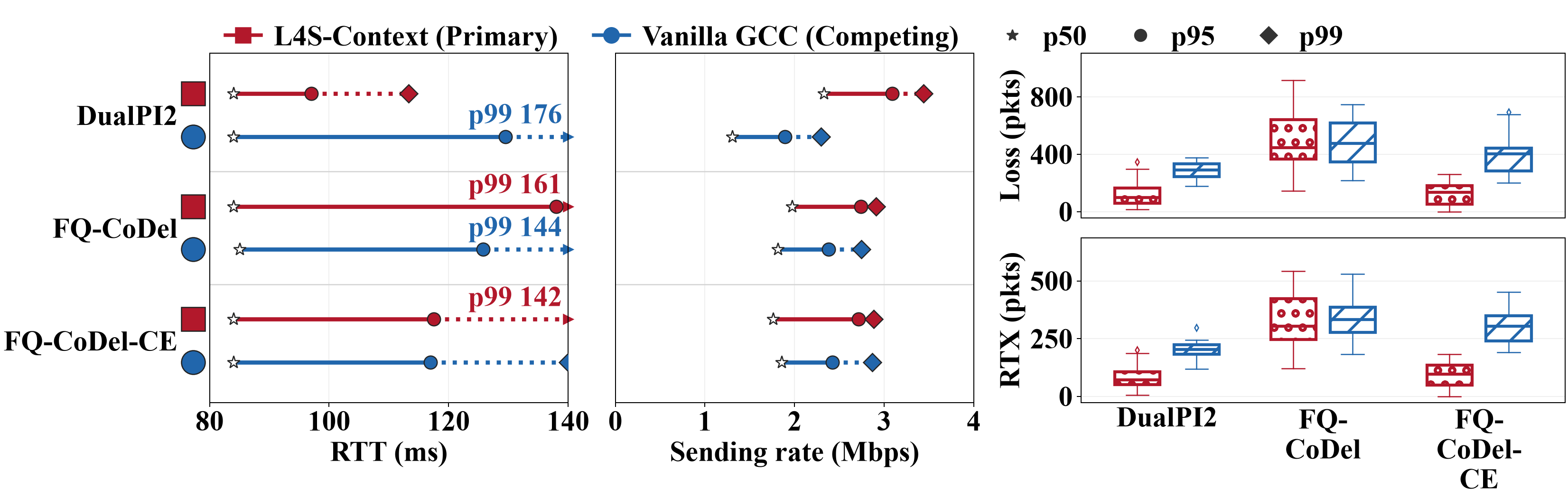}
    \caption{Transport performance across $20$ runs during overlap. \candsix{} starts first.}
    \Description{The three panels compare overlap RTT, sending rate, loss and retransmissions across the three AQMs over 20 runs after reversing the start order.}
    \label{fig:l4s-gcc-joint}
\end{figure*}

Figure~\ref{fig:both-starting-order-joint-timelines} show representative runs.
Figure~\ref{fig:gcc-l4s-joint} and Figure~\ref{fig:l4s-gcc-joint} show aggregated results over 20 runs, focusing on during the $185$ seconds when controllers overlap.

\subsection{Coexistence on \aqmtwo{}}  

\boldpara{Finding \#8. On \aqmtwo{}, \candsixt{} achieves both higher sending rates and lower tail RTTs regardless of which flow starts first.}
When \baseline{} starts first, \candsixt{} shows a median sending rate of approximately $2.1$~Mbps during the overlap period, compared to $1.5$~Mbps for \baseline{}. While the two calls exhibit similar median RTTs, their tail latencies differ substantially. The p99 RTT is about $108$~ms for \candsixt{}, versus $157$~ms for \baseline{} (Figure~\ref{fig:gcc-l4s-joint}).
The performance gap becomes even larger when \candsixt{} starts first (Figure~\ref{fig:l4s-gcc-joint}). In this case, \candsixt{} reaches a median sending rate of approximately $2.3$~Mbps, whereas \baseline{} achieves only $1.3$~Mbps. \candsixt{} also maintains lower tail RTTs. Across both start orders, \candsixt{} consistently experiences fewer packet losses and retransmissions than \baseline{}.

\textit{Analysis.}
The representative timelines show how the controllers share the bandwidth (Figure~\ref{fig:both-starting-order-joint-timelines}). The figures show that the L4S-oriented controller dominates in both cases.
This is because \aqmtwo{} has a dedicated L4S queue for the L4S controller while \baseline{} is assigned to the classic queue. As  the L4S queue gets higher scheduling priority, \candsixt{} takes a bigger share of the bandwidth while \baseline{} backs off due to the increased delay.

\subsection{Coexistence on FQ-CoDel-based AQMs}

\boldpara{Finding \#9. The calls are fair to each other on \aqmone{}
and \aqmthree{}.}
Figure~\ref{fig:gcc-l4s-joint} and Figure~\ref{fig:l4s-gcc-joint} show that, on standard \aqmone{}, the median sending rates are similar to each other in both start orders. 
However, \candsixt{} exhibits higher tail RTT than \baseline{}.

On \aqmthree{}, \candsixt{} sends at a lower median rate than \baseline{} in both start orders. When \baseline{} starts first,
the median rates are about $1.6$~Mbps for \candsixt{} and $2.0$~Mbps for \baseline{}. When \candsixt{} starts first, the rates are $1.76$ and $1.86$~Mbps, respectively.For the \candsixt{} call, switching from standard \aqmone{} to \aqmthree{} also lowers tail RTT, feedback-reported loss, and retransmissions in both start order.

\textit{Analysis.}
Both AQMs schedule the calls from separate per-flow queues, which helps explain why their sending rates are closer than on \aqmtwo{}. The representative timelines show how the calls' sending rates and RTT change after the second call joins on \aqmone{} and on \aqmthree{} (Figure~\ref{fig:both-starting-order-joint-timelines}). The comparison between the two per-flow AQMs also shows what early marking adds. On \aqmthree{}, the shallow CE threshold gives \candsixt{} earlier feedback as delay begins to grow in its own queue. The controller can use that feedback to adjust its rate before the queue builds further. This is consistent with the lower tail RTT and fewer retransmissions we observe for the L4S call on \aqmthree{}.

\subsection{Summary}
The two WebRTC calls achieve closer median sending rates on \aqmone{} and \aqmthree{} in both start orders. On \aqmtwo{}, \candsixt{} sustains a higher median sending rate and lower tail RTT than \baseline{}, even when \baseline{} starts first. This
echoes the \aqmtwo{} result in Section~\ref{sec:gcc-vs-l4s-cubic-udp}, where we tested each controller separately against TCP CUBIC. The same rate and delay advantage is visible when the two WebRTC calls share the bottleneck directly.

\section{Lessons Learned} \label{sec:lessons_learned} 

\boldpara{ECN, L4S, and DualPI2 are not plug-and-play solutions for WebRTC.}
A natural assumption is that earlier and more explicit congestion signals should improve congestion-control decisions. Our results demonstrate that this assumption does not necessarily hold for WebRTC. Across multiple bottleneck AQMs, simply utilizing ECN feedback into either GCC- or Prague-inspired controllers often leads to worse media performance. For example, \candonet{} and \candtwot{} frequently reduced sending rates excessively when paired with \aqmtwo{} and \aqmthree{}. \candfourt{} exhibited similar behavior despite being designed around ECN feedback. These results suggest that ECN signals cannot be treated as a drop-in replacement for existing congestion indicators. Instead, congestion-control algorithms, ECN feedback mechanisms, and AQMs must be designed jointly.

\boldpara{Delay remains a highly effective congestion signal for interactive media.}
Despite the growing support for explicit congestion notification, delay remains exceptionally resilient and effective signal for real-time communication. Across most experimental scenarios, \baseline{} consistently delivered competitive media quality without relying on ECN feedback. GCC's delay-gradient mechanism effectively detects emerging congestion and prevented excessive queue buildup under both conventional and ECN-enabled AQMs. Our findings suggest that rather than replacing delay-based control, future ECN-aware WebRTC controllers should keep delay as one of the primary control inputs for WebRTC. 
This is demonstrated by the performance improvement of \candsixt{} over \candfourt{} after introducing additional signals such as delay. 
This observation may become even more important in practice given the potential for ECN bleaching, sparse CE marking, and inconsistent deployment across Internet paths.

\boldpara{The bottleneck AQM strongly influences whether ECN improves media performance.}
Much of L4S literature focuses on endpoint congestion controller mechanisms. Our results show that the bottleneck AQM plays an equally important role. For example, certain controllers exhibited dramatically different behaviors under DualPI2, FQ-CoDel, and FQ-CoDel with early CE marking (FQ-CoDel-CE). In particular, FQ-CoDel-CE often deliver media quality comparable to or better than DualPI2 while keeping the deployment simplicity of FQ-CoDel. These findings suggest that the ability to notify early congestion may be more important than deploying any specific AQM architecture. Adjusting the CE marking threshold on conventional FQ-CoDel could be an effective alternative in case of the slow deployment progress on next-generation AQMs such as DualPI2 due to challenges associated with upgrading network infrastructure.

\section{Related Work}
\label{sec:related_work}

\boldpara{ECN and L4S in controlled environments and in the wild:}
Previous work has explored L4S performance across both controlled laboratory setups and real-world deployments. BoruOljira et al.~\cite{boruoljira2020validating} validated L4S capacity-sharing behavior and latency dynamics under various Active Queue Management (AQM) schemes (e.g., Dual-queue, single-queue) competing with TCP CUBIC in a controlled testbed. In wild settings, Sarpkaya et al.~\cite{adopt_l4s} evaluated the prevalence of ECN marking and L4S support across the public Internet, while Ben-Ameur et al.~\cite{ben2026measuring} measured the real-world performance of L4S-capable end-user devices on residential broadband networks (e.g., Comcast). Our work focuses specifically on measuring how video conferencing applications perform when ECN and ECN-friendly AQMs become available on the Internet. We also compare the effectiveness of L4S-oriented controllers to state-of-the-art Google Congestion Control (GCC).

\boldpara{ECN and L4S for media applications:}
L4S has also been investigated for interactive and latency-critical media workloads. For instance, L4S has been applied to volumetric video streaming over TCP-based transports~\cite{volumetric}, demonstrating its benefits for bandwidth-intensive traffic, though rate adaptation remains bound to TCP transport semantics. For RTP-based media, Graff et al.~\cite{graff2024improving} evaluated an L4S-compliant variant of SCReAM over emulated cellular links. Similarly, L4Span~\cite{wan2025l4span} integrated L4S mechanisms into Radio Access Networks (RAN) to couple RAN queue states directly with end-to-end latency feedback for interactive NextG applications. Our work focuses more on a non-cellular last mile and is evaluated on a real-world physical global testbed.

\boldpara{ECN in WebRTC congestion control:}
The vast majority of WebRTC deployments rely on Google Congestion Control (GCC), which relies primarily on delay and packet loss signals to adjust transmission rates. Prior research has thoroughly analyzed GCC's delay-based adaptation mechanisms and vulnerabilities under diverse AQM configurations and cross-traffic conditions~\cite{DelayBasedGCC,jansen2018performance,CCAWebRTC}. However, because ECN delivers explicit congestion signals prior to queue build-up or loss, incorporating ECN marks (e.g., via RTCP ECN feedback) into GCC's rate-control loop remains largely unexplored. Prior media efforts have focused either on transport-layer ECN adaptation or alternative RTC controllers like SCReAM and NADA~\cite{graff2024improving,nada,nada_old}, or have evaluated an ECN-driven WebRTC controller against GCC in a 5G/cloud streaming setup~\cite{son2023l4s}, leaving the broader design space across multiple ECN/L4S controller variants, AQMs, and competing traffic open.

\section{Conclusion}
\label{sec:conclusion}

In this paper, we presented a systematic empirical study of ECN and L4S for WebRTC. We evaluated vanilla GCC under three AQM environments and explored four ECN-enabled congestion-control designs spanning both GCC-based extensions and purpose-built L4S-oriented controllers. Our results show that ECN and L4S are not plug-and-play solutions for WebRTC. Simply exposing ECN signals to existing GCC-based controllers often provides little benefit and can even degrade performance. Achieving the latency benefits promised by L4S requires congestion-control algorithms and queue-management schemes to work together. We hope that the lessons and insights from this study help guide the design of future congestion-control mechanisms for real-time interactive applications.

\bibliographystyle{ACM-Reference-Format}
\bibliography{ref.bib}

@misc{www-comcastl4s,
    author = "{Comcast}",
    title="{Comcast Introduces Nation’s First Ultra-Low Lag Xfinity Internet Experience with Meta, NVIDIA, and Valve}",
    Howpublished = {\url{https://corporate.comcast.com/press/releases/comcast-introduces-nations-first-ultra-low-lag-xfinity-internet-experience-with-meta-nvidia-and-valve}},
    month={January},
    year={2025}
}

@misc{apple2025l4s,
  author       = {{Apple Inc.}},
  title        = {Testing and Debugging L4S in Your App},
  year         = {2025},
  howpublished = {Apple Developer Documentation},
  url          = {https://developer.apple.com/documentation/network/testing-and-debugging-l4s-in-your-app},
}

@misc{vodafone2025l4s,
  author       = {{Vodafone Group Plc}},
  title        = {Vodafone and Nokia Achieve World-First Trial of Lag-Busting Technology on Fibre Broadband},
  year         = {2025},
  month        = oct,
  day          = {2},
  howpublished = {Vodafone},
  url          = {https://www.vodafone.com/news/newsroom/technology/vodafone-and-nokia-achieve-world-first-trial-of-lag-busting-technology-on-fibre-broadband},
  note         = {Accessed: October 7, 2026}
}

@misc{telekom2025l4s,
  author       = {{Deutsche Telekom AG}},
  title        = {What is L4S?},
  year         = {2025},
  month        = jul,
  day          = {9},
  howpublished = {Deutsche Telekom},
  url          = {https://www.telekom.com/en/newsroom/latest-updates/erklaerstuecke/2025/07/what-is-l4s},
  note         = {Accessed: October 7, 2026}
}

@misc{charter2026l4s,
  author       = {{Charter Communications, Inc.}},
  title        = {Spectrum Launches Ultra-Low Latency Internet, Delivering Faster Real-Time Connectivity},
  year         = {2026},
  month        = may,
  day          = {18},
  howpublished = {Charter Communications},
  url          = {https://corporate.charter.com/newsroom/spectrum-launches-ultra-low-latency-internet},
}

@inproceedings{dhamija2024large,
  title="{A Large-scale Deployment of DCTCP}",
  author={Dhamija, Abhishek and others},
  booktitle={USENIX Symposium on Networked Systems Design and Implementation (NSDI)},
  pages={239--252},
  year={2024}
}

@misc{rfc3168,
    series =    {Request for Comments},
    number =    3168,
    howpublished =  {RFC 3168},
    publisher = {RFC Editor},
    doi =       {10.17487/RFC3168},
    author =    {Sally Floyd and others},
    title =     {{The Addition of Explicit Congestion Notification (ECN) to IP}},
    pagetotal = 63,
    year =      2001,
    month =     sep,
}

@misc{rfc6679,
    series =    {Request for Comments},
    number =    6679,
    howpublished =  {RFC 6679},
    publisher = {RFC Editor},
    doi =       {10.17487/RFC6679},
    author =    {Magnus Westerlund and others},
    title =     {{Explicit Congestion Notification (ECN) for RTP over UDP}},
    pagetotal = 58,
    year =      2012,
    month =     aug,
}

@misc{rfc8888,
    series =    {Request for Comments},
    number =    8888,
    howpublished =  {RFC 8888},
    publisher = {RFC Editor},
    doi =       {10.17487/RFC8888},
    author =    {Zaheduzzaman Sarker and others},
    title =     {{RTP Control Protocol (RTCP) Feedback for Congestion Control}},
    pagetotal = 13,
    year =      2021,
    month =     jan,
}

@misc{ietf-l4s-arch,
    series =    {Request for Comments},
    number =    9330,
    publisher = {RFC Editor},
    doi =       {10.17487/RFC9330},
    author =    {Bob Briscoe and others},
    title =     {{Low Latency, Low Loss, and Scalable Throughput (L4S) Internet Service: Architecture}},
    pagetotal = 36,
    year =      2023,
    month =     jan,
   
}

@misc{briscoe2017dualpi2,
    series =    {Request for Comments},
    number =    9332,
    howpublished =  {RFC 9332},
    publisher = {RFC Editor},
    doi =       {10.17487/RFC9332},
    author =    {Koen De Schepper and others},
    title =     {{Dual-Queue Coupled Active Queue Management (AQM) for Low Latency, Low Loss, and Scalable Throughput (L4S)}},
    pagetotal = 52,
    year =      2023,
    month =     jan,
   
}

@techreport{ietf-prague-cc,
    number =    {draft-briscoe-iccrg-prague-congestion-control-04},
    type =      {Internet-Draft},
    institution =   {IETF},
    publisher = {Internet Engineering Task Force},
    author =    {Koen De Schepper and others},
    title =     {{Prague Congestion Control}},
    pagetotal = 34,
    year =      2024,
    month =     jul,
    day =       24,
}

@inproceedings{alizadeh2010dctcp,
  title="{Data Center TCP (DCTCP)}",
  author={Alizadeh, Mohammad and others},
  booktitle={ACM SIGCOMM},
  pages={63--74},
  year={2010}
}

@article{webrtc_spec,
  title="{WebRTC - Realtime Communication for the Open Web Platform}",
  author={Blum, Niklas and others},
  journal={Communications of the ACM},
  volume={64},
  number={8},
  pages={50--54},
  year={2021},
  publisher={ACM New York, NY, USA}
}

@techreport{holmer2012gcc,
    number =    {draft-ietf-rmcat-gcc-02},
    type =      {Internet-Draft},
    institution =   {Internet Engineering Task Force},
    publisher = {Internet Engineering Task Force},
    author =    {Stefan Holmer and Henrik Lundin and Gaetano Carlucci and Luca De Cicco and Saverio Mascolo},
    title =     {{A Google Congestion Control Algorithm for Real-Time Communication}},
    pagetotal = 19,
    year =      2016,
    month =     jul,
    day =       8,
}

@inproceedings{ECNwithQUIC,
  title="{ECN with QUIC: Challenges in the Wild}",
  author={Sander, Constantin and Kunze, Ike and Bl{\"o}cher, Leo and Kosek, Mike and Wehrle, Klaus},
  booktitle={ACM Internet Measurement Conference (IMC)},
  pages={540--553},
  year={2023}
}

@ARTICLE{CCAWebRTC,
  title={{Congestion Control for Web Real-time Communication}},
  author={Carlucci, Gaetano and De Cicco, Luca and Holmer, Stefan and Mascolo, Saverio},
  journal={IEEE/ACM Transactions on Networking},
  volume={25},
  number={5},
  pages={2629--2642},
  year={2017},
  publisher={IEEE}
}

@inproceedings{DelayBasedGCC,
  title="{Analysis and Design of the Google Congestion Control for Web Real-time Communication (WebRTC)}",
  author={Carlucci, Gaetano and others},
  booktitle={ACM Multimedia Systems Conference (MMSys)},
  pages={1--12},
  year={2016}
}

@inproceedings{volumetric,
  title="{Low-Latency Volumetric Video Conferencing in Congested Networks Through L4S}",
  author={De Fr{\'e}, Matthias and others},
  booktitle={ACM Multimedia Systems Conference (MMSys)},
  pages={113--123},
  year={2025}
}

@inproceedings{adopt_l4s,
author = {Sarpkaya, Fatih Berkay and others},
title = "{To Adopt or Not to Adopt L4S-Compatible Congestion Control? Understanding Performance in a Partial L4S Deployment}",
  booktitle={International Conference on Passive and Active Network Measurement (PAM)},
  pages={217--246},
  year={2025},
  organization={Springer}
}

@misc{www-fabric,
    key = "fabric",
    title="{FABRIC Portal - FABRIC testbed}",
    Howpublished = {\url{https://portal.fabric-testbed.net}},
}

@article{baldin2020fabric,
  title={{FABRIC: A National-Scale Programmable Experimental Network Infrastructure}},
  author={Baldin, Ilya and Nikolich, Anita and Griffioen, James and Monga, Indermohan Inder S and Wang, Kuang-Ching and Lehman, Tom and Ruth, Paul},
  journal={IEEE Internet Computing},
  volume={23},
  number={6},
  pages={38--47},
  year={2020},
  publisher={IEEE}
}

@article{boruoljira2020validating,
  title={{Validating the Sharing Behavior and Latency Characteristics of the L4S Architecture}},
  author={BoruOljira, Dejene and Grinnemo, Karl-Johan and Brunstrom, Anna and Taheri, Javid},
  journal={ACM SIGCOMM Computer Communication Review},
  volume={50},
  number={2},
  pages={37--44},
  year={2020},
  publisher={ACM New York, NY, USA}
}

@inproceedings{ben2026measuring,
  title={{Measuring Low Latency at Scale: A Field Study of L4S in Residential Broadband}},
  author={Ben-Ameur, Ayoub and Bronzino, Francesco and Schmitt, Paul and Feamster, Nick},
  booktitle={International Conference on Passive and Active Network Measurement (PAM)},
  pages={168--181},
  year={2026},
  organization={Springer}
}

@inproceedings{graff2024improving,
  title={{Improving Cloud Gaming traffic QoS: a comparison between class-based queuing policy and L4S}},
  author={Graff, Philippe and Marchal, Xavier and Cholez, Thibault and Mathieu, Bertrand and Tuffin, St{\'e}phane and Festor, Olivier},
  booktitle={2024 8th Network Traffic Measurement and Analysis Conference (TMA)},
  pages={1--10},
  year={2024},
  organization={IEEE}
}

@article{jansen2018performance,
  title={Performance Evaluation of WebRTC-based Video Conferencing},
  author={Jansen, Bart and Goodwin, Timothy and Gupta, Varun and Kuipers, Fernando and Zussman, Gil},
  journal={ACM SIGMETRICS},
  volume={45},
  number={3},
  pages={56--68},
  year={2018},
  publisher={ACM New York, NY, USA}
}

@article{wan2025l4span,
  title={{L4Span: Spanning Congestion Signaling over NextG Networks for Interactive Applications}},
  author={Wan, Haoran and Jamieson, Kyle},
  journal={ACM CoNEXT},
  volume={3},
  number={CoNEXT4},
  pages={1--25},
  year={2025},
  publisher={ACM New York, NY, USA}
}

@misc{www-libwertc,
    author = "{Google}",
    title="{WebRTC Source from Googlesource.com}",
    Howpublished = {\url{https://webrtc.googlesource.com/src.git/}},
    year={2026},
}

@misc{www-zoom-bw,
    author = "{zoom}",
    title="{Zoom bandwidth requirements}",
    Howpublished = {\url{https://support.zoom.com/hc/en/article?id=zm_kb&sysparm_article=KB0060748&cms_guid=false&lang=en-US}},
    year={2026},
}

@misc{rfc9000,
  series       = {Request for Comments},
  number       = 9000,
  howpublished = {RFC 9000},
  publisher    = {RFC Editor},
  doi          = {10.17487/RFC9000},
  author       = {Jana Iyengar and Martin Thomson},
  title        = {{QUIC: A UDP-Based Multiplexed and Secure Transport}},
  year         = 2021,
  month        = may
}

@misc{rfc9002,
  series       = {Request for Comments},
  number       = 9002,
  howpublished = {RFC 9002},
  publisher    = {RFC Editor},
  doi          = {10.17487/RFC9002},
  author       = {Jana Iyengar and Ian Swett},
  title        = {{QUIC Loss Detection and Congestion Control}},
  year         = 2021,
  month        = may
}

@techreport{cardwell2022bbrv2,
  author      = {Neal Cardwell and Yuchung Cheng and Soheil Hassas Yeganeh and Ian Swett and Van Jacobson},
  title       = {{BBR Congestion Control}},
  institution = {Internet Engineering Task Force},
  type        = {Internet-Draft},
  number      = {draft-cardwell-iccrg-bbr-congestion-control-02},
  year        = {2022},
  month       = {March},
  url =       {https://datatracker.ietf.org/doc/draft-cardwell-iccrg-bbr-congestion-control/02/}
}

@article{tcp_cubic,
author = {Ha, Sangtae and Rhee, Injong and Xu, Lisong},
title = {CUBIC: a new TCP-friendly high-speed TCP variant},
year = {2008},
issue_date = {July 2008},
publisher = {Association for Computing Machinery},
address = {New York, NY, USA},
volume = {42},
number = {5},
issn = {0163-5980},
url = {https://doi.org/10.1145/1400097.1400105},
doi = {10.1145/1400097.1400105},
journal = {SIGOPS Oper. Syst. Rev.},
month = jul,
pages = {64–74},
numpages = {11}
}

@misc{nada,
    series =    {Request for Comments},
    number =    8698,
    howpublished =  {RFC 8698},
    publisher = {RFC Editor},
    doi =       {10.17487/RFC8698},
    url =       {https://www.rfc-editor.org/info/rfc8698/},
    author =    {X. Zhu and R. Pan and M. Ramalho and S. Mena},
    title =     {{Network-Assisted Dynamic Adaptation (NADA): A Unified Congestion Control Scheme for Real-Time Media}},
    pagetotal = 26,
    year =      2020,
    month =     feb,
}

@INPROCEEDINGS{nada_old,
  author={Zhu, Xiaoqing and Pan, Rong},
  booktitle={International Packet Video Workshop}, 
  title={NADA: A Unified Congestion Control Scheme for Low-Latency Interactive Video}, 
  year={2013},
  volume={},
  number={},
  pages={1-8},
  organization={IEEE}
  }

@INPROCEEDINGS{son2023l4s,
  author={Son, Jangwoo and Sanchez, Yago and Hampe, Christian and Schnieders, Dominik and Schierl, Thomas and Hellge, Cornelius},
  booktitle={2023 IEEE International Conference on Multimedia and Expo (ICME)}, 
  title={L4S Congestion Control Algorithm for Interactive Low Latency Applications over 5G}, 
  year={2023},
  volume={},
  number={},
  pages={1002-1007},
  doi={10.1109/ICME55011.2023.00176}
  }

@misc{rfc9768,
    series =    {Request for Comments},
    number =    9768,
    howpublished =  {RFC 9768},
    publisher = {RFC Editor},
    doi =       {10.17487/RFC9768},
    url =       {https://www.rfc-editor.org/info/rfc9768/},
    author =    {B. Briscoe and M. Kühlewind and R. Scheffenegger},
    title =     {{More Accurate Explicit Congestion Notification (AccECN) Feedback in TCP}},
    pagetotal = 58,
    year =      2026,
    month =     apr
}

\clearpage

\appendix

\section{Ethics}
This work does not raise any ethical issues. All measurements are active measurements run on the FABRIC testbed. The authors generate all test traffic. 

\section{Additional Results}
\label{sec:appendix-results}

To confirm that the findings from the main-body TCP CUBIC evaluation (Sections~\ref{sec:gcc_controller_implementation}--\ref{sec:gcc-vs-l4s-cubic-udp}) generalize across diverse competing traffic models, this appendix reports supplementary measurements for unresponsive UDP, model-based TCP BBRv2, and scalable TCP Prague workloads. For each workload, we present $20$-run candidate distributions, joint transport and media outcomes during severe competition, and representative call traces.

\subsection{UDP Measurements}
\label{sec:appendix-udp}
\begin{figure*}[t]
    \centering
    \captionsetup[subfigure]{font=scriptsize,aboveskip=2pt,belowskip=2pt}
    \begin{subfigure}[t]{0.495\linewidth}
        \includegraphics[width=\linewidth]{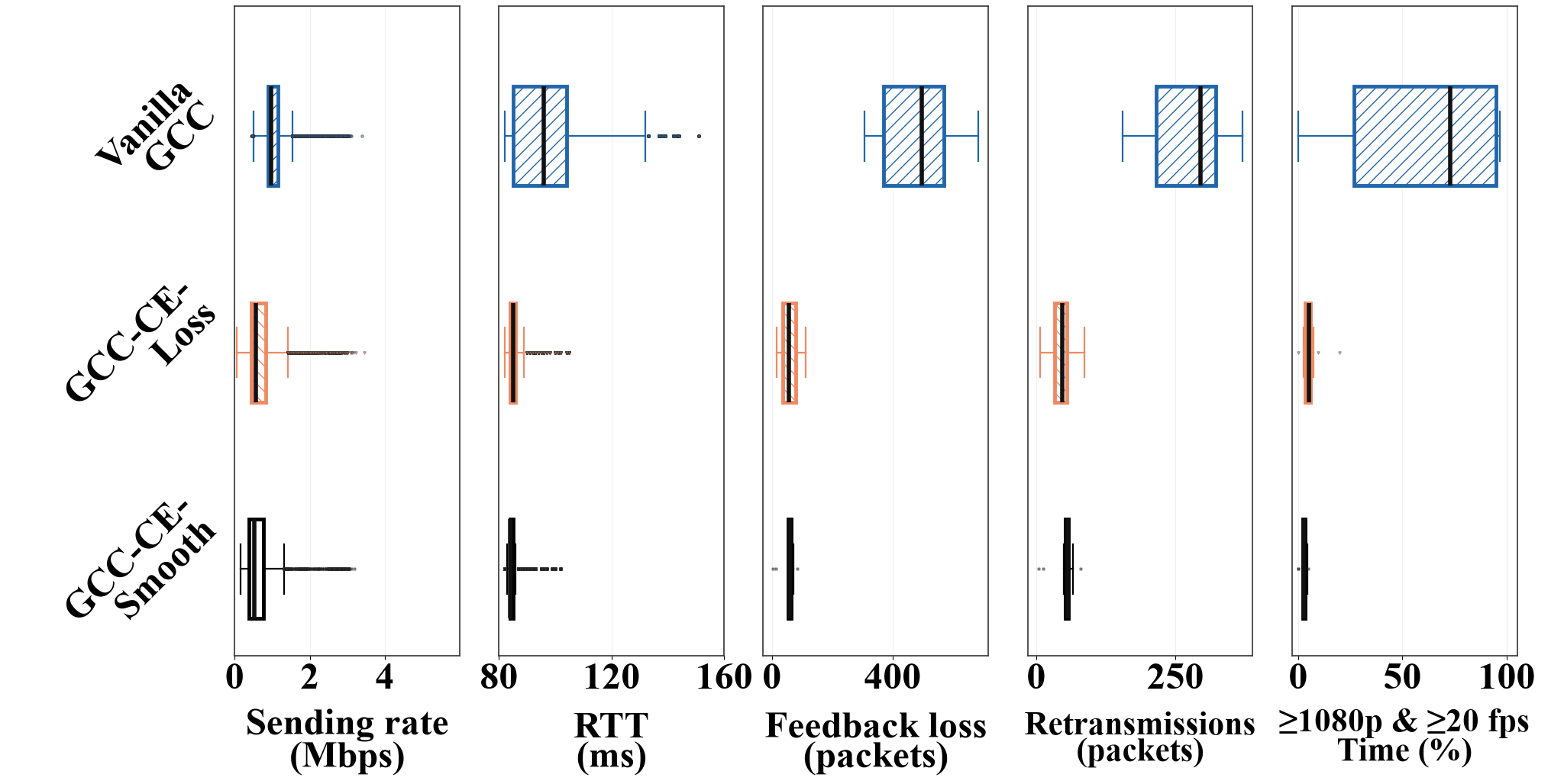}
        \caption{GCC Candidates on \aqmtwo{}.}
        \label{fig:gcc-udp-dualpi2}
    \end{subfigure}\hfill
    \begin{subfigure}[t]{0.495\linewidth}
        \includegraphics[width=\linewidth]{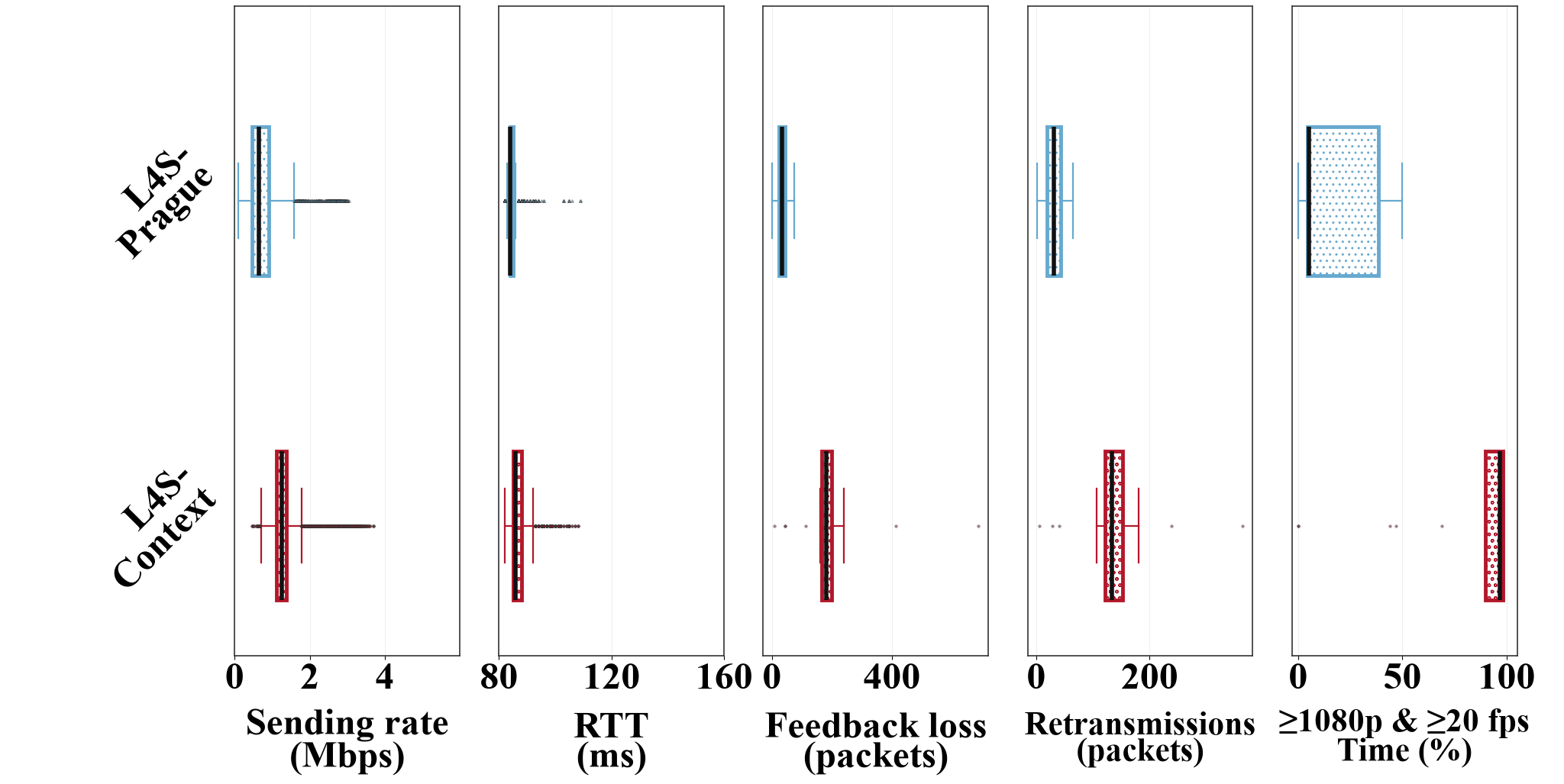}
        \caption{L4S Candidates on \aqmtwo{}.}
        \label{fig:l4s-udp-dualpi2}
    \end{subfigure}

    \vspace{2pt}
    \begin{subfigure}[t]{0.495\linewidth}
        \includegraphics[width=\linewidth]{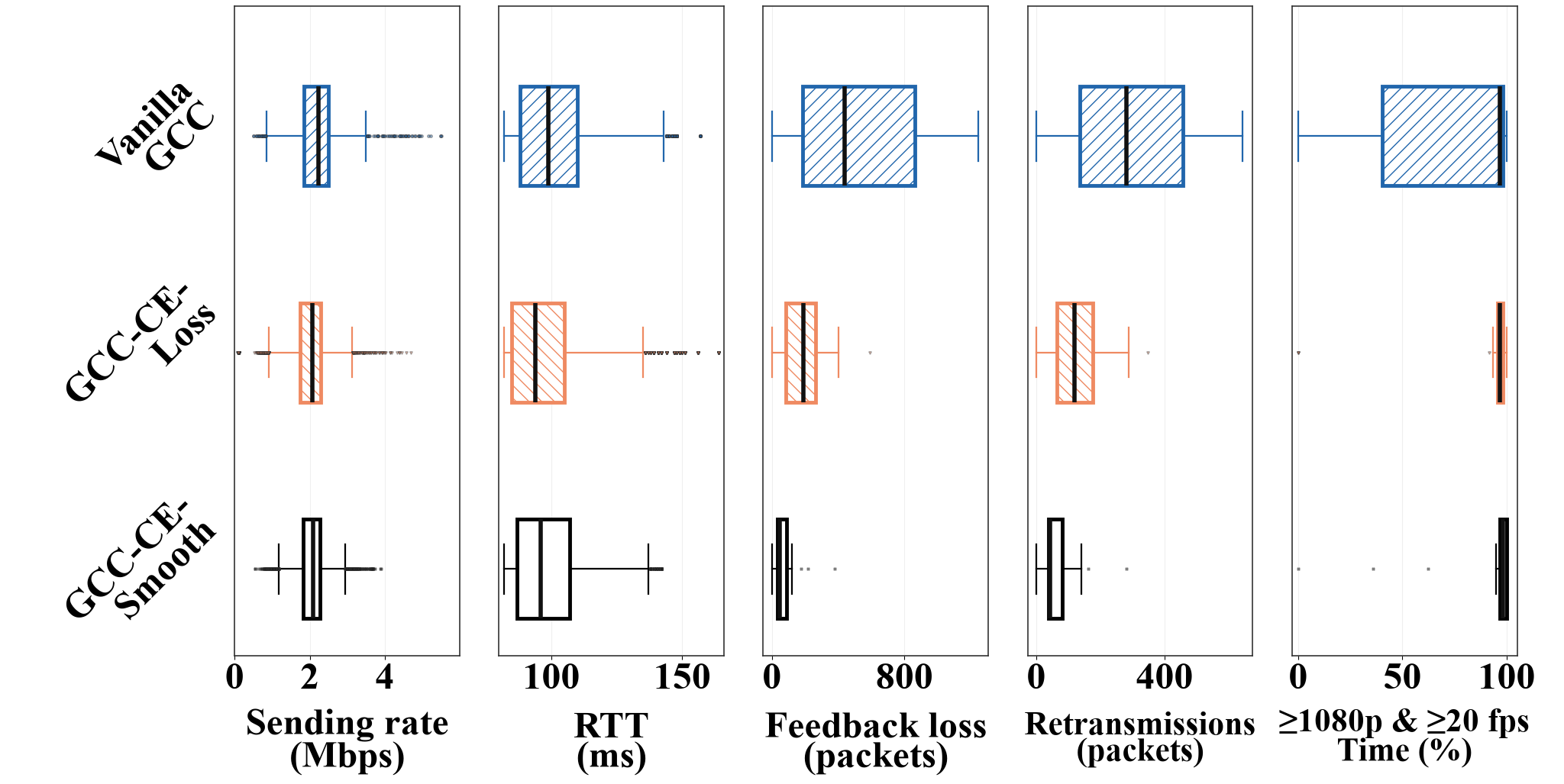}
        \caption{GCC Candidates on \aqmone{}.}
        \label{fig:gcc-udp-fq-codel}
    \end{subfigure}\hfill
    \begin{subfigure}[t]{0.495\linewidth}
        \includegraphics[width=\linewidth]{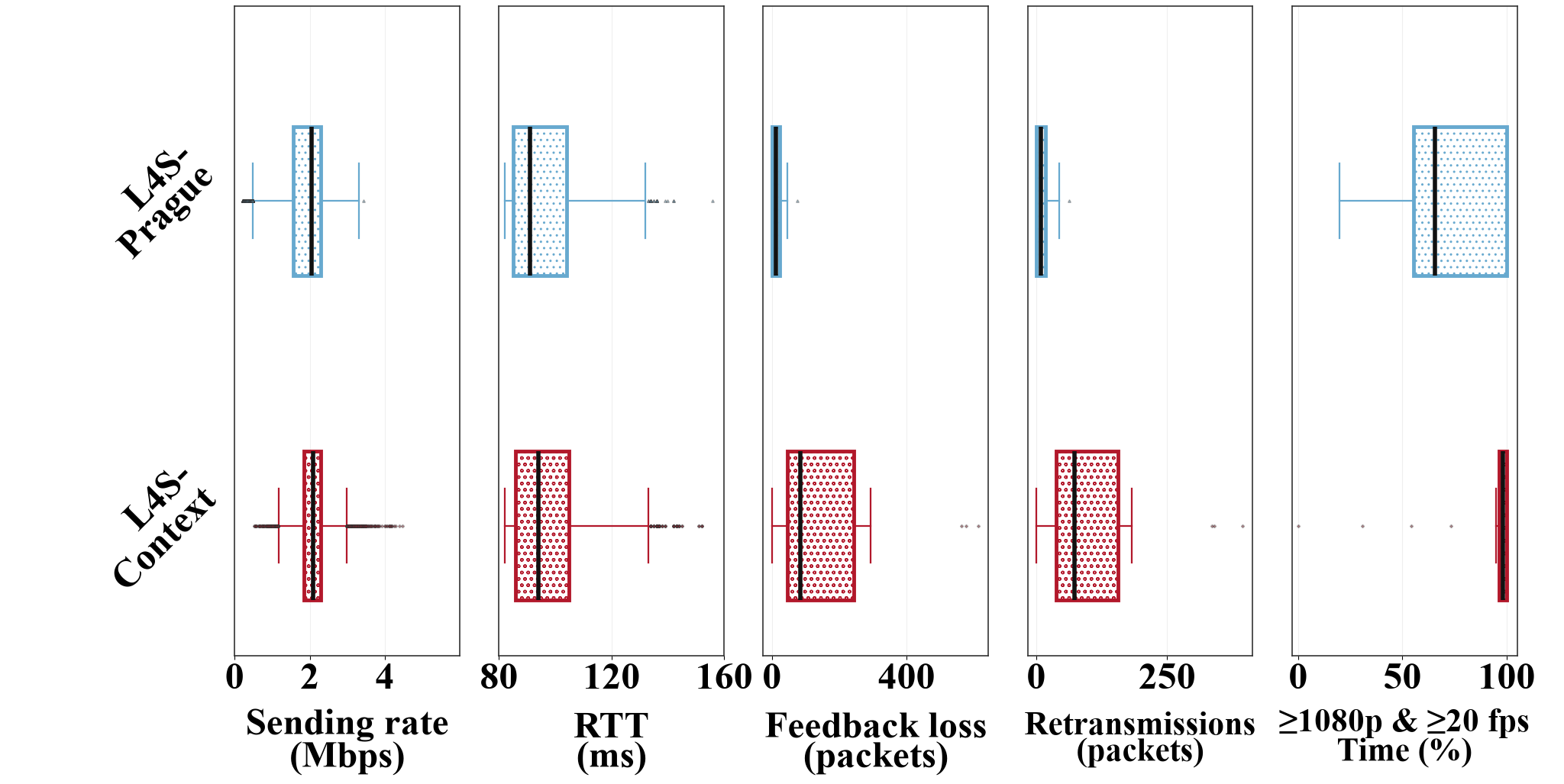}
        \caption{L4S Candidates on \aqmone{}.}
        \label{fig:l4s-udp-fq-codel}
    \end{subfigure}

    \vspace{2pt}
    \begin{subfigure}[t]{0.495\linewidth}
        \includegraphics[width=\linewidth]{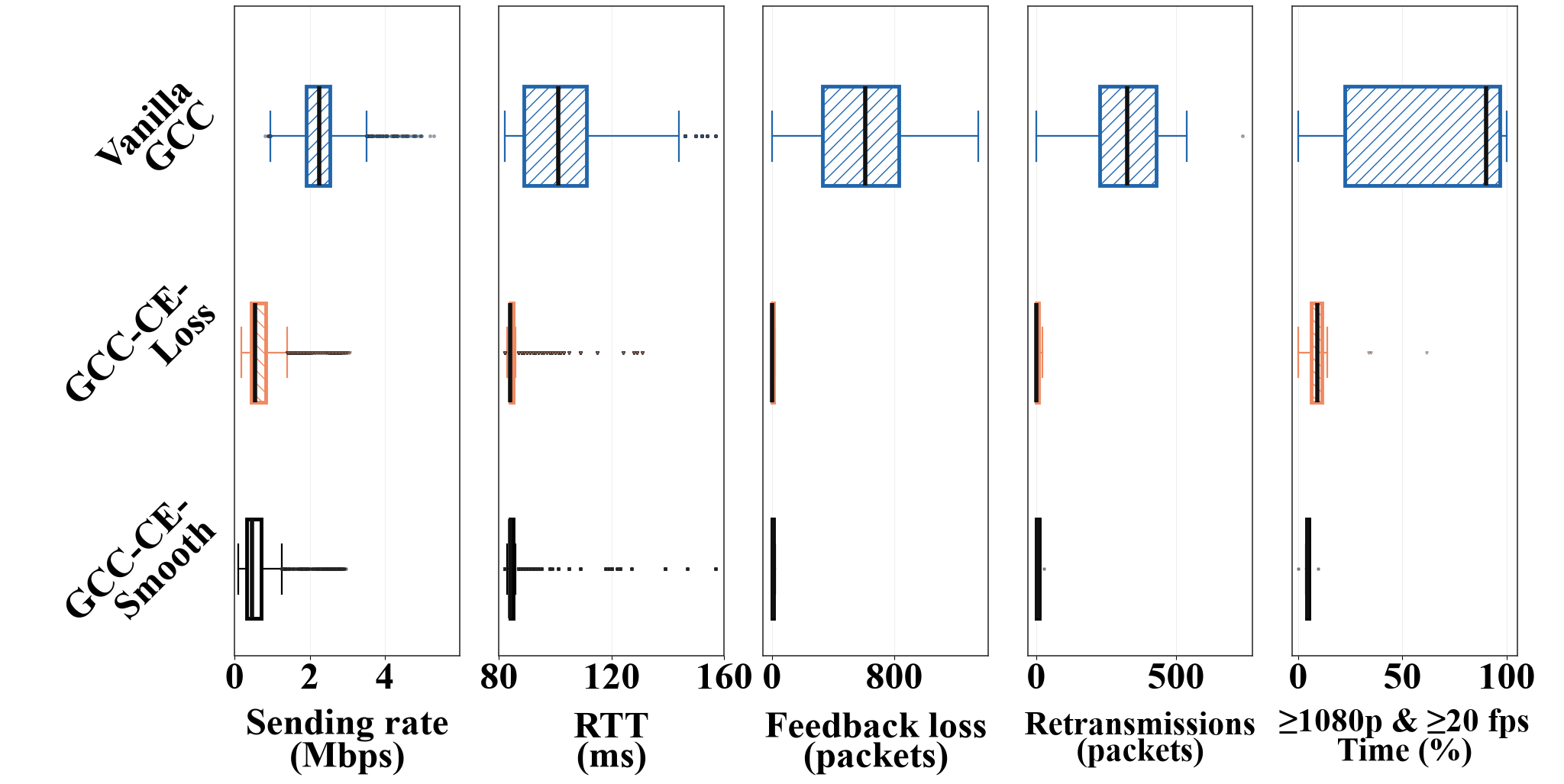}
        \caption{GCC Candidates on \aqmthree{}.}
        \label{fig:gcc-udp-fq-codel-ce}
    \end{subfigure}\hfill
    \begin{subfigure}[t]{0.495\linewidth}
        \includegraphics[width=\linewidth]{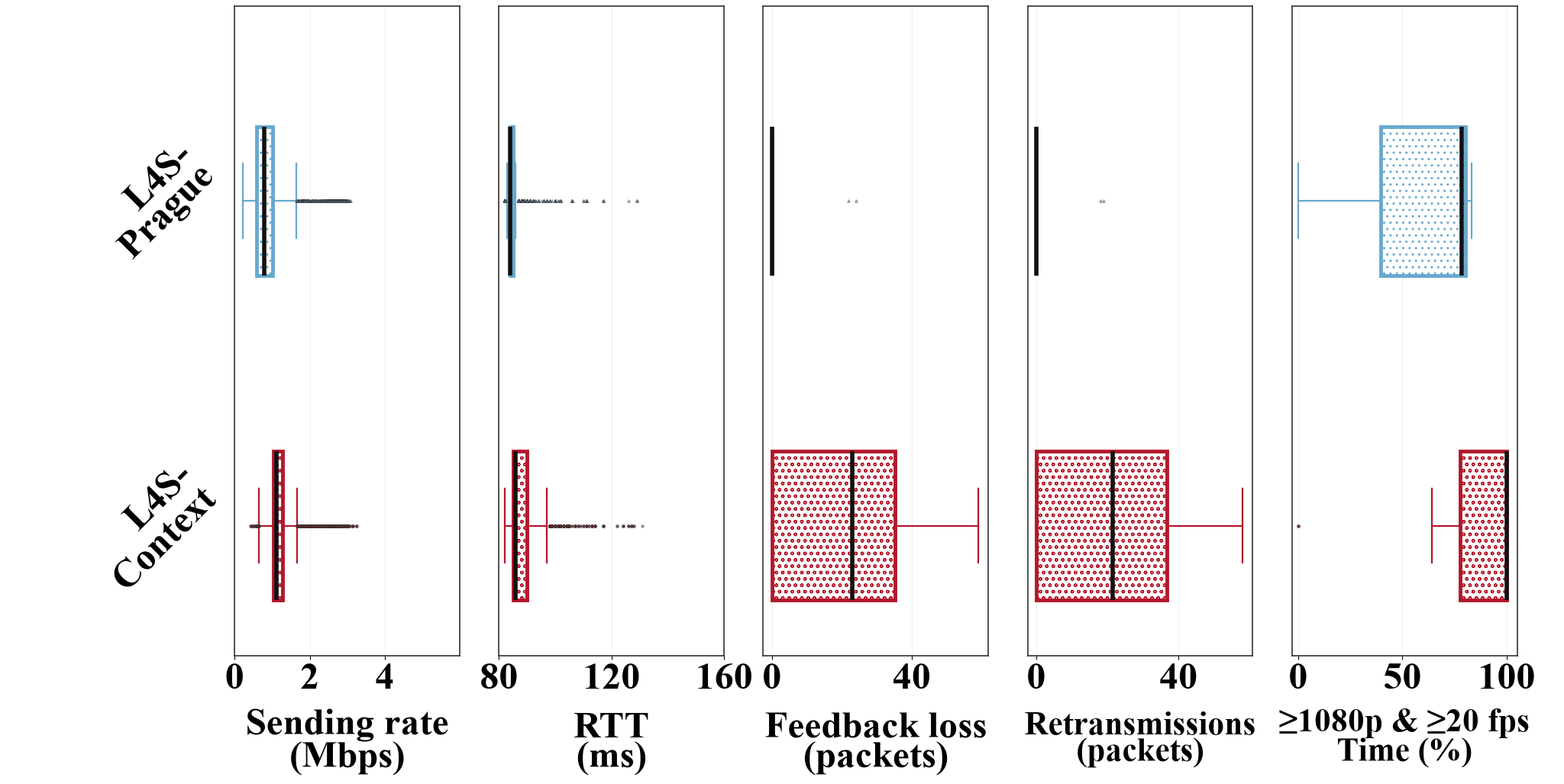}
        \caption{L4S Candidates on \aqmthree{}.}
        \label{fig:l4s-udp-fq-codel-ce-appendix}
    \end{subfigure}
    \caption{Candidate distributions during severe UDP competition across $20$ runs. Each row shows one AQM, and the left and right panels show the GCC and L4S candidates, respectively.}
    \Description{Six boxplot panels comparing GCC and L4S candidates across three queue configurations under UDP competition.}
    \label{fig:gcc-l4s-udp-boxplots}
\end{figure*}

During severe competition, the UDP cross traffic is configured to send at $4$~Mbps and does not back off when the bottleneck becomes
congested. Figure~\ref{fig:gcc-l4s-udp-boxplots} shows how the GCC and L4S candidates perform across the three AQMs over $20$ runs per configuration.

\begin{figure*}[t]
    \centering
    \vspace*{2cm}
    \begin{minipage}[t]{0.49\linewidth}
        \vspace{0pt}
        \centering
        \caption{Performance under severe UDP competition (20 runs per controller--AQM pair). Arrows show \baseline{} $\rightarrow$ \candsixt{}. Parentheses give the relative reduction in estimated queueing delay, relative change in sent video payload bitrate, and percentage-point (pp) gain in time at $\geq$1080p and $\geq$20~fps.}
        \label{tab:gcc-l4s-udp-performance}

        \small
        \setlength{\tabcolsep}{3pt}
        \resizebox{\linewidth}{!}{%
            \begin{tabular}{@{}lccc@{}}
            \toprule
            \textbf{AQM}
              & \shortstack{\textbf{Est.\ p95 queue}\\\textbf{delay (ms)}}
              & \shortstack{\textbf{Video payload}\\\textbf{(Mbps)}}
              & \shortstack{\textbf{Time at $\geq$1080p}\\
                            \textbf{and $\geq$20~fps (\%)}} \\
            \midrule
            \aqmtwo{}
            & \shortstack{\(30.4 \to 9.9\)\\
              \textcolor[HTML]{1B9E77}{\textbf{(+67.4\%)}}}
            & \shortstack{\(0.92 \to 1.14\)\\
              \textcolor[HTML]{1B9E77}{\textbf{(+25.0\%)}}}
            & \shortstack{\(60.4 \to 81.1\)\\
              \textcolor[HTML]{1B9E77}{\textbf{(+20.7~pp)}}} \\
            \midrule
            \aqmone{}
            & \shortstack{\(44.4 \to 40.4\)\\
              \textcolor[HTML]{1B9E77}{\textbf{(+9.0\%)}}}
            & \shortstack{\(2.06 \to 1.90\)\\
              \textcolor[HTML]{D95F02}{\textbf{(-7.5\%)}}}
            & \shortstack{\(69.3 \to 86.9\)\\
              \textcolor[HTML]{1B9E77}{\textbf{(+17.6~pp)}}} \\
            \midrule
            \aqmthree{}
            & \shortstack{\(42.4 \to 15.9\)\\
              \textcolor[HTML]{1B9E77}{\textbf{(+62.5\%)}}}
            & \shortstack{\(2.08 \to 1.02\)\\
              \textcolor[HTML]{D95F02}{\textbf{(-50.8\%)}}}
            & \shortstack{\(63.2 \to 80.7\)\\
              \textcolor[HTML]{1B9E77}{\textbf{(+17.5~pp)}}} \\
            \bottomrule
            \end{tabular}%
        }
    \end{minipage}\hfill
    \begin{minipage}[t]{0.49\linewidth}
        \vspace{0pt}
        \centering
        \includegraphics[width=\linewidth]{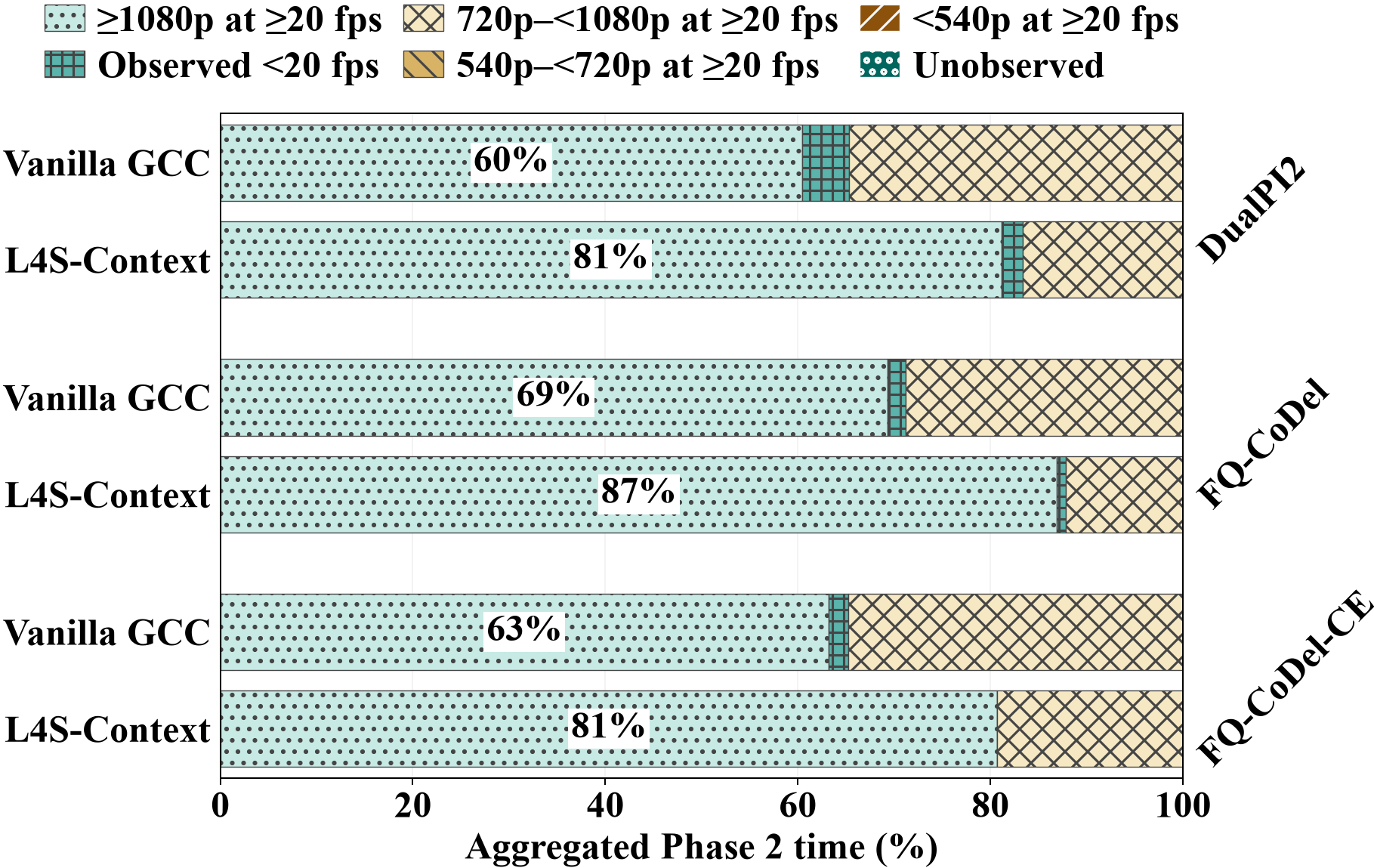}
        \caption{Resolution occupancy at $20$~fps or higher under severe
        UDP competition.}
        \label{fig:gcc-l4s-udp-resolution}
        \Description{Stacked bars showing the fraction of time spent at
        each video resolution at 20 fps or higher under severe UDP
        competition.}
    \end{minipage}
\end{figure*}

\begin{figure*}[t]
    \centering
    \vspace*{2cm}
    \includegraphics[width=\linewidth]{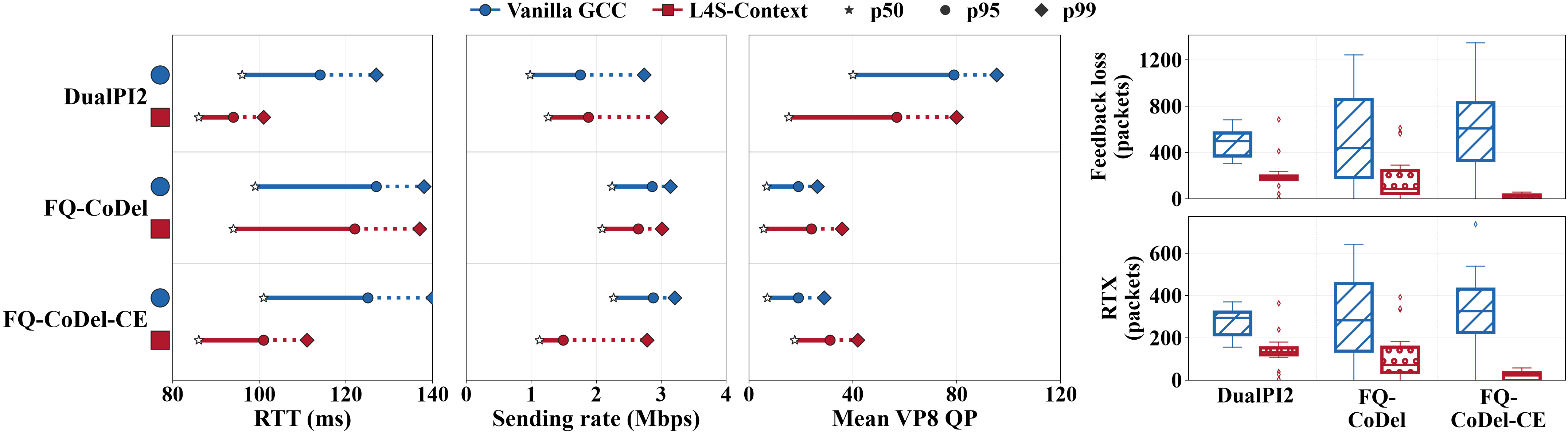}
    \caption{Transport and Encoder metrics of \baseline{} and \candsix{} under severe UDP competition.}
    \Description{Percentile panels compare RTT, sending rate, and mean VP8 QP across the three AQMs, with boxplots of feedback-reported loss and retransmissions.}
    \label{fig:gcc-l4s-UDP-transport}
\end{figure*}

\begin{figure*}[t]
    \centering
    \includegraphics[width=\linewidth]{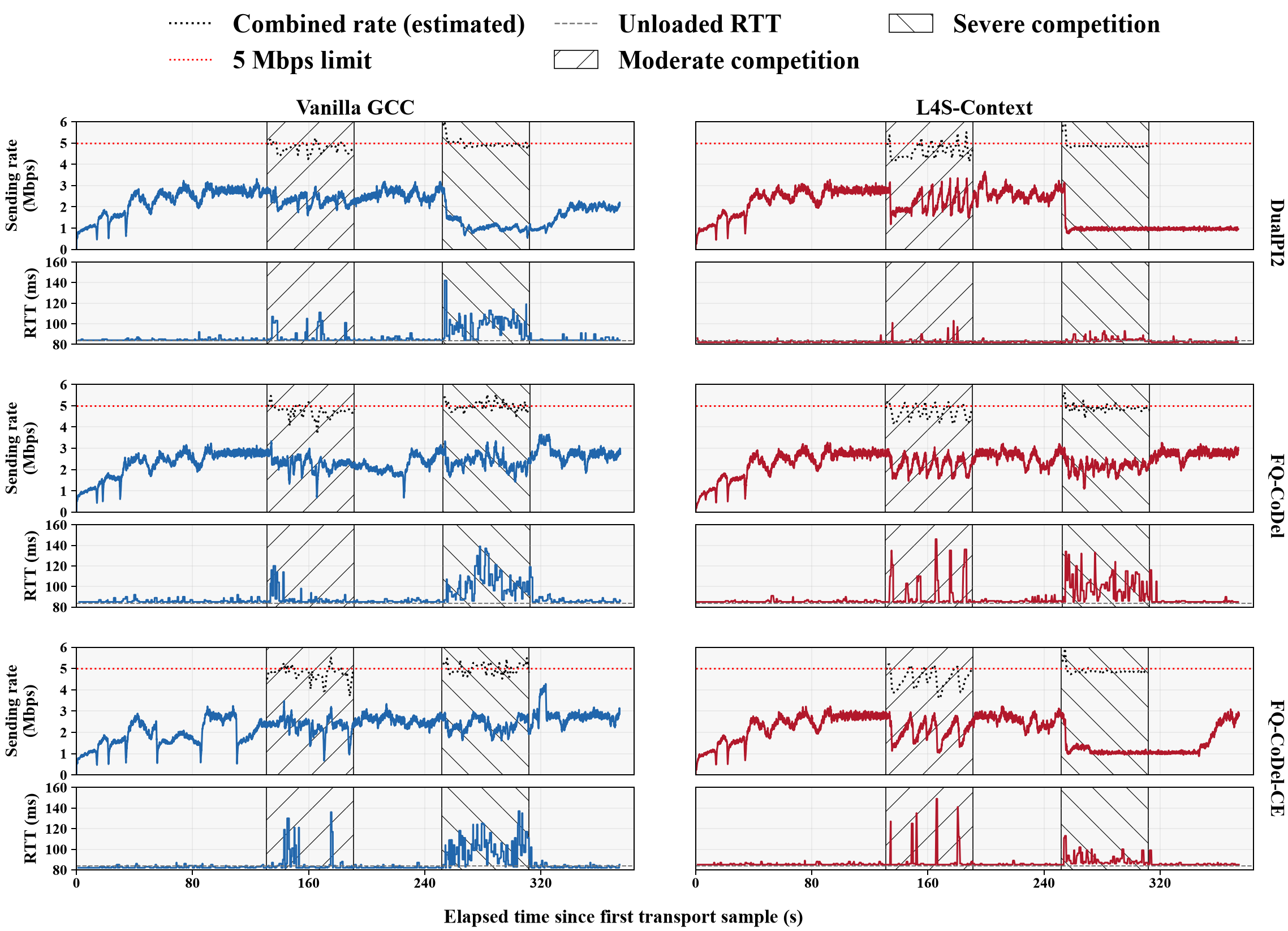}
    \caption{Representative WebRTC calls with UDP cross traffic. Each row compares \baseline{} and \candsix{} on the same AQM.}
    \Description{Sending rate and RTT time series for two controllers under UDP competition across three queue configurations.}
    \label{fig:gcc-l4s-run-udp-all-aqm}
\end{figure*}

\boldpara{Transport and media performance under UDP competition.} Figure~\ref{fig:gcc-l4s-UDP-transport} compares the transport and encoder outcomes for \baseline{} and \candsix{}. Figure~\ref{fig:gcc-l4s-udp-resolution} shows resolution occupancy at $20$~fps or higher, and Figure~\ref{fig:gcc-l4s-run-udp-all-aqm} shows representative sending-rate and RTT traces for each AQM. Table~\ref{tab:gcc-l4s-udp-performance} shows that \candsix{} reduces estimated p95 queueing delay and spends more time at $\geq$1080p and $\geq$20~fps on all three AQMs. On \aqmtwo{}, where \baseline{} shares the Classic queue with UDP and \candsix{} uses the L4S queue, estimated p95 queueing delay falls from $30.4$ to $9.9$~ms. On \aqmone{} and \aqmthree{}, per-flow scheduling separates the call's queue from the UDP queue. On both AQMs, \candsix{} meets the video thresholds more often at a lower video payload bitrate.

\subsection{TCP BBRv2 Measurements}
\label{sec:appendix-bbrv2}

\begin{figure*}[t]
    \centering
    \captionsetup[subfigure]{font=scriptsize,aboveskip=2pt,belowskip=2pt}
    \begin{subfigure}[t]{0.495\linewidth}
        \includegraphics[width=\linewidth]{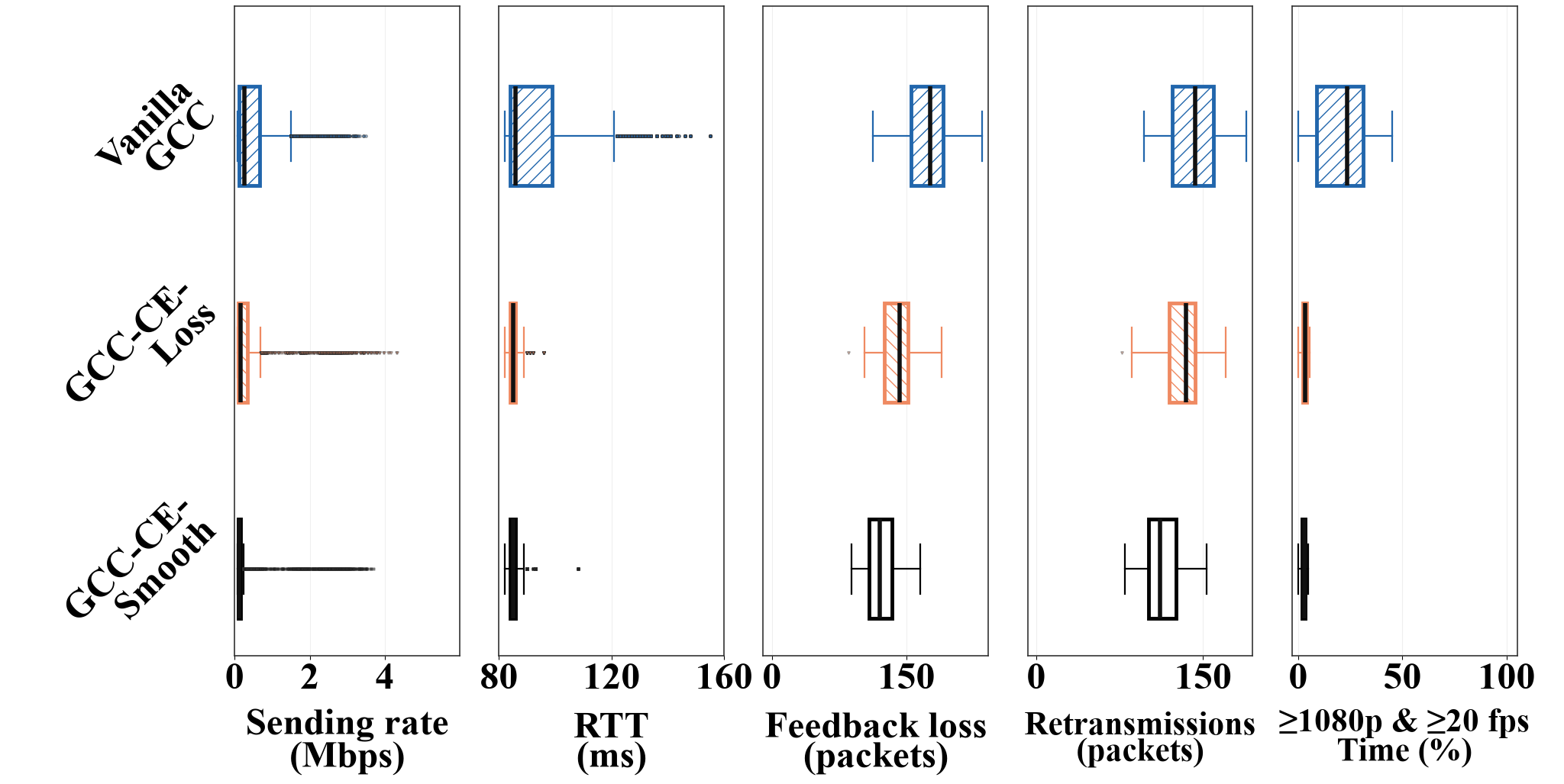}
        \caption{GCC Candidates on \aqmtwo{}.}
        \label{fig:gcc-bbrv2-dualpi2}
    \end{subfigure}\hfill
    \begin{subfigure}[t]{0.495\linewidth}
        \includegraphics[width=\linewidth]{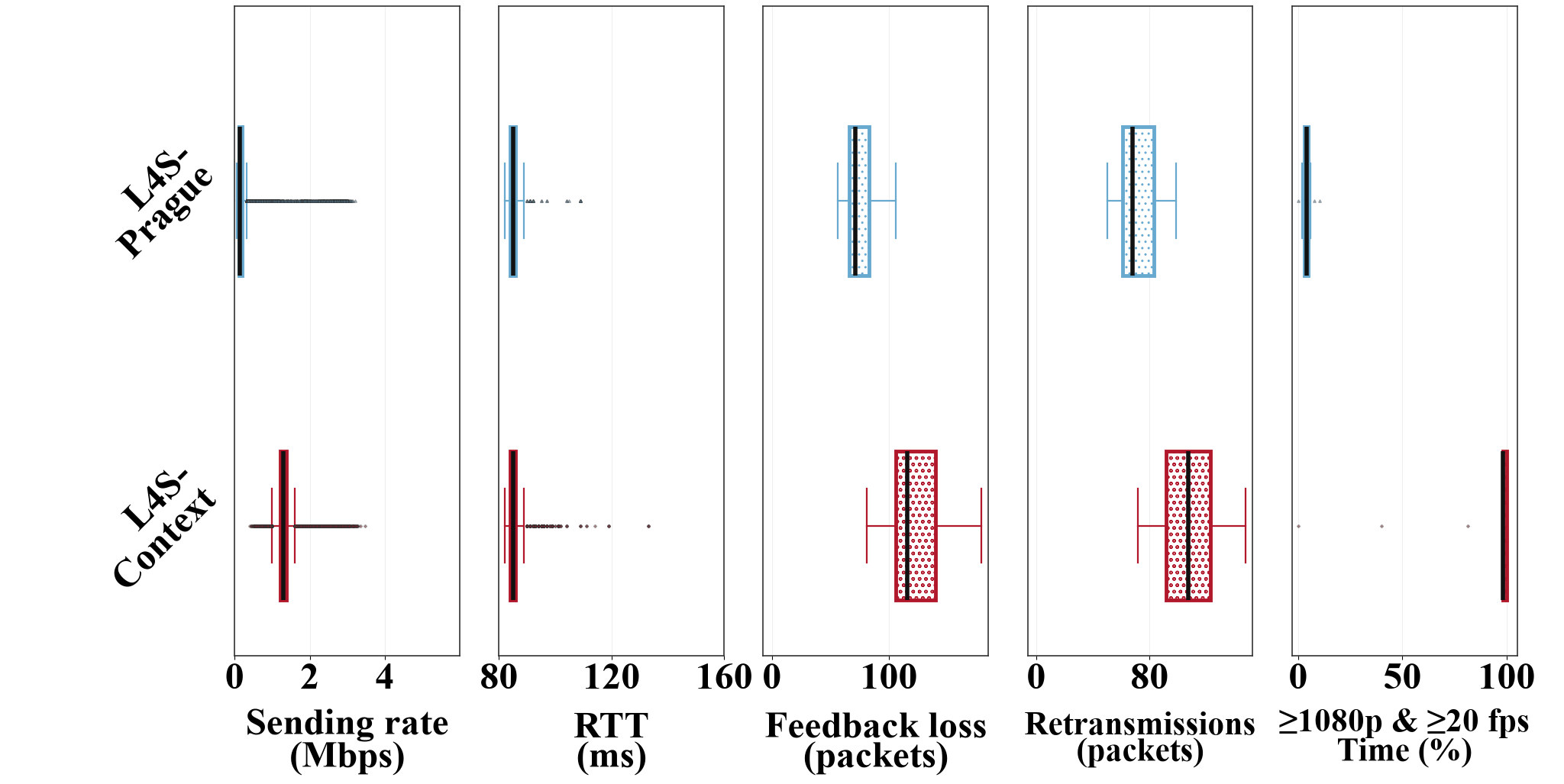}
        \caption{L4S Candidates on \aqmtwo{}.}
        \label{fig:l4s-bbrv2-dualpi2}
    \end{subfigure}

    \vspace{2pt}
    \begin{subfigure}[t]{0.495\linewidth}
        \includegraphics[width=\linewidth]{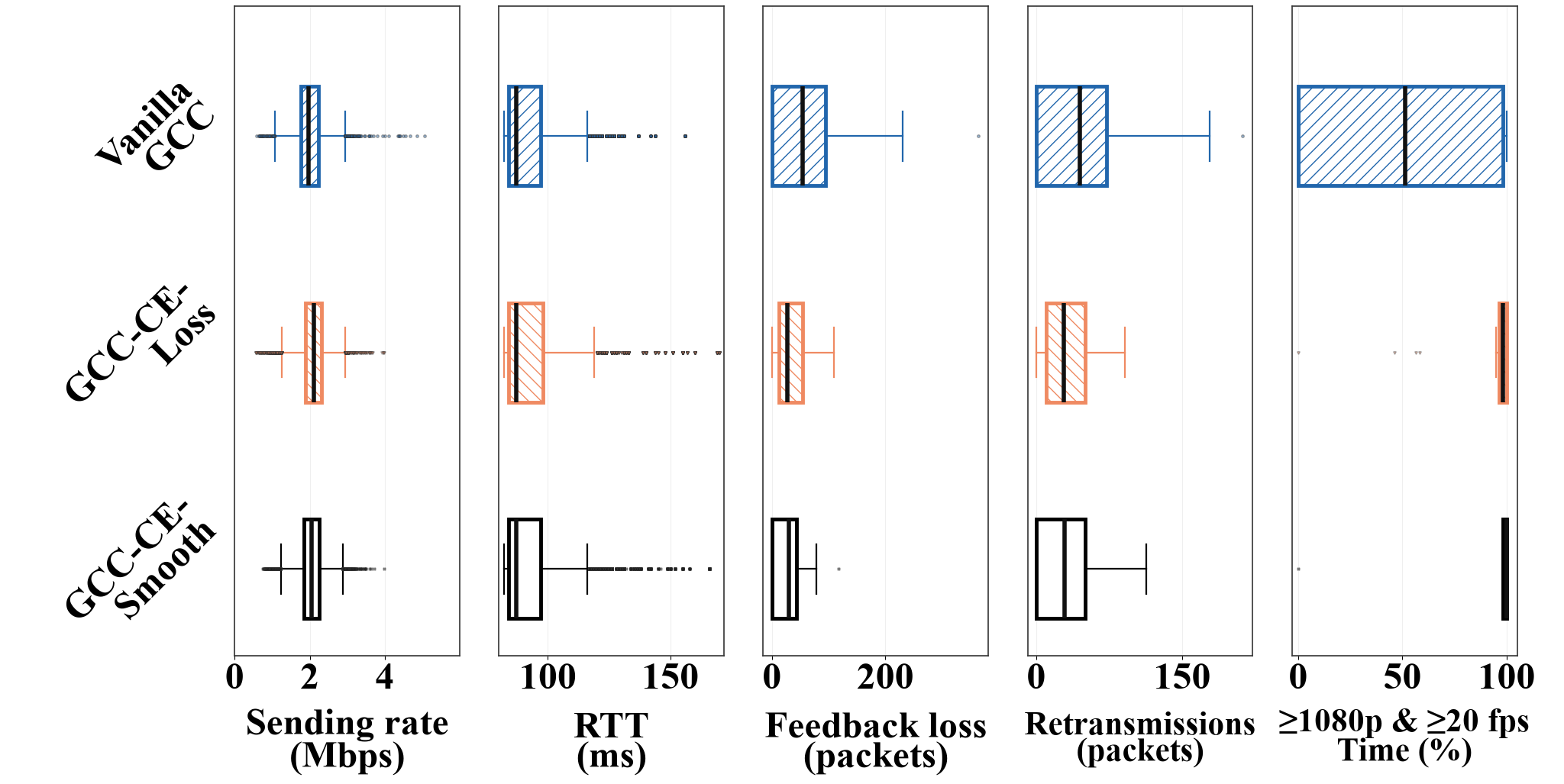}
        \caption{GCC Candidates on \aqmone{}.}
        \label{fig:gcc-bbrv2-fq-codel}
    \end{subfigure}\hfill
    \begin{subfigure}[t]{0.495\linewidth}
        \includegraphics[width=\linewidth]{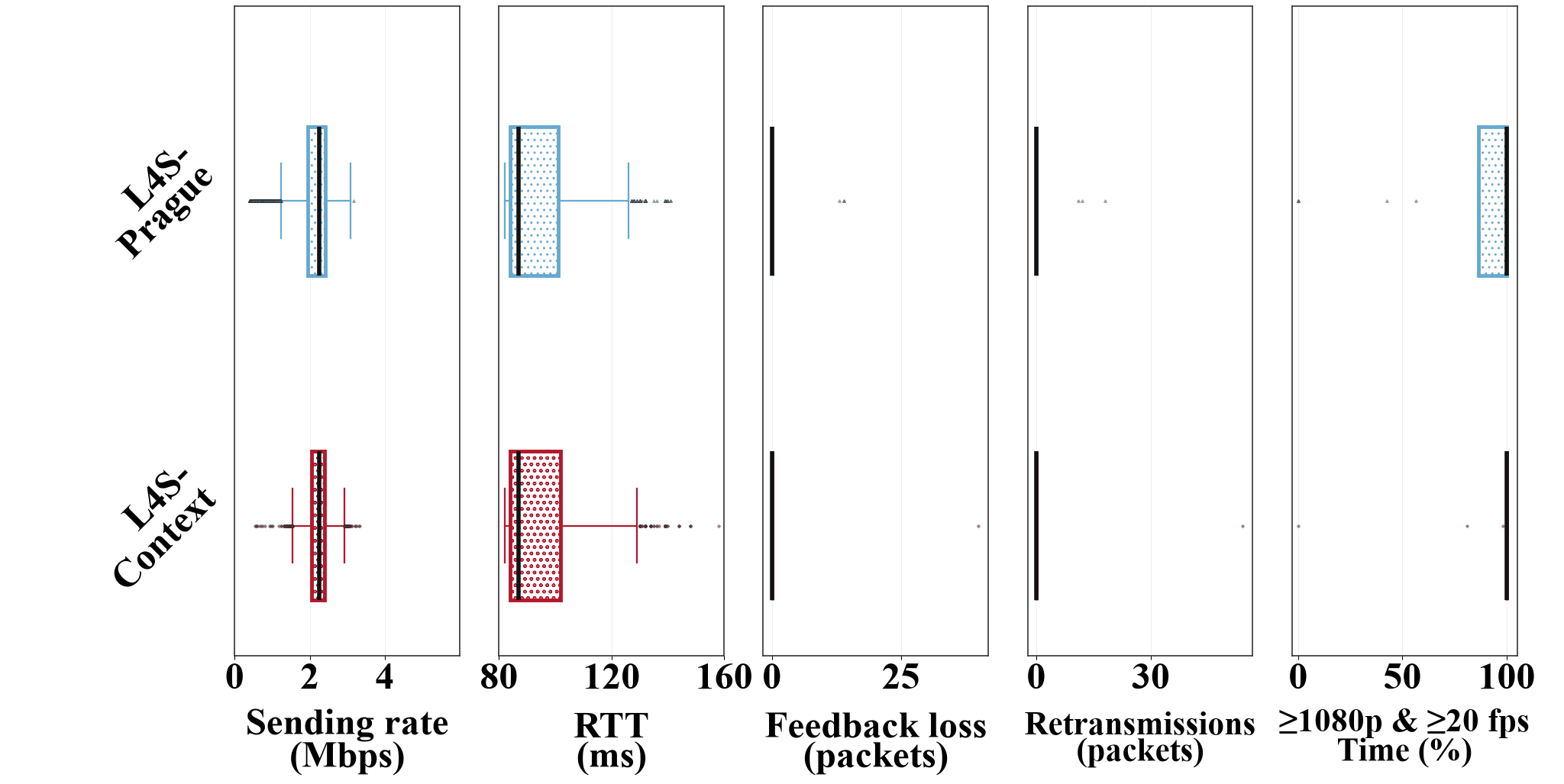}
        \caption{L4S Candidates on \aqmone{}.}
        \label{fig:l4s-bbrv2-fq-codel}
    \end{subfigure}

    \vspace{2pt}
    \begin{subfigure}[t]{0.495\linewidth}
        \includegraphics[width=\linewidth]{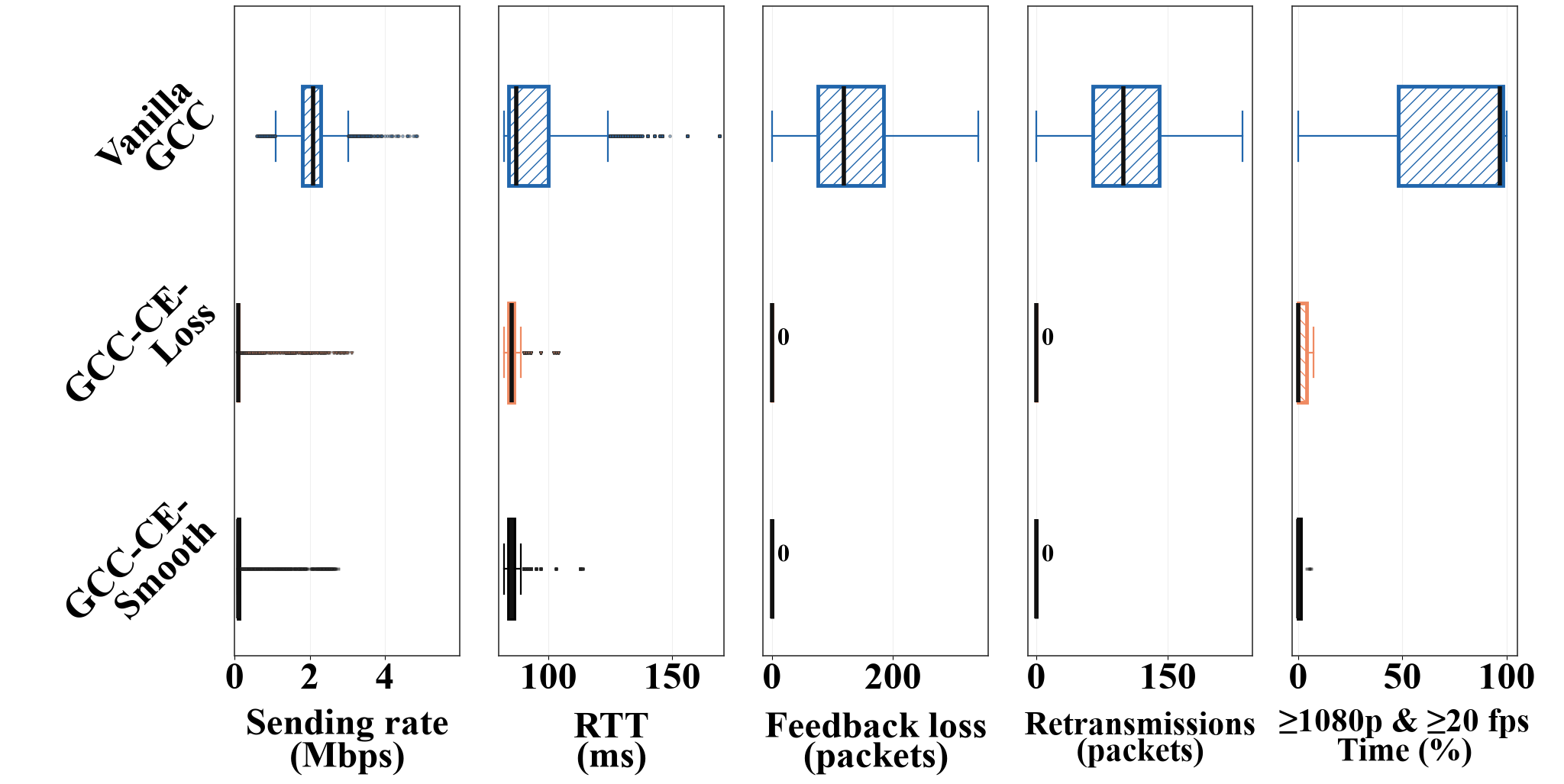}
        \caption{GCC Candidates on \aqmthree{}.}
        \label{fig:gcc-bbrv2-fq-codel-ce}
    \end{subfigure}\hfill
    \begin{subfigure}[t]{0.495\linewidth}
        \includegraphics[width=\linewidth]{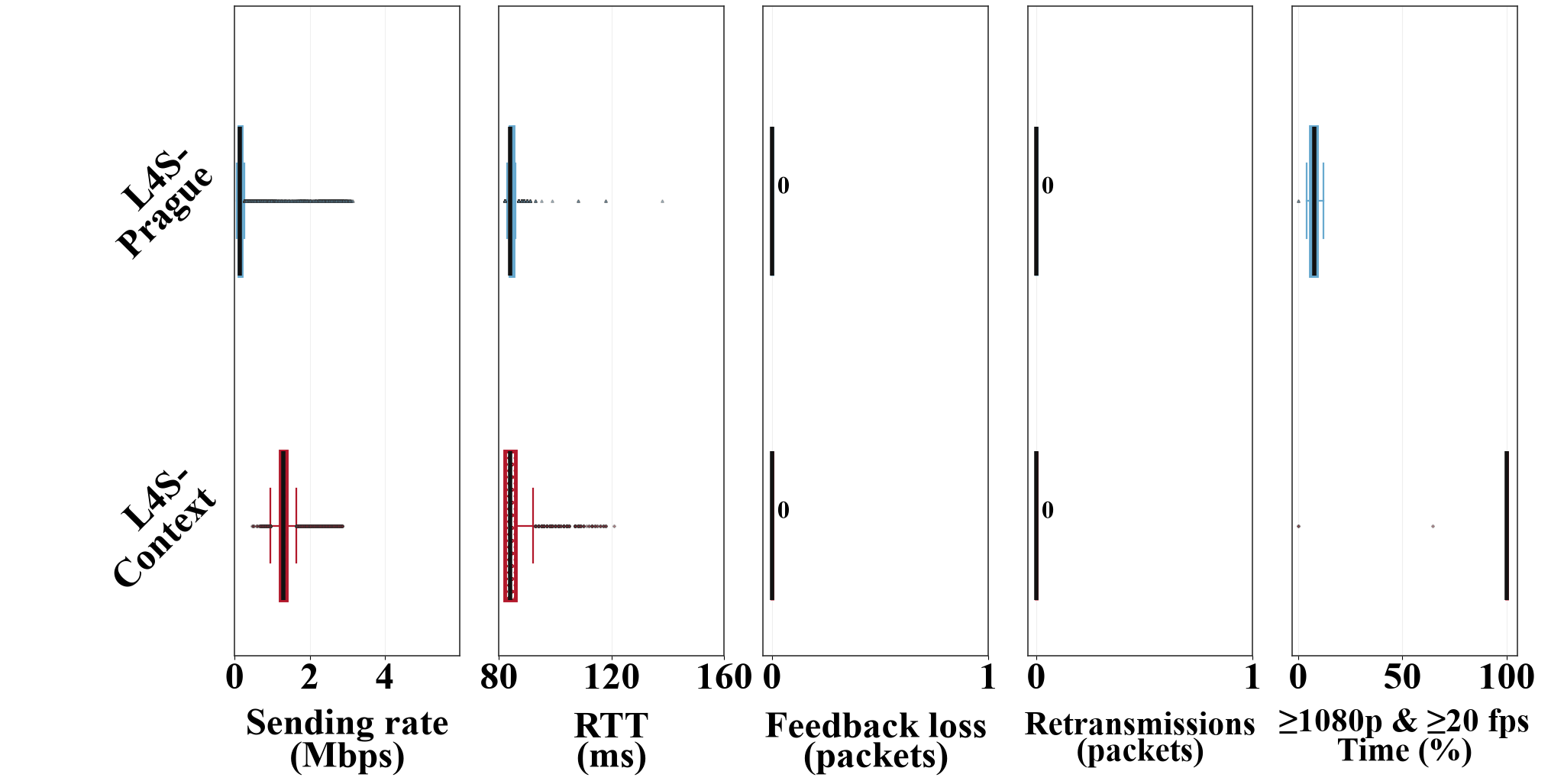}
        \caption{L4S Candidates on \aqmthree{}.}
        \label{fig:l4s-bbrv2-fq-codel-ce}
    \end{subfigure}
    \caption{Candidate distributions during severe TCP BBRv2 competition across $20$ runs. Each row shows one AQM, and the left and right panels show the GCC and L4S candidates, respectively.}
    \Description{Six boxplot panels comparing GCC and L4S candidates across three queue configurations under TCP BBRv2 competition.}
    \label{fig:gcc-l4s-bbrv2-boxplots}
\end{figure*}

Figure~\ref{fig:gcc-l4s-bbrv2-boxplots} shows how the GCC and L4S candidates perform under severe TCP BBRv2 competition across the
three AQMs over $20$ runs per configuration.

\begin{figure*}[t]
    \centering
    \vspace*{2cm}
    \begin{minipage}[t]{0.49\linewidth}
        \vspace{0pt}
        \centering
        \caption{Performance under severe TCP BBRv2 competition (20 runs per controller--AQM pair). Arrows show \baseline{} $\rightarrow$ \candsixt{}. Parentheses give the relative reduction in estimated queueing delay, relative change in sent video payload bitrate, and percentage-point (pp) gain in time at $\geq$1080p and $\geq$20~fps.}
        \label{tab:gcc-l4s-bbrv2-performance}

        \small
        \setlength{\tabcolsep}{3pt}
        \resizebox{\linewidth}{!}{%
            \begin{tabular}{@{}lccc@{}}
            \toprule
            \textbf{AQM}
              & \shortstack{\textbf{Est.\ p95 queue}\\\textbf{delay (ms)}}
              & \shortstack{\textbf{Video payload}\\\textbf{(Mbps)}}
              & \shortstack{\textbf{Time at $\geq$1080p}\\
                            \textbf{and $\geq$20~fps (\%)}} \\
            \midrule
            \aqmtwo{}
            & \shortstack{\(34.9 \to 9.4\)\\
              \textcolor[HTML]{1B9E77}{\textbf{(+73.1\%)}}}
            & \shortstack{\(0.36 \to 1.19\)\\
              \textcolor[HTML]{1B9E77}{\textbf{(+228.3\%)}}}
            & \shortstack{\(22.0 \to 90.2\)\\
              \textcolor[HTML]{1B9E77}{\textbf{(+68.1~pp)}}} \\
            \midrule
            \aqmone{}
            & \shortstack{\(28.4 \to 37.4\)\\
              \textcolor[HTML]{D95F02}{\textbf{(-31.8\%)}}}
            & \shortstack{\(1.89 \to 2.03\)\\
              \textcolor[HTML]{1B9E77}{\textbf{(+7.6\%)}}}
            & \shortstack{\(46.3 \to 94.0\)\\
              \textcolor[HTML]{1B9E77}{\textbf{(+47.6~pp)}}} \\
            \midrule
            \aqmthree{}
            & \shortstack{\(33.3 \to 13.4\)\\
              \textcolor[HTML]{1B9E77}{\textbf{(+59.9\%)}}}
            & \shortstack{\(1.92 \to 1.19\)\\
              \textcolor[HTML]{D95F02}{\textbf{(-38.2\%)}}}
            & \shortstack{\(70.3 \to 88.2\)\\
              \textcolor[HTML]{1B9E77}{\textbf{(+18.0~pp)}}} \\
            \bottomrule
            \end{tabular}%
        }
    \end{minipage}\hfill
    \begin{minipage}[t]{0.49\linewidth}
        \vspace{0pt}
        \centering
        \includegraphics[width=\linewidth]{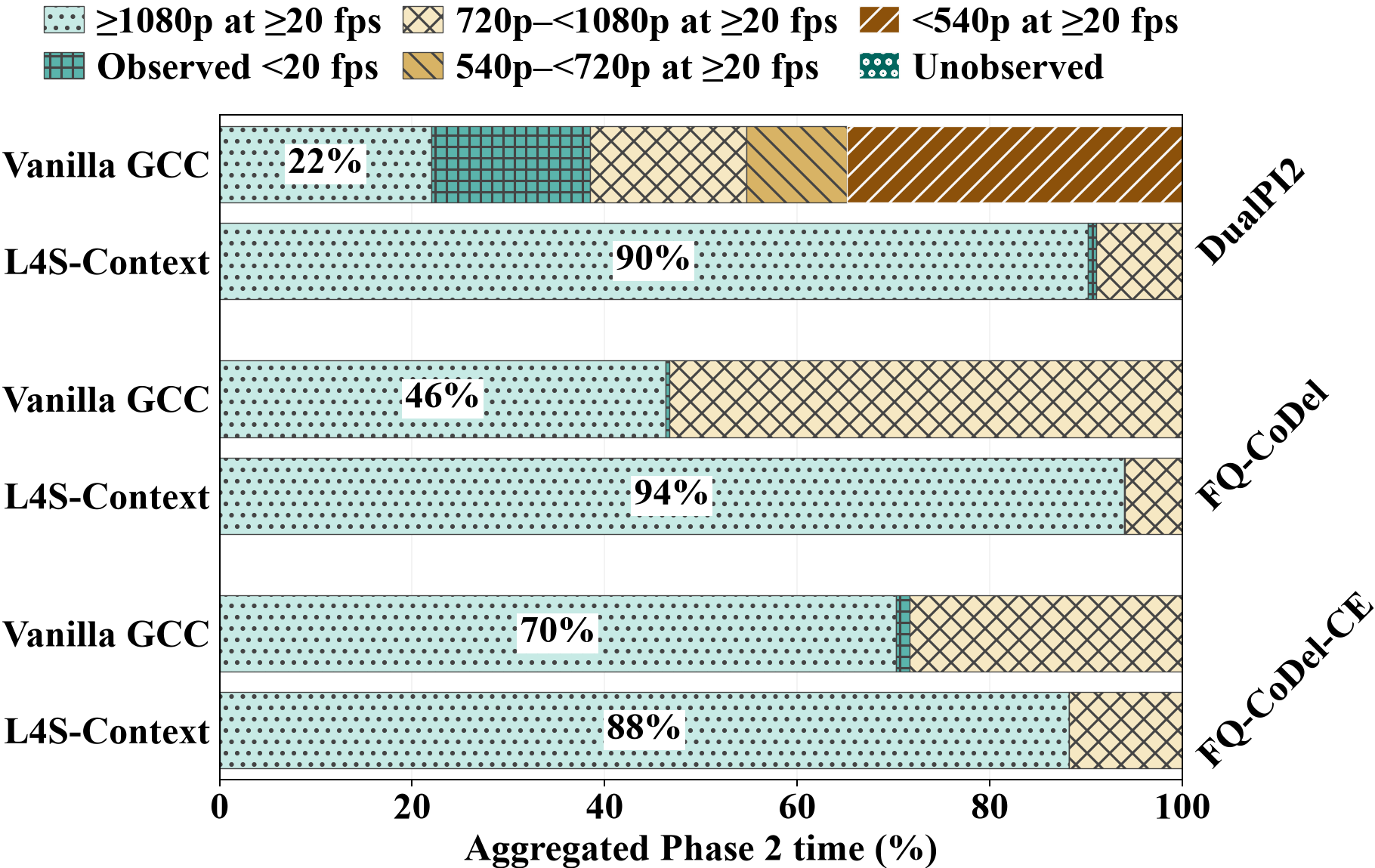}
        \caption{Resolution occupancy at $20$~fps or higher under severe
        TCP BBRv2 competition.}
        \label{fig:gcc-l4s-bbrv2-resolution}
        \Description{Stacked bars showing the fraction of time spent at
        each video resolution at 20 fps or higher under severe TCP
        BBRv2 competition.}
    \end{minipage}
\end{figure*}

\begin{figure*}[t]
    \centering
    \vspace*{2cm}
        \includegraphics[width=\linewidth]{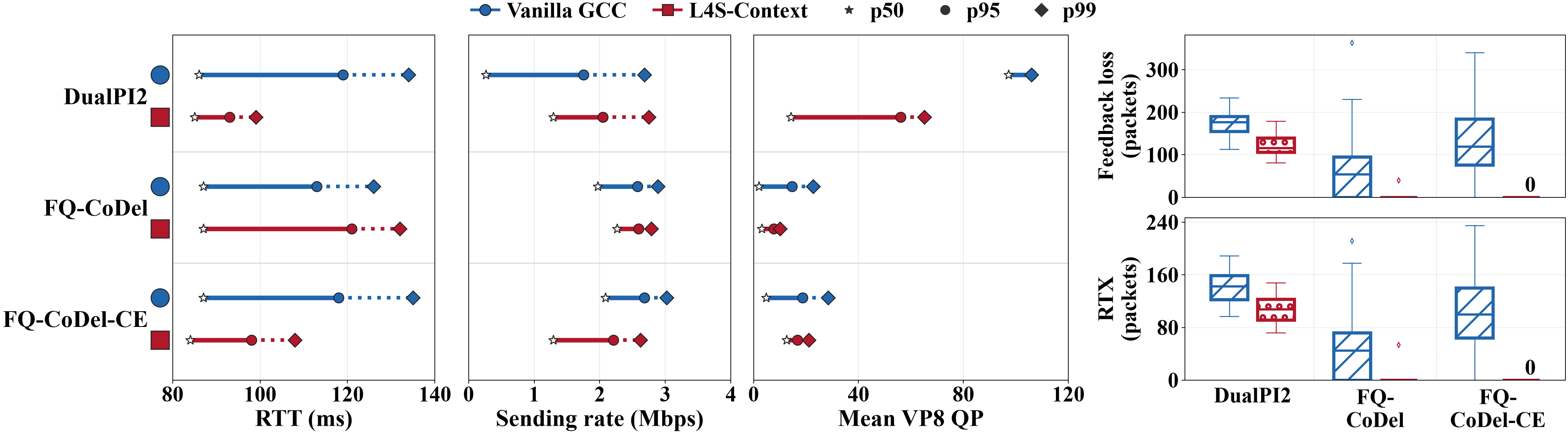}
    \caption{Transport and Encoder metrics of \baseline{} and \candsix{} under severe TCP BBRv2 competition.}
    \Description{Percentile panels compare RTT, sending rate, and mean VP8 QP across the three AQMs, with boxplots of feedback-reported loss and retransmissions.}
    \label{fig:gcc-l4s-bbrv2-transport}
\end{figure*}

\begin{figure*}[t]
    \centering
    \includegraphics[width=\linewidth]{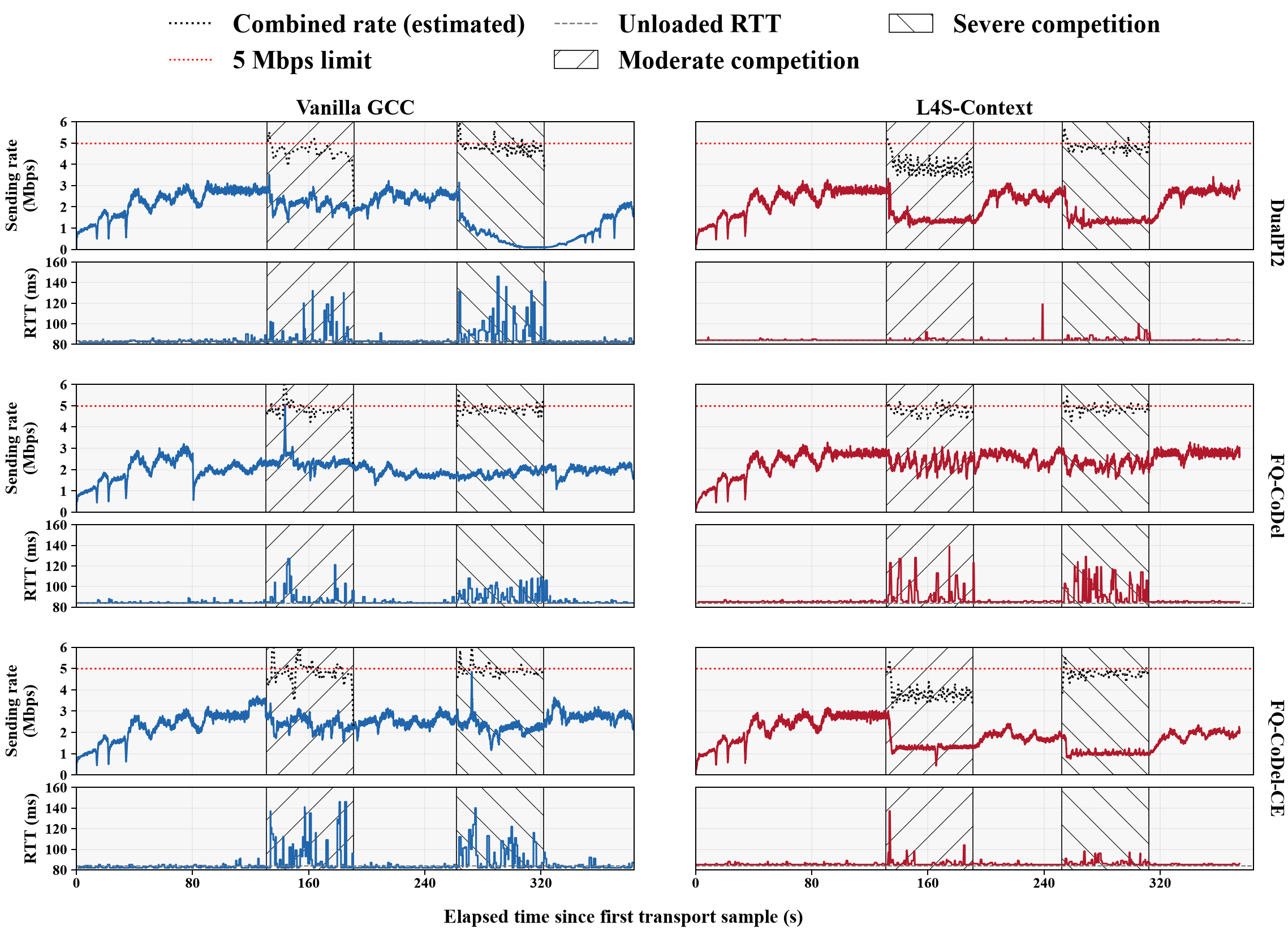}
    \caption{Representative WebRTC calls with TCP BBRv2 cross traffic. Each row compares \baseline{} and \candsix{} on the same AQM.}
    \Description{Sending rate and RTT time series for two controllers under TCP BBRv2 competition across three queue configurations.}
    \label{fig:gcc-l4s-run-bbrv2-all-aqm}
\end{figure*}

\boldpara{Transport and media performance under TCP BBRv2 competition.} Figure~\ref{fig:gcc-l4s-bbrv2-transport} compares the transport and encoder outcomes for \baseline{} and \candsix{}. Figure~\ref{fig:gcc-l4s-bbrv2-resolution} shows resolution occupancy at $20$~fps or higher, and Figure~\ref{fig:gcc-l4s-run-bbrv2-all-aqm} shows representative sending-rate and RTT traces for each AQM. Table~\ref{tab:gcc-l4s-bbrv2-performance} shows that \candsix{} spends more time at $\geq$1080p and $\geq$20~fps on all three AQMs. On \aqmtwo{}, time meeting both thresholds rises from $22.0$\% to $90.2$\%, and estimated p95 queueing delay falls from $34.9$ to $9.4$~ms. Delay also falls on \aqmthree{}. On standard \aqmone{}, time meeting both thresholds increases from $46.3$\% to $94.0$\%, with higher estimated p95 queueing delay

\subsection{TCP Prague Measurements}
\label{sec:appendix-prague}

\begin{figure*}[t]
    \centering
    \captionsetup[subfigure]{font=scriptsize,aboveskip=2pt,belowskip=2pt}
    \begin{subfigure}[t]{0.495\linewidth}
        \includegraphics[width=\linewidth]{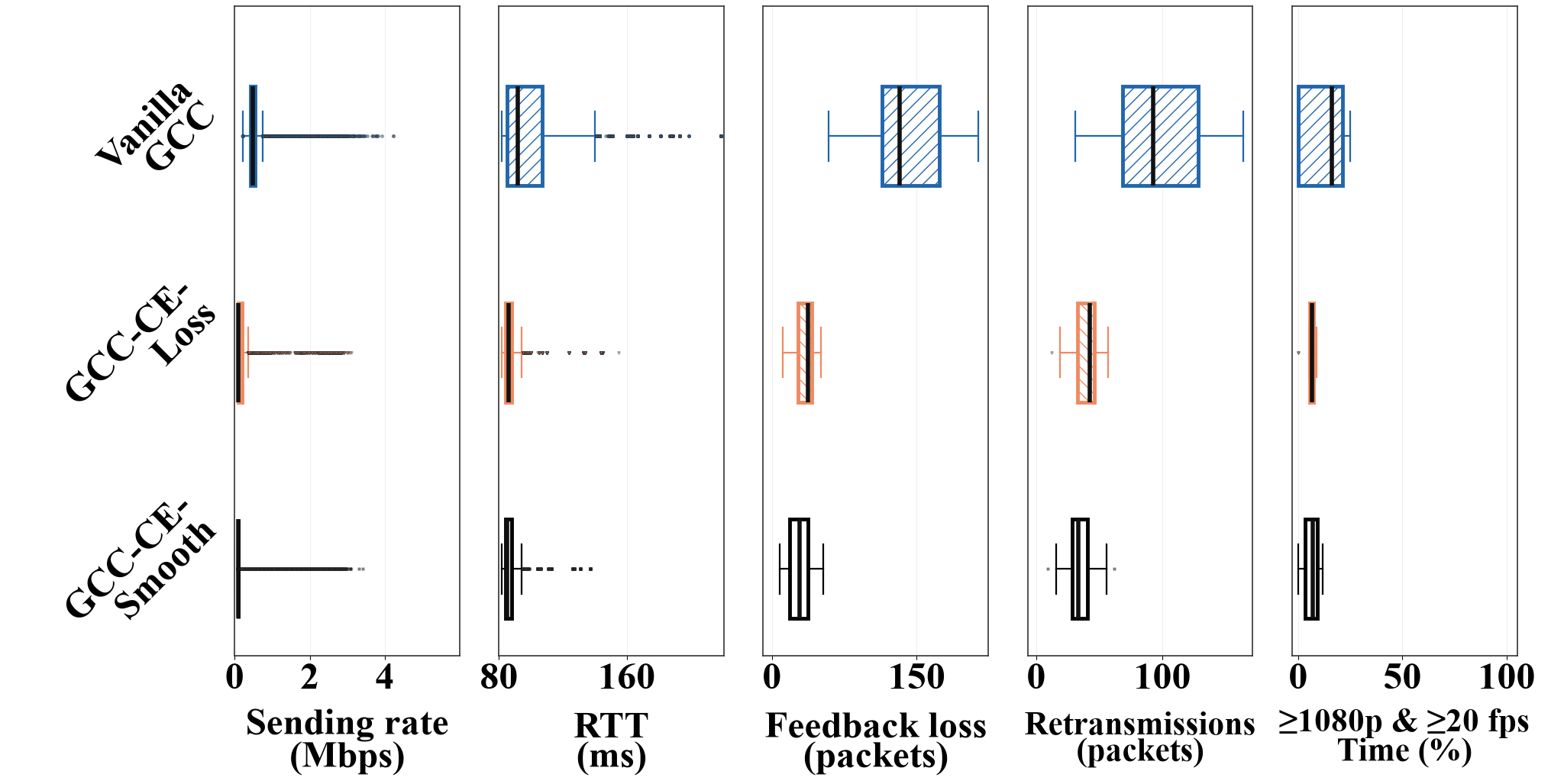}
        \caption{GCC Candidates on \aqmtwo{}.}
        \label{fig:gcc-prague-dualpi2}
    \end{subfigure}\hfill
    \begin{subfigure}[t]{0.495\linewidth}
        \includegraphics[width=\linewidth]{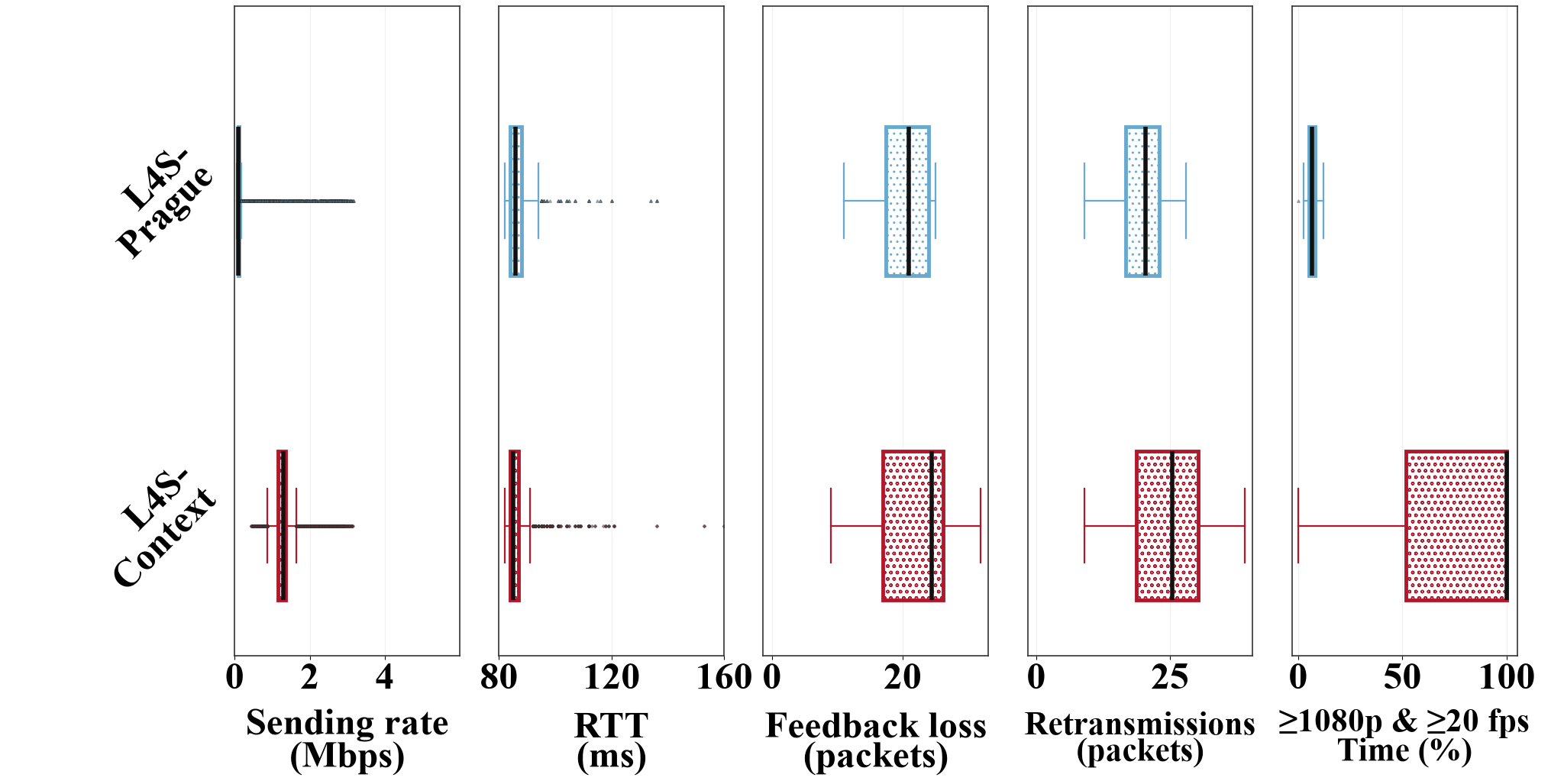}
        \caption{L4S Candidates on \aqmtwo{}.}
        \label{fig:l4s-prague-dualpi2}
    \end{subfigure}

    \vspace{2pt}
    \begin{subfigure}[t]{0.495\linewidth}
        \includegraphics[width=\linewidth]{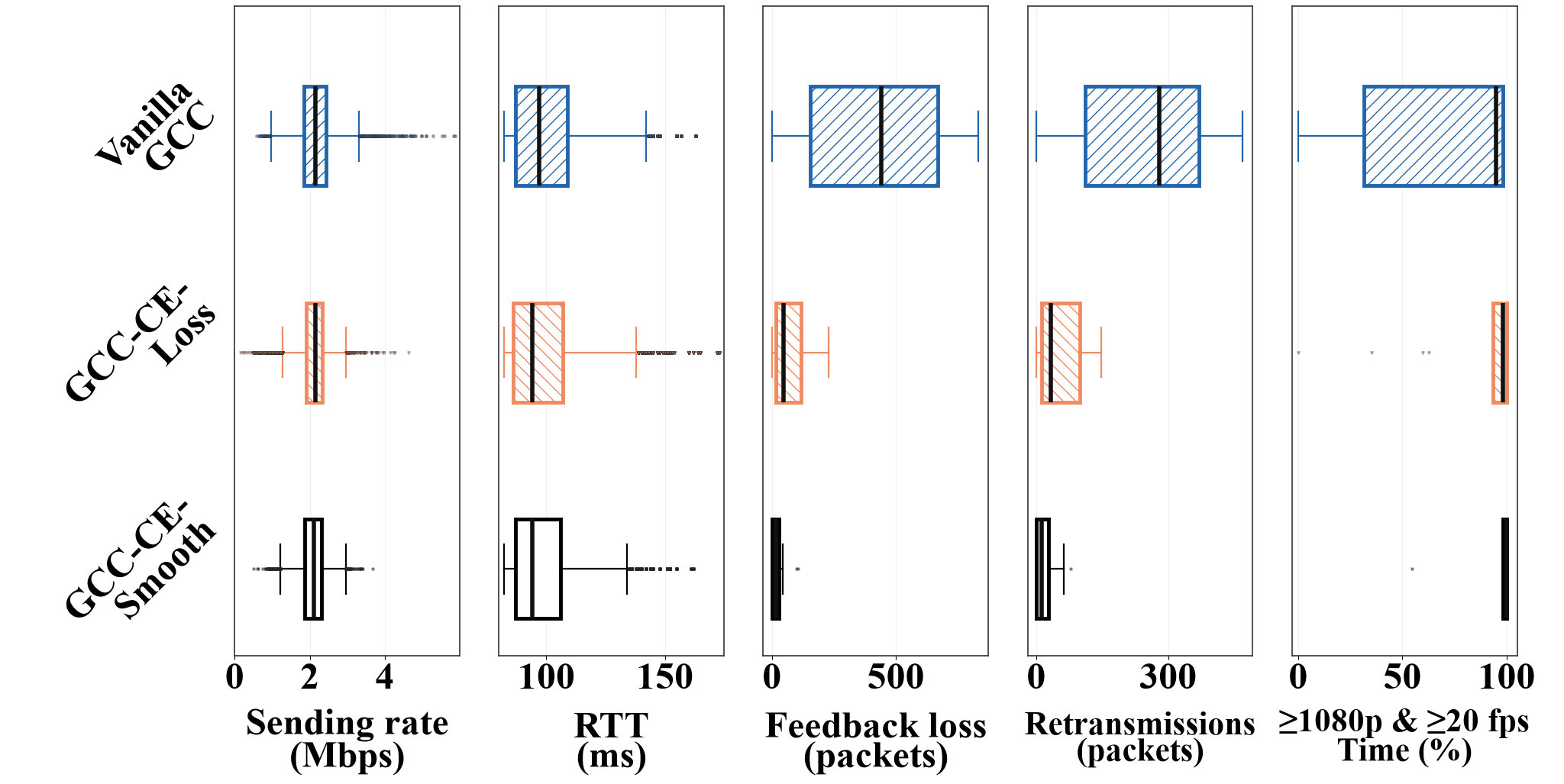}
        \caption{GCC Candidates on \aqmone{}.}
        \label{fig:gcc-prague-fq-codel}
    \end{subfigure}\hfill
    \begin{subfigure}[t]{0.495\linewidth}
        \includegraphics[width=\linewidth]{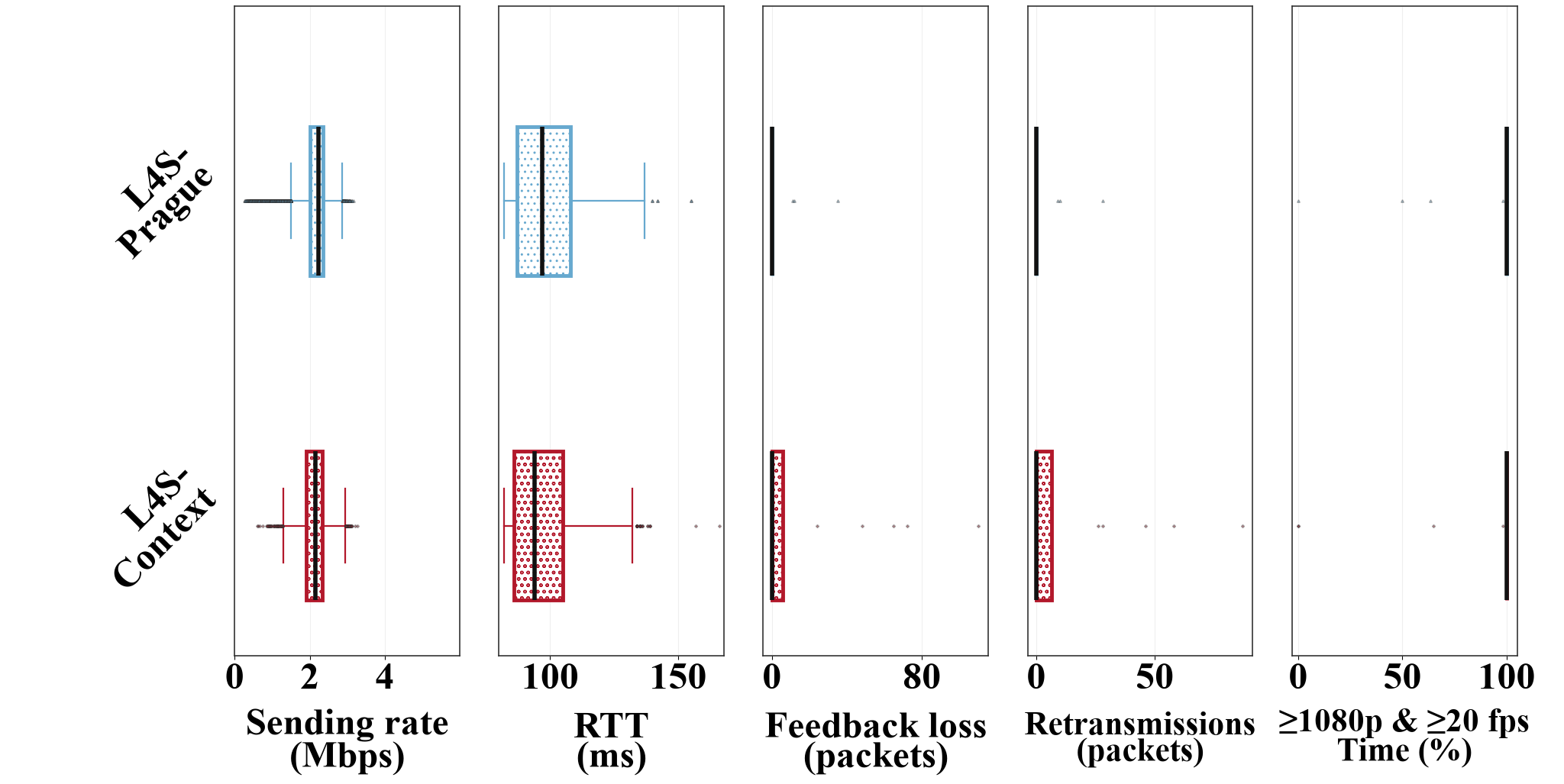}
        \caption{L4S Candidates on \aqmone{}.}
        \label{fig:l4s-prague-fq-codel}
    \end{subfigure}

    \vspace{2pt}
    \begin{subfigure}[t]{0.495\linewidth}
        \includegraphics[width=\linewidth]{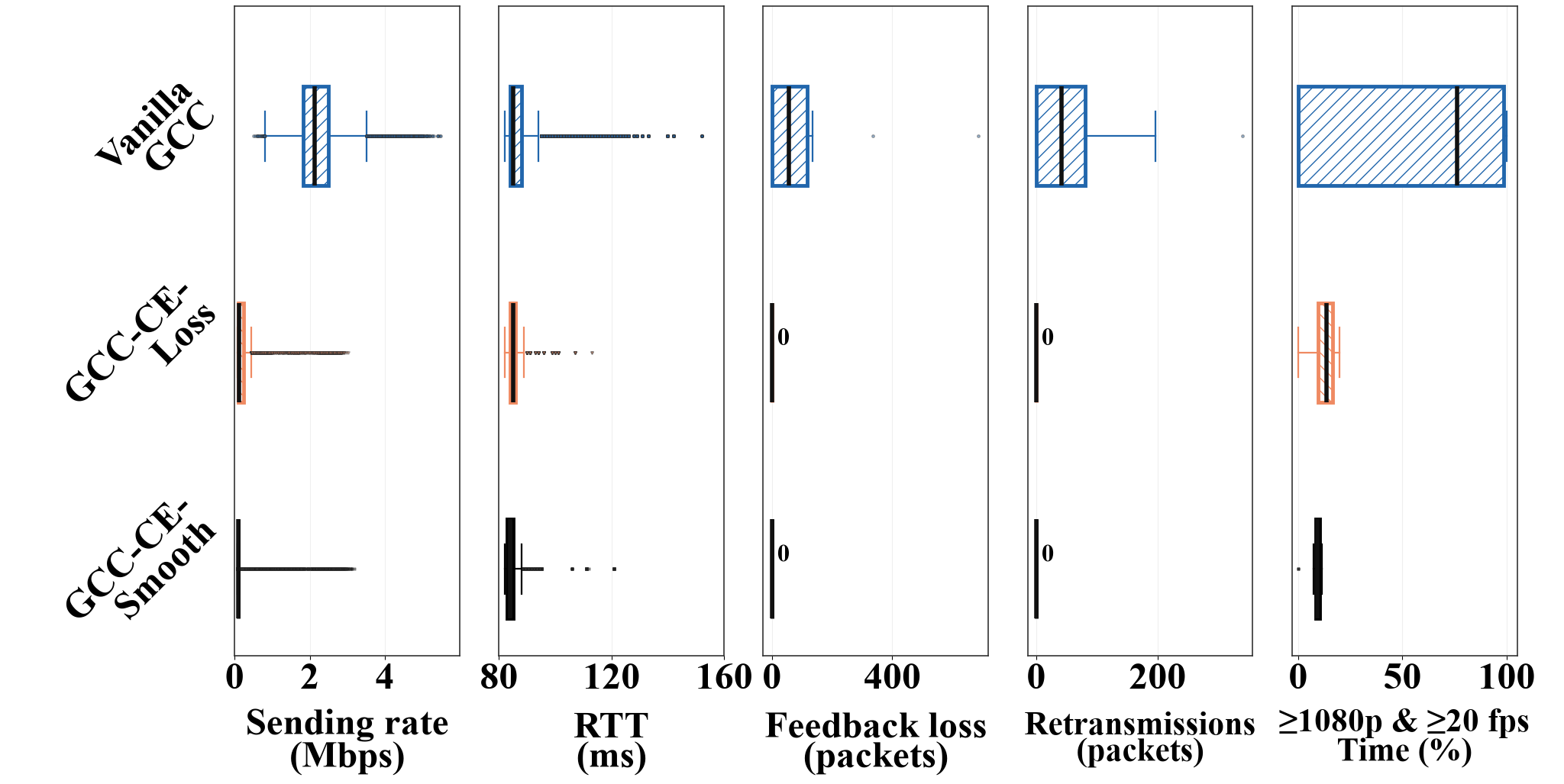}
        \caption{GCC Candidates on \aqmthree{}.}
        \label{fig:gcc-prague-fq-codel-ce}
    \end{subfigure}\hfill
    \begin{subfigure}[t]{0.495\linewidth}
        \includegraphics[width=\linewidth]{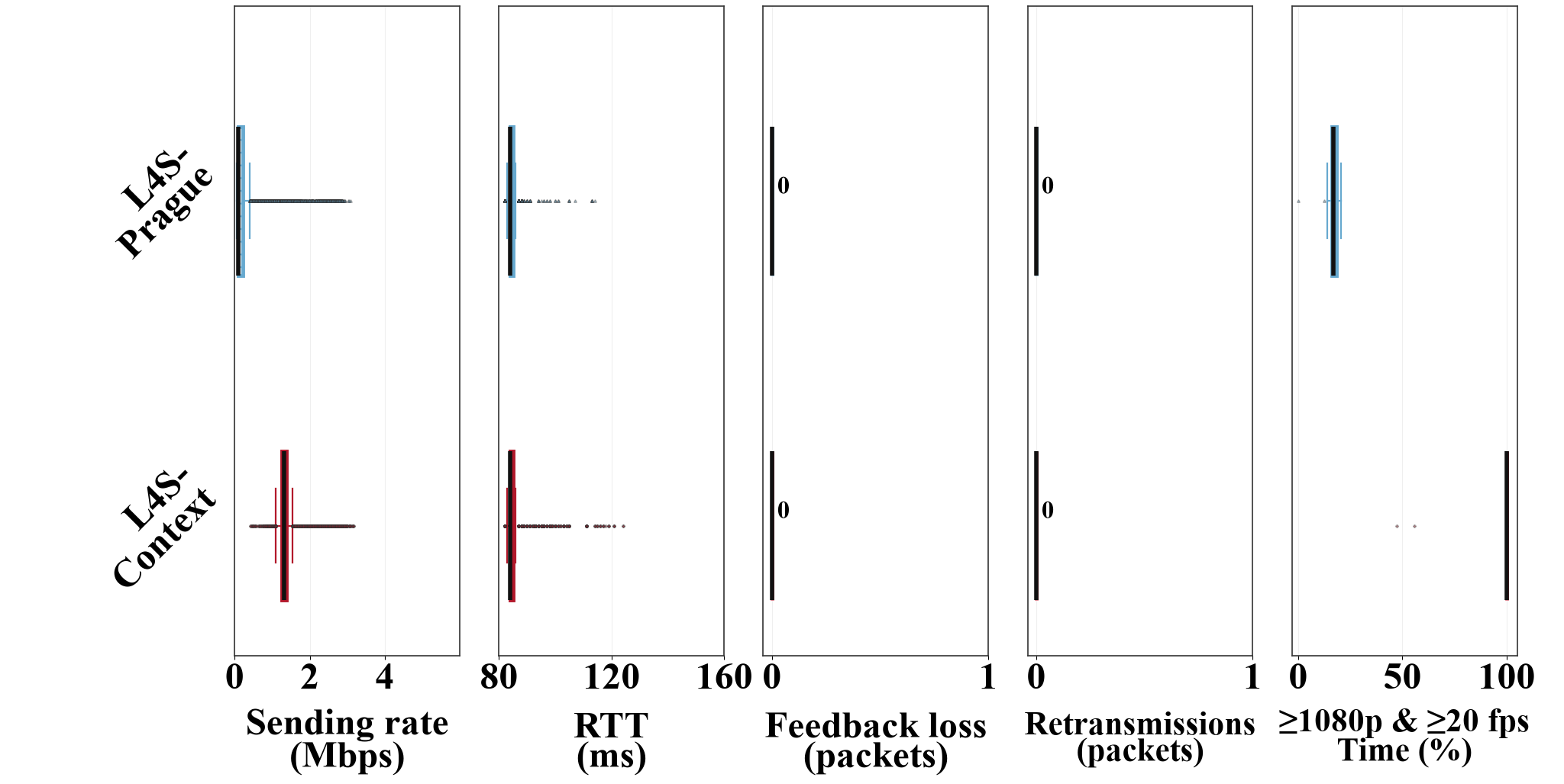}
        \caption{L4S Candidates on \aqmthree{}.}
        \label{fig:l4s-prague-fq-codel-ce}
    \end{subfigure}
    \caption{Candidate distributions during severe TCP Prague competition across $20$ runs. Each row shows one AQM, and the left and right panels show the GCC and L4S candidates, respectively.}
    \Description{Six boxplot panels comparing GCC and L4S candidates across three queue configurations under TCP Prague competition.}
    \label{fig:gcc-l4s-prague-boxplots}
\end{figure*}

Figure~\ref{fig:gcc-l4s-prague-boxplots} shows how the GCC and L4S candidates perform under severe TCP Prague competition across the three AQMs over $20$ runs per configuration.

\begin{figure*}[t]
    \centering
    \vspace*{2cm}
    \begin{minipage}[t]{0.49\linewidth}
        \vspace{0pt}
        \centering
        \caption{Performance under severe TCP PRAGUE competition (20 runs per controller--AQM pair). Arrows show \baseline{} $\rightarrow$ \candsixt{}. Parentheses give the relative reduction in estimated queueing delay, relative change in sent video payload bitrate, and percentage-point (pp) gain in time at $\geq$1080p and $\geq$20~fps.}
        \label{tab:gcc-l4s-prague-performance}

        \small
        \setlength{\tabcolsep}{3pt}
        \resizebox{\linewidth}{!}{%
            \begin{tabular}{@{}lccc@{}}
            \toprule
            \textbf{AQM}
              & \shortstack{\textbf{Est.\ p95 queue}\\\textbf{delay (ms)}}
              & \shortstack{\textbf{Video payload}\\\textbf{(Mbps)}}
              & \shortstack{\textbf{Time at $\geq$1080p}\\\textbf{and $\geq$20~fps (\%)}} \\
           \midrule
            \aqmtwo{}
            & \shortstack{\(37.4 \to 9.9\)\\
              \textcolor[HTML]{1B9E77}{\textbf{(+73.6\%)}}}
            & \shortstack{\(0.50 \to 1.18\)\\
              \textcolor[HTML]{1B9E77}{\textbf{(+137.3\%)}}}
            & \shortstack{\(13.1 \to 71.4\)\\
              \textcolor[HTML]{1B9E77}{\textbf{(+58.3~pp)}}} \\
            \midrule
            \aqmone{}
            & \shortstack{\(42.2 \to 35.5\)\\
              \textcolor[HTML]{1B9E77}{\textbf{(+16.0\%)}}}
            & \shortstack{\(2.01 \to 1.95\)\\
              \textcolor[HTML]{D95F02}{\textbf{(-3.1\%)}}}
            & \shortstack{\(63.5 \to 88.2\)\\
              \textcolor[HTML]{1B9E77}{\textbf{(+24.7~pp)}}} \\
            \midrule
            \aqmthree{}
            & \shortstack{\(26.4 \to 11.4\)\\
              \textcolor[HTML]{1B9E77}{\textbf{(+57.0\%)}}}
            & \shortstack{\(2.12 \to 1.22\)\\
              \textcolor[HTML]{D95F02}{\textbf{(-42.5\%)}}}
            & \shortstack{\(56.8 \to 95.2\)\\
              \textcolor[HTML]{1B9E77}{\textbf{(+38.4~pp)}}} \\
            \bottomrule
            \end{tabular}%
            
        }
    \end{minipage}\hfill
    \begin{minipage}[t]{0.49\linewidth}
        \vspace{0pt}
        \centering
        \includegraphics[width=\linewidth]{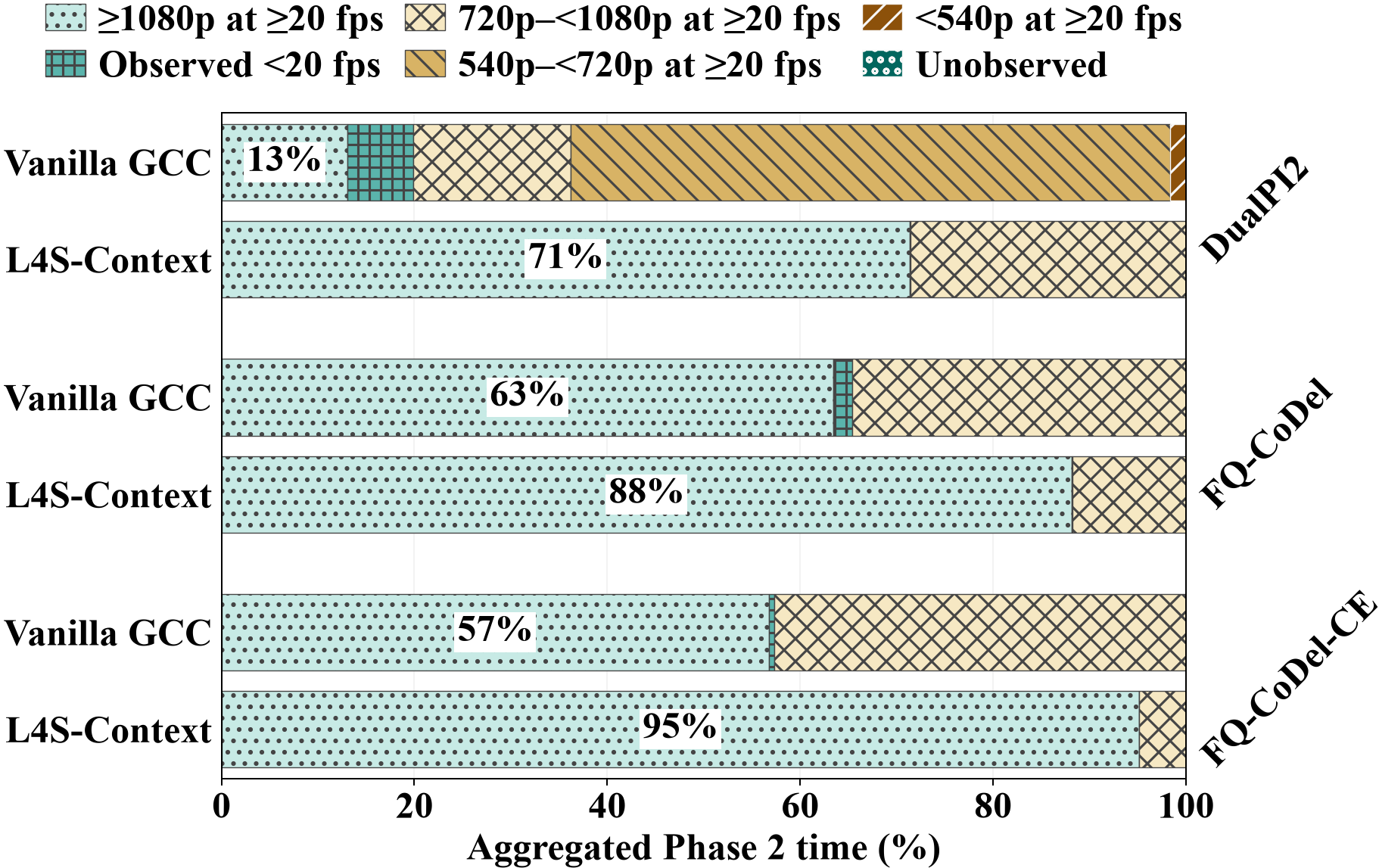}
        \caption{Resolution occupancy at $20$~fps or higher under severe
        TCP Prague competition.}
        \label{fig:gcc-l4s-prague-resolution}
        \Description{Stacked bars showing the fraction of time spent at
        each video resolution at 20 fps or higher under TCP Prague
        competition.}
    \end{minipage}
\end{figure*}

\begin{figure*}[t]
    \centering
    \vspace*{2cm}
    \includegraphics[width=\linewidth]{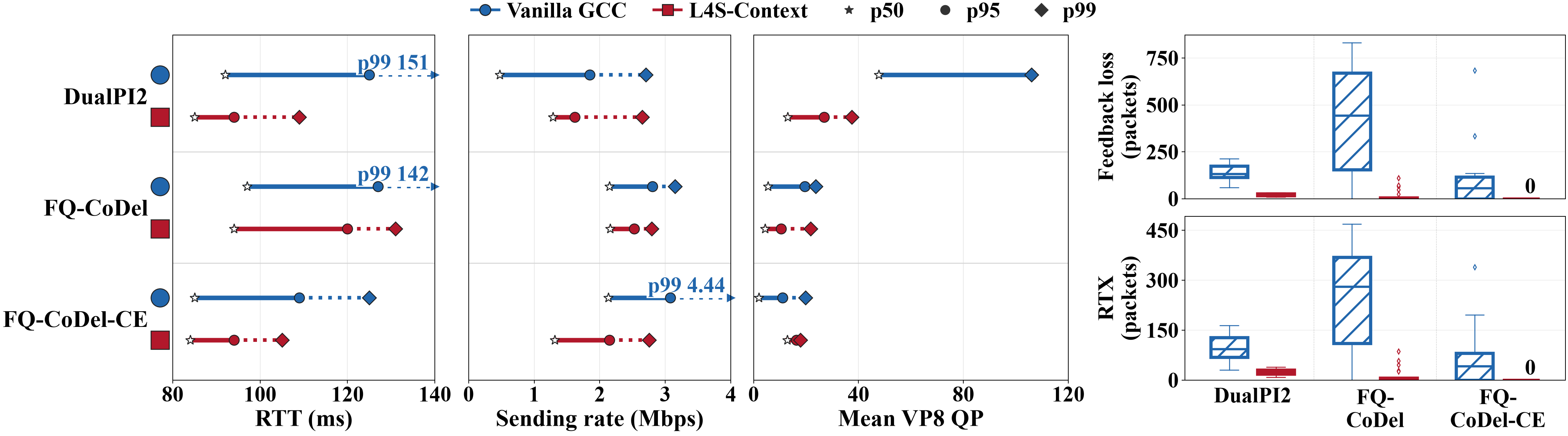}
    \caption{Transport and Encoder metrics of \baseline{} and \candsix{} under severe TCP Prague competition.}
    \Description{Percentile panels compare RTT, sending rate, and mean VP8 QP across the three AQMs, with boxplots of feedback-reported loss and retransmissions.}
    \label{fig:gcc-l4s-prague-transport}
\end{figure*}

\begin{figure*}[t]
    \centering
    \includegraphics[width=\linewidth]{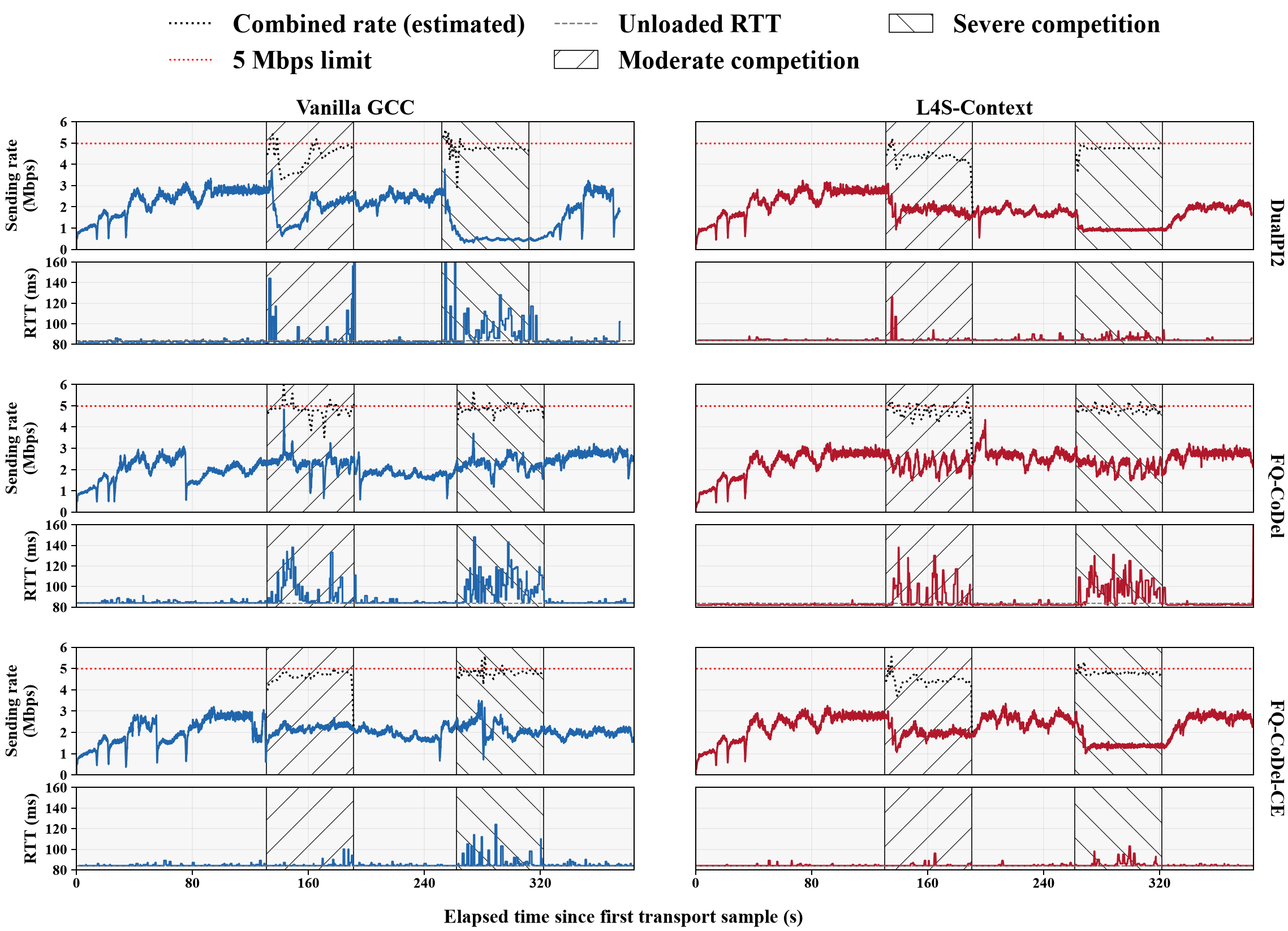}
    \caption{Representative WebRTC calls with TCP PRAGUE cross traffic. Each row compares \baseline{} and \candsix{} on the same AQM.}
    \Description{Sending rate and RTT time series for two controllers under TCP PRAGUE competition across three queue configurations.}
    \label{fig:gcc-l4s-run-prague-all-aqm}
\end{figure*}

\boldpara{Transport and media performance under TCP Prague competition.} Figure~\ref{fig:gcc-l4s-prague-transport} compares the transport and encoder outcomes for \baseline{} and \candsix{}. Figure~\ref{fig:gcc-l4s-prague-resolution} shows resolution occupancy at $20$~fps or higher, and Figure~\ref{fig:gcc-l4s-run-prague-all-aqm} shows representative sending-rate and RTT traces for each AQM. Table~\ref{tab:gcc-l4s-prague-performance} shows that \candsix{} reduces estimated p95 queueing delay and spends more time at $\geq$1080p and $\geq$20~fps on all three AQMs. The largest increase in time meeting both thresholds is on \aqmtwo{}, from $13.1$\% to $71.4$\%. On \aqmthree{}, \candsix{} meets both thresholds for $95.2$\% of the interval, up from $56.8$\% for \baseline{}, while video payload bitrate falls from $2.12$ to $1.22$~Mbps.

\clearpage

\end{document}